\pdfoutput=1
\documentclass[11pt,a4paper]{article}
\usepackage{float}
\usepackage{cjtmergedv56}
\usepackage[T1]{fontenc}
\usepackage{amsmath,amssymb,amsthm,mathtools,bm}
\usepackage{mathrsfs}
\makeatletter
\def\@fpheader{}
\makeatother
\usepackage{array,booktabs,longtable}
\usepackage{graphicx,xcolor}
\usepackage{tikz}
\usetikzlibrary{calc,arrows.meta,decorations.markings}

\definecolor{CJTColorPD}{HTML}{0072B2}
\definecolor{CJTColorHartree}{HTML}{D55E00}
\definecolor{CJTColorVar}{HTML}{8E44AD}
\definecolor{CJTColorFullSunset}{HTML}{009E73}
\colorlet{CJTDiagramHartree}{CJTColorHartree}

\newcommand{\CJTGapPD}[1]{{\color{CJTColorPD}#1}}
\newcommand{\CJTGapHartree}[1]{{\color{CJTColorHartree}#1}}
\newcommand{\CJTGapVar}[1]{{\color{CJTColorVar}#1}}
\newcommand{\CJTGapFullSunset}[1]{{\color{CJTColorFullSunset}#1}}

\newcommand{\CJTGraph}[3]{%
\begingroup
\def\CJTDrawingType{#2}\def\CJTDoubleType{dressed}%
\ifx\CJTDrawingType\CJTDoubleType
\def\CJTOuterShift{.95pt}\def\CJTTangentShift{1.175pt}%
\else
\def\CJTOuterShift{.225pt}\def\CJTTangentShift{.45pt}%
\fi
\mathord{\vcenter{\hbox{%
            \begin{tikzpicture}[
                x=1cm,y=1cm,
                cjt bare/.style={draw=#1,line width=.45pt,line cap=round,line join=round},
                cjt dressed/.style={cjt bare,double=white,double distance=1.0pt},
                cjt line/.style={cjt #2},
                cjt external/.style={draw=black,line width=.45pt,line cap=round,line join=round},
                cjt insertion/.style={circle,draw=black,fill=white,text=black,
                    line width=.45pt,minimum size=.32cm,inner sep=.5pt,font=\tiny},
                cjt label/.style={font=\tiny,inner sep=0pt,text=black}
                ]
                #3%
            \end{tikzpicture}%
}}}%
\endgroup
}
\newcommand{\CJTDeterminant}[2]{%
\CJTGraph{#1}{#2}{%
    \draw[cjt line] (0,0) circle[radius=.20];
}%
}
\newcommand{\CJTDoubleBubble}[2]{%
\CJTGraph{#1}{#2}{%
    \draw[cjt line] (-.20,0) circle[radius=.20];
    \draw[cjt line] (.20,0) circle[radius=.20];
}%
}
\newcommand{\CJTSunsetVacuum}[2]{%
\CJTGraph{#1}{#2}{%
    \draw[cjt line] (-.20,0) arc[start angle=180,end angle=0,radius=.20];
    \draw[cjt line] (-.20,0) arc[start angle=-180,end angle=0,radius=.20];
    \draw[cjt line] (-.20,0)--(.20,0);
}%
}
\newcommand{\CJTTadpole}[2]{%
\CJTGraph{#1}{#2}{%
    \draw[cjt external] (0,-.34)--(0,-.14);
    \draw[cjt line] (0,.06) circle[radius=.20];
}%
}

\newcommand{\CJTSelfTadpole}[2]{%
\CJTGraph{#1}{#2}{%
    \draw[cjt external,yshift=-\CJTTangentShift] (-.46,-.20)--(.46,-.20);
    \draw[cjt line] (0,0) circle[radius=.20];
}%
}
\newcommand{\CJTBubble}[2]{%
\CJTGraph{#1}{#2}{%
    \draw[cjt external] (-.50,0)--([xshift=-\CJTOuterShift]-.20,0);
    \draw[cjt external] ([xshift=\CJTOuterShift].20,0)--(.50,0);
    \draw[cjt line] (0,0) circle[radius=.20];
}%
}
\newcommand{\CJTBubbleZero}[2]{\CJTBubble{#1}{#2}^{(0)}}
\newcommand{\CJTLollipop}[2]{%
\CJTGraph{#1}{#2}{%
    \begin{scope}[shift={(0,.06)},rotate=90]
        \draw[cjt external] (-.40,0)--(-.20,0);
        \draw[cjt line] (-.20,0) arc[start angle=180,end angle=0,radius=.20];
        \draw[cjt line] (-.20,0) arc[start angle=-180,end angle=0,radius=.20];
        \draw[cjt line] (-.20,0)--(.20,0);
    \end{scope}
}%
}

\newcommand{\CJTHigherGraph}[3]{%
\CJTGraph{#1}{#2}{\begin{scope}[scale=1.2]#3\end{scope}}%
}

\newcommand{\CJTBasketball}[2]{%
\CJTHigherGraph{#1}{#2}{%
    \draw[cjt line] (0,0) circle[radius=.25];
    \draw[cjt line] (0,.25)
    .. controls (-.105,.11) and (-.105,-.11) .. (0,-.25);
    \draw[cjt line] (0,.25)
    .. controls (.105,.11) and (.105,-.11) .. (0,-.25);
}%
}

\newcommand{\CJTCubicQuartic}[2]{%
\CJTHigherGraph{#1}{#2}{%
    \draw[cjt line] (0,0) circle[radius=.25];
    \draw[cjt line] (150:.25)--(270:.25);
    \draw[cjt line] (30:.25)--(270:.25);
}%
}

\newcommand{\CJTTetrahedron}[2]{%
\CJTHigherGraph{#1}{#2}{%
    \draw[cjt line] (0,0) circle[radius=.25];
    \draw[cjt line] (90:.25)--(0,0);
    \draw[cjt line] (210:.25)--(0,0);
    \draw[cjt line] (330:.25)--(0,0);
}%
}

\newcommand{\CJTDressedVertexTadpole}[2]{%
\CJTGraph{#1}{#2}{%
    \draw[cjt external] (0,-.34)--(0,-.14);
    \draw[cjt line] (0,.06) circle[radius=.20];
    \fill[black] (0,-.14) circle[radius=.055];
}%
}
\newcommand{\CJTSunsetTadpole}[2]{%
\CJTGraph{#1}{#2}{%
    \draw[cjt external] (0,-.36)--(0,-.16);
    \draw[cjt line] (0,.08) circle[radius=.24];
    \draw[cjt line] (-.17,.25) .. controls (-.06,.12) and (.06,.12) .. (.17,.25);
}%
}
\newcommand{\CJTDressedVertexSunsetTadpole}[2]{%
\CJTGraph{#1}{#2}{%
    \draw[cjt external] (0,-.36)--(0,-.16);
    \draw[cjt line] (0,.08) circle[radius=.24];
    \draw[cjt line] (-.17,.25) .. controls (-.06,.12) and (.06,.12) .. (.17,.25);
    \fill[black] (0,-.16) circle[radius=.055];
}%
}
\newcommand{\CJTOverlapPanel}[4][]{%
\begin{tikzpicture}[x=1cm,y=1cm,
    cjt bare/.style={draw=#2,line width=.55pt,line cap=round,line join=round},
    cjt dressed/.style={cjt bare,double=white,double distance=1.1pt},
    cjt line/.style={cjt #3},
    cjt external/.style={draw=black,line width=.55pt,line cap=round},
    lab/.style={font=\footnotesize,inner sep=1.5pt}]
    \draw[cjt external] (0,-1.55)--(0,-1.0) node[pos=0,below,lab] {$i,0$};
    \draw[cjt line] (0,0) circle[radius=1.0];
    \draw[cjt line] (-.71,.71) .. controls (-.30,.15) and (.30,.15) .. (.71,.71);
    \node[lab,anchor=east] at (-1.06,-.15) {$A,K$};
    \node[lab,anchor=west] at (1.06,-.15) {$B,K$};
    \node[lab,anchor=south] at (0,1.04) {$C,P$};
    \node[lab,anchor=north] at (0,.22) {$D,#4$};
    \node[lab,anchor=south west] at (1.02,1.02) {#1};
\end{tikzpicture}%
}

\newcommand{\CJTLocalTraceClosure}[1]{%
\CJTSunsetVacuum{#1}{dressed}^{(0)}%
}

\newcommand{\CJTLoopWithInsertion}[5]{%
\CJTGraph{#1}{dressed}{%
    \draw[cjt line] (0,0) circle[radius=#2];
    #5%
    \node[cjt insertion,minimum size=#3] at (0,#2) {$#4$};
}%
}

\newcommand{\CJTResidualVacuum}[1]{%
\CJTLoopWithInsertion{#1}{.30}{.32cm}{\boldsymbol{\mathcal R}}{}%
}

\newcommand{\CJTVariationalAverageTadpole}{%
\CJTLoopWithInsertion{CJTColorVar}{.30}{.40cm}
{\overline{\boldsymbol\Pi}^{\mathrm S}}{%
    \draw[cjt external] (0,-.54)--(0,-.30);
}%
}

\newcommand{\CJTVariationalPotentialDiagrams}{%
V_{\mathrm{var}}
=V_0+\frac12\,\CJTDeterminant{CJTColorVar}{dressed}
-\frac18\,\CJTDoubleBubble{CJTColorVar}{dressed}
-\frac1{12}\,\CJTSunsetVacuum{CJTColorVar}{dressed}
+\frac14\,\zeta\,\CJTLocalTraceClosure{CJTColorVar}.
}

\newcommand{\CJTFamilyGraphScale}[2]{%
\begingroup
\tikzset{every picture/.append style={scale=#1}}%
#2%
\endgroup
}

\numberwithin{equation}{section}
\newcommand{\dd}{\mathrm d}
\newcommand{\tr}{\operatorname{tr}}

\theoremstyle{remark}

\renewcommand{\afterTocRuleSpace}{\clearpage}

\title{\boldmath Consistent Multi-Field Thermal Resummation I: \\From Partial Dressing to Two-Loop CJT}
\author[a]{Ji-Wei Li}
\author[a]{Zhi-Wei Wang,}
\author[a,1]{and Yu-Bo Zhao,\note{Corresponding author.}}
\affiliation[a]{School of Physics, University of Electronic Science and Technology of China, No.~2006, Xiyuan Avenue, West Hi-Tech Zone, Chengdu, China}
\emailAdd{jiweili@std.uestc.edu.cn}
\emailAdd{zhiwei.wang@uestc.edu.cn}
\emailAdd{yubo.zhao@std.uestc.edu.cn}

\abstract{
We formulate a consistent framework for thermal resummation in multi-field scalar theories based on the two-loop Cornwall--Jackiw--Tomboulis (CJT) functional and apply it to two tadpole-based resummation methods: partial dressing (PD) and hybrid partial dressing (HPD). Two issues motivate this study: PD requires momentum-overlap and lollipop corrections to reach $O(\beta^2)$ accuracy, and its direct multi-field extension suffers from path dependence. To address them, we consider the local, variational, and hybrid approximations to the two-loop CJT effective potential, with both the double-bubble and sunset skeletons retained. By comparing PD with the local CJT approximation, which shares the same gap equation, we identify the zero-momentum approximation to the sunset self-energy as the common origin of path dependence and momentum-overlap error in PD. The variational approximation varies the functional over propagators with a momentum-independent mass matrix, and its gap equation automatically determines the required momentum-overlap correction factors through a propagator-weighted momentum average of the sunset self-energy. We further show that PD with the momentum-overlap and lollipop corrections is exactly equivalent to variational CJT and hence integrable. Variational CJT thus inherits the $O(\beta^2)$ accuracy of corrected PD. Finally, we construct a path-independent extension of HPD to
any number of mixing scalars and show that it is exactly hybrid CJT, obtained by evaluating the functional at the Hartree propagator. Our framework applies at any temperature and substantially simplifies the computation by replacing field-space tadpole integration with direct evaluation of the CJT effective potential.
}

\newcommand{\MapV}[1]{{\bfseries\boldmath #1}}
\tikzset{
    cjt map/.style={font=\footnotesize, line width=.5pt},
    map box/.style={draw=black!55, fill=white, rounded corners=1.5pt, align=flush left,
        inner xsep=4pt, inner ysep=3.5pt, text width=6.8cm, anchor=north},
    map bar/.style={map box, text width=14.5cm, align=flush center},
    map key/.style={line width=1.2pt},
    map gen/.style={draw=black!60},
    map pd/.style={draw=CJTColorPD},
    map hartree/.style={draw=CJTColorHartree},
    map full/.style={draw=CJTColorFullSunset},
    map var/.style={draw=CJTColorVar},
    map arrow/.style={-{Stealth[length=1.9mm,width=1.5mm]}, line width=.6pt, draw=black!60},
    map label/.style={font=\scriptsize, text=black!70, inner sep=2pt, align=left},
}

\tikzset{
CJTApp bare/.style={draw=black,line width=.55pt,line cap=round,line join=round},
CJTApp dressed/.style={CJTApp bare,double=white,double distance=1.2pt}
}

\newcommand{\CJTAppModeMark}[1]{%
\def\CJTAppMode{#1}%
\def\CJTAppSoftMode{soft}%
\def\CJTAppHardMode{hard}%
\ifx\CJTAppMode\CJTAppSoftMode
\fill[black] (0,0) circle[radius=.050cm];%
\else
\ifx\CJTAppMode\CJTAppHardMode
\draw[CJTApp bare] (-.060,-.060)--(.060,.060)
(-.060,.060)--(.060,-.060);%
\fi
\fi
}

\newcommand{\CJTAppDeterminant}[2]{%
\begingroup
\color{black}%
\mathord{\vcenter{\hbox{%
            \begin{tikzpicture}[x=1cm,y=1cm]
                \draw[CJTApp #1] (0,0) circle[radius=.30cm];%
                \CJTAppModeMark{#2}%
            \end{tikzpicture}%
}}}%
\endgroup
}

\newcommand{\CJTAppSign}[1]{%
\kern2mm\mathord{\textcolor{black}{#1}}\kern2mm
}

\newcommand{\CJTAppHardSelfEnergy}{%
\mathord{\vcenter{\hbox{%
            \begin{tikzpicture}[x=1cm,y=1cm]
                \draw[CJTApp bare,yshift=-.55pt] (-.65,-.30)--(.65,-.30);
                \draw[CJTApp bare] (0,0) circle[radius=.30cm];
                \CJTAppModeMark{hard}
            \end{tikzpicture}%
}}}%
}

\begin{document}
\maketitle

\section{Introduction}
\label{sec:introduction}

A first-order cosmological phase transition can generate a gravitational-wave background~\cite{Caprini2020LISA} and provide the departure from equilibrium needed for baryogenesis~\cite{Morrissey2012EWBG}, so extensions of the scalar sector can be tested through complementary cosmological and collider observables~\cite{Curtin:2016,Bahl2024Improved,Bittar:2025lcr,Huang2016HiggsFactories}. Interpreting such a signal requires reliable predictions of the transition temperature, the released energy and the nucleation rate, all of which depend on the finite-temperature effective potential; fluctuations about the critical bubble also enter the nucleation prefactor~\cite{Ekstedt2022Nucleation}.

A large theoretical uncertainty in this potential comes from thermal resummation. Near a transition, thermal self-energies become comparable to the tree-level squared masses, and the fixed-loop expansion fails. Early scalar calculations resummed the daisy diagrams, and ring resummation was subsequently applied to the electroweak effective potential~\cite{Dolan:1973qd,Carrington1992Thermal}. The Parwani and Arnold--Espinosa prescriptions resum the leading thermal masses~\cite{Parwani:1991gq,Arnold:1992rz}, and an early study of the two-Higgs-doublet model (2HDM) used their difference to assess the uncertainty from higher orders~\cite{Cline:1996mga}. Renormalization-scale variation in daisy-resummed calculations can change the gravitational-wave amplitude by orders of magnitude~\cite{Croon2021Uncertainties,GouldTenkanen2021Expansion}, and different resummation prescriptions for the 2HDM predict peak amplitudes that differ by up to six~\cite{Bittar:2025lcr} and about nine~\cite{Zhao2026ThermalResummation} orders of magnitude.

Dimensional reduction matches the four-dimensional theory onto a three-dimensional effective field theory (EFT)~\cite{Braaten1995EFT}, which permits higher-order calculations and nonperturbative simulations~\cite{Kajantie1996DR,GouldTenkanen2024EFT,Lit210105528}. For two 2HDM benchmark points, both one-loop ring prescriptions gave higher critical temperatures than lattice simulations of the reduced theory~\cite{Kainulainen2019Validity}. The EFT relies, however, on a thermal scale hierarchy: in a supercooled gauge model, the broken minimum lies in the low-temperature regime although the high-temperature expansion remains accurate up to the escape point of the critical bubble~\cite{Kierkla2024Supercooled}, and higher-dimensional operators can significantly affect strong transitions~\cite{Chala2024Operators,Bernardo2025Operators}. This motivates complementary four-dimensional methods that keep the full temperature dependence, as in massive two-loop calculations without a high-temperature expansion~\cite{Funakubo2013TwoLoop,Laine2017TwoLoop,Navarrete2026Thermal}.

Partial dressing (PD) is one such method. Early electroweak calculations obtained the potential by computing its background derivative, the tadpole, with dressed propagators and integrating over the Higgs background~\cite{Dine1992Comments,Dine:1992}. PD uses a gap equation to dress the propagators while keeping tree-level background vertices, which gives the correct daisy and superdaisy combinatorics~\cite{Boyd:1993}. Subsequent work developed PD and optimized partial dressing into practical methods for beyond-the-Standard-Model phase transitions~\cite{Curtin:2016,Curtin2024Tadpole}, dressed the gauge boson and ghost propagators in spontaneously broken gauge theories~\cite{Munzenberg2026Superdaisy}, and found a screened-mass potential to match PD for dark-sector inverse phase transitions~\cite{Cervantes2026InversePhaseTransitions}. Ref.~\cite{Bahl2024Improved} extended PD to mixing scalars, with applications to the 2HDM~\cite{Bittar:2025lcr}. In conformal and non-conformal 2HDMs, we found that this multi-field PD tadpole has a nonzero curl, so the integrated potential depends on the path: for the benchmarks tested, changing the path shifts the transition temperatures by up to about $7\%$ and the peak gravitational-wave amplitude by up to a factor of $2.7$~\cite{Zhao2026ThermalResummation}. Hybrid partial dressing (HPD), formulated for one field and for two fields without mixing, combines a Hartree gap with the two-loop vacuum sunset, keeping its full temperature dependence and coupled loop momenta~\cite{Berthiaume2026Hybrid}.

These tadpole-based prescriptions raise two linked consistency questions. The first is path dependence: with several background fields, a prescribed dressed tadpole need not be a gradient. The second is momentum overlap: the zero-momentum self-energy in the PD gap replaces the coupled loop integrals of a sunset tadpole by a factorized expression, an approximation that already missed logarithmic contributions from overlapping loop momenta in electroweak superdaisy calculations~\cite{Espinosa:1993}. Restoring the overlap requires channel-dependent overlap factors~\cite{Boyd:1993,Bahl2024Improved,Berthiaume2026Hybrid}, and an alternative prescription retains the momentum dependence of the zero-mode self-energy in the resummed tadpole~\cite{Qiu2026ImprovedPartialDressing}. The derivative of a cubic sunset vertex yields a separate contribution, the lollipop~\cite{Boyd:1992,Boyd:1993}. PD needs both the overlap correction and the lollipop to reach \(O(\beta^2)\) accuracy in the high-temperature expansion, where $\beta=\lambda T/(16\pi M)$ for a typical quartic coupling $\lambda$ and soft mass $M$ (Section~\ref{sec:mot-overlap}). For mixing scalars, the integrability of the corrected tadpole must also be established. These requirements motivate a common framework that determines the gap equation and the overlap and lollipop corrections together.

The Cornwall--Jackiw--Tomboulis (CJT) functional provides such a framework~\cite{Cornwall1974Effective}.
It extends to field theory the link between a self-consistent propagator and a stationary thermodynamic potential established in many-body theory~\cite{LuttingerWard1960,Baym1962Conserving}.
Once the two-particle-irreducible (2PI) vacuum skeletons are specified, variation with respect to the propagator gives the gap equation.
Evaluating the functional at its solution gives the potential, whose background derivative is the tadpole.
The double-bubble truncation (Hartree CJT) yields the self-consistent thermal mass and, for mixing scalars, a thermal mass matrix~\cite{AmelinoCameliaPi1993Potential,AmelinoCameliaPi1993Hartree,Banik2026Hartree}.
The gap equations can be renormalized with vacuum counterterms~\cite{vanHees2002Theory,Blaizot2004Renormalization}. Solving the two-loop equations with the momentum-dependent sunset gives the effective potential in the broken phase~\cite{Marko2012TwoLoop}, and a real-time 2PI calculation for a strong transition in the Abelian Higgs model gave the next-to-leading-order potential~\cite{Klose2026StrongTransitions}. For mixing scalars, however, the momentum-dependent gap equation is difficult to solve directly, which motivates approximations with a momentum-independent mass matrix, as in PD and HPD.

The connection with PD was first studied for a single scalar in the high-temperature expansion~\cite{Boyd:1993}: Hartree CJT reproduces the partially dressed tadpole, and the complete two-loop truncation, which also retains the sunset, adds the lollipop when momentum overlap is neglected.
A more complete CJT treatment of the overlap was suggested there but left open.
Later work developed related constructions.
The two-particle-point-irreducible (2PPI) expansion resums local mass insertions and includes the sunset at two loops~\cite{Smet2002TwoPPI}.
Local gap equations were obtained by evaluating the self-energy at zero external momentum~\cite{Bordag2001BeyondSuperDaisy,Reinosa2012BareParameters}.
A comparison with the full two-loop equations in the $O(N)$ model showed that the gradient of the potential evaluated at the local propagator contains an extra term~\cite{Marko2015Localized}.
A hybrid calculation in the same model evaluated the two-loop functional at the Hartree propagator~\cite{Marko2013Hybrid}.
Rayleigh--Ritz variation with trial masses has also been applied to thermal masses in the Abelian Higgs model and to symmetry nonrestoration in a two-scalar theory~\cite{AmelinoCamelia1994Variational,AmelinoCamelia1996RayleighRitz}.
These studies provide the basis for examining how PD and HPD fit within the CJT framework, but two questions remain open: how the functional determines the overlap factors, and whether the corrected tadpole is integrable for mixing scalars.

Here we present, to our knowledge, the first systematic CJT analysis of PD and HPD for any number of mixing scalars without a high-temperature expansion, retaining the double-bubble and sunset skeletons. We consider three approximations to the two-loop CJT effective potential. The local approximation (\emph{local CJT}) evaluates the sunset self-energy at zero external momentum and shares its gap equation with PD. Comparing the two tadpoles at this common propagator, we find that PD misses the lollipop and retains the sunset only through a zero-momentum self-energy insertion. This insertion factorizes the two loop integrals and is also the source of the path dependence of multi-field PD. The variational approximation (\emph{variational CJT}) varies the functional over propagators with a momentum-independent mass matrix. Its gap equation automatically determines the overlap factors at arbitrary temperature through a propagator-weighted momentum average of the sunset self-energy. PD with the overlap and lollipop corrections (\emph{corrected PD}) is exactly equivalent to variational CJT and hence integrable; variational CJT in turn inherits its $O(\beta^2)$ accuracy. The hybrid approximation (\emph{hybrid CJT}) evaluates the functional at the Hartree propagator and is exactly a path-independent extension of HPD to mixing scalars. Every CJT potential is evaluated directly at the background point, without field-space tadpole integration. The companion paper~\cite{CompanionII} analyses the errors from the propagator approximations and from the omitted skeletons, such as the three-loop basketball~\cite{Andersen2000Basketball,Berges2005RenormalizedThermodynamics}.

The paper is organized as follows. Section~\ref{sec:landscape} places the prescriptions in one landscape and states the main result for each. Section~\ref{sec:motivation} introduces the issues of path dependence, momentum overlap and scalar mixing. Section~\ref{sec:cjt} develops the common CJT framework, with the Hartree and full two-loop truncations. Section~\ref{sec:cjt-interpretation} relates PD to local CJT and HPD to hybrid CJT and derives the curl of the multi-field PD tadpole. Section~\ref{sec:variational} constructs variational CJT and proves its equivalence to corrected PD. Section~\ref{sec:summary} collects the results and working expressions, Section~\ref{sec:conclusions} concludes, and Appendix~\ref{app:integrals} gives the thermal loop functions and their limits.

\section[Overview of resummation schemes]{Overview of resummation schemes}
\label{sec:landscape}

\begin{figure}[tbp]
    \centering
    \includegraphics[trim=0 14pt 0 7pt,clip,width=.945\linewidth,height=.74\textheight,keepaspectratio]{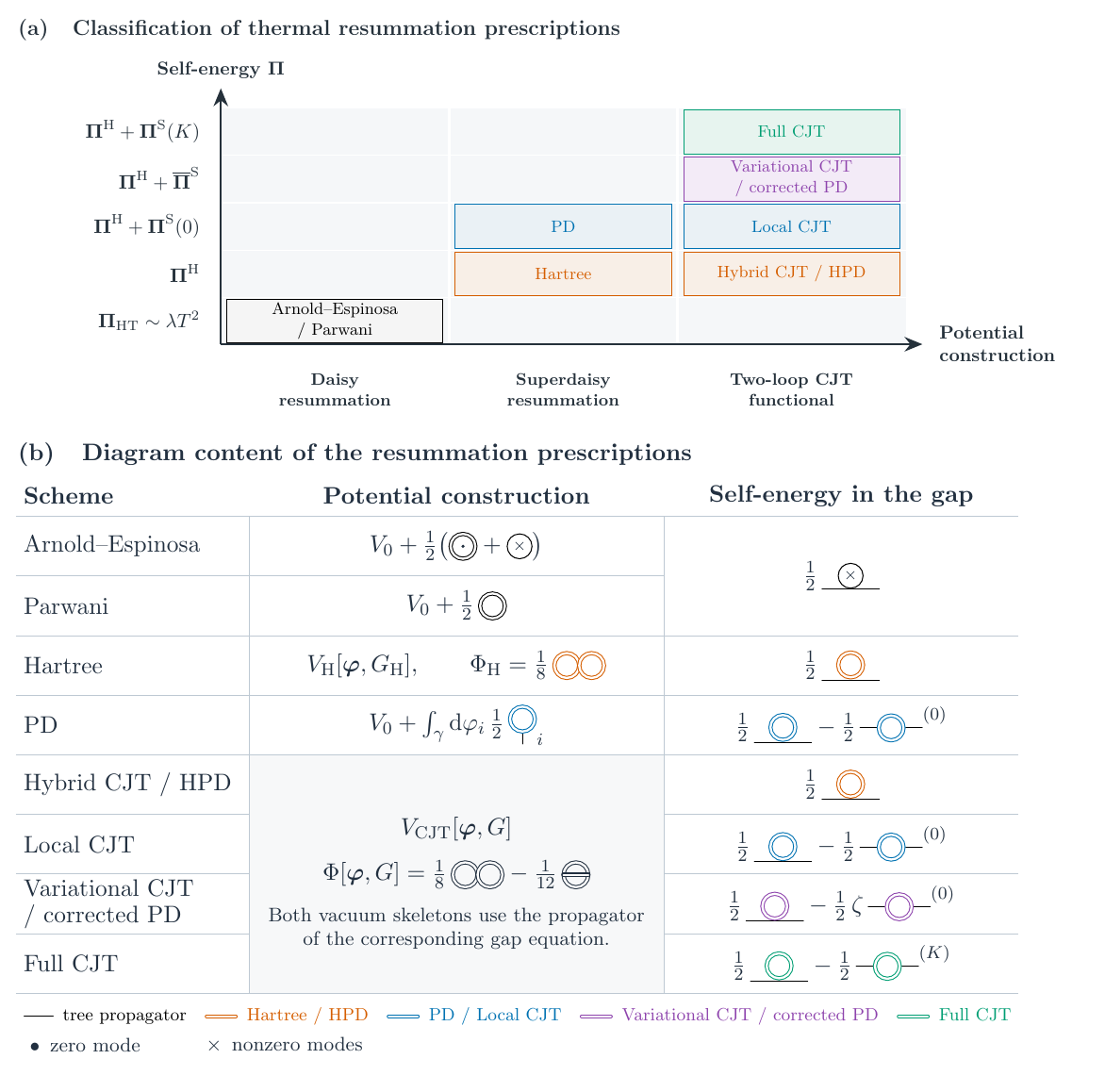}
    \let\small\footnotesize
    \setlength{\abovecaptionskip}{5pt}
    \caption{Thermal-resummation landscape. Panel~(a) classifies the prescriptions by gap self-energy (rows) and potential construction (columns). Panel~(b) pairs each potential construction with the self-energy that determines its propagator.
	The hard tadpole supplies the leading thermal mass correction $\boldsymbol\Pi_{\mathrm{HT}}\sim\lambda T^2$ to the zero mode in Arnold--Espinosa and to all Matsubara modes in Parwani (black double lines). PD integrates the dressed one-loop tadpole along a path $\gamma$ in field space. The four CJT schemes in the shaded cell evaluate the same two-loop functional with their respective gap propagators.
	The coefficients $1/8$ and $-1/12$ are the weights of the double-bubble and sunset skeletons in $\Phi$, respectively.
	The superscripts $(0)$ and $(K)$ specify the external momentum of the self-energy bubble. In the variational CJT row, $\zeta$ denotes the overlap factor $\zeta_{ABCD}$ for each channel.}
    \label{fig:resummation-landscape}
\end{figure}
In this section, we organize the resummation prescriptions considered in this work into a single landscape and summarize our main results, which are derived in Sections~\ref{sec:cjt}--\ref{sec:variational}.

Figure~\ref{fig:resummation-landscape}(a) classifies the resummation prescriptions by the self-energy used to dress the propagator (rows) and by the construction of the effective potential (columns).
In the bottom row, the Arnold--Espinosa and Parwani prescriptions use the leading thermal mass correction $\boldsymbol\Pi_{\mathrm{HT}}\sim\lambda T^2$.
In the next row, Hartree and hybrid CJT (HPD) share the Hartree self-energy $\boldsymbol\Pi^{\mathrm H}$.
The upper three rows also include the sunset self-energy.
PD and local CJT use its value at zero external momentum, $\boldsymbol\Pi^{\mathrm S}(0)$.
Variational CJT (corrected PD) uses its propagator-weighted average, $\overline{\boldsymbol\Pi}^{\mathrm S}$, while full CJT keeps its full momentum dependence, $\boldsymbol\Pi^{\mathrm S}(K)$.
From left to right, the columns correspond to daisy resummation, superdaisy resummation and evaluation of the two-loop CJT functional.

Panel~(b) shows the diagrams that enter the potential and the gap self-energy for each prescription.
The Hartree functional $V_{\mathrm H}$ contains only the double-bubble vacuum skeleton.
PD constructs the potential by integrating its dressed one-loop tadpole along a path $\gamma$ in background-field space.
The four CJT prescriptions in the shaded block evaluate the same two-loop functional, which contains both the double-bubble and sunset vacuum skeletons, and differ only in the propagator at which they evaluate it.
Hybrid, local and variational CJT use a propagator of the form $\mathbf G_{\mathbf M^2}(K)=(K^2\mathbf{1}+\mathbf M^2)^{-1}$, with the momentum-independent mass matrix $\mathbf M^2$ determined by the gap equation using the self-energy in the right-hand column; for hybrid CJT this is the Hartree self-energy alone, so the sunset enters its potential but not its gap equation.
Full CJT determines $\mathbf G(K)$ by imposing stationarity with respect to independent variations of the propagator at each momentum (Section~\ref{sec:cjt}).
The colours of the dressed lines identify the corresponding gap prescriptions.
Throughout the panel, $V_0$ denotes the tree-level potential, and field-independent additive constants are implicit.

Sections~\ref{sec:cjt-interpretation} and~\ref{sec:variational} relate the tadpole-based prescriptions to their CJT counterparts in the same rows.
In the blue row, comparing PD with local CJT, which shares its gap equation, identifies the zero-momentum approximation to the sunset self-energy, marked $(0)$ in panel~(b), as the common origin of the momentum-overlap error and the path dependence of PD (Sections~\ref{sec:pd-cjt} and~\ref{sec:pd-curl}). In the purple row, stationarity with respect to the mass matrix replaces this approximation by a propagator-weighted momentum average of the sunset self-energy, which automatically determines the overlap factors $\zeta$ multiplying the zero-momentum bubble in panel~(b) (Section~\ref{sec:variational-gap}). With the resulting propagator, the dressed one-loop tadpole and the lollipop sum to the gradient of $V_{\mathrm{var}}-V_0$, so corrected PD is exactly variational CJT and hence integrable, and variational CJT inherits its $O(\beta^2)$ accuracy in the high-temperature expansion (Section~\ref{sec:variational-potential}). In the orange row, the dressed one-loop tadpole is the gradient of $V_{\mathrm H}-V_0$, and adding the vacuum sunset evaluated at the same Hartree propagator gives $V_{\mathrm{HPD}}=V_{\mathrm{hyb}}$, a path-independent potential for any number of mixing scalars (Sections~\ref{sec:hartree} and~\ref{sec:hpd-cjt}).

\section[Motivation]{Motivation}
\label{sec:motivation}

At high temperature, thermal corrections to scalar masses can become large enough to require resummation in the effective potential~\cite{Parwani:1991gq,Arnold:1992rz,Boyd:1993,Curtin:2016}.
In this regime, diagrams with successive thermal self-energy insertions can contribute at the same parametric order and must therefore be resummed.
Different resummation prescriptions differ in how these contributions are incorporated into the effective potential.
Section~\ref{sec:mot-pd} reviews how partial dressing (PD) resums the potential by integrating the dressed tadpole~\cite{Boyd:1993,Curtin:2016,Bahl2024Improved}. It also explains why this integral can depend on the path for several background fields~\cite{Zhao2026ThermalResummation}.
Section~\ref{sec:mot-overlap} examines the role of momentum overlap in the sunset contribution to the tadpole~\cite{Boyd:1993}.
Section~\ref{sec:mot-hpd} discusses how hybrid partial dressing (HPD) incorporates the vacuum sunset~\cite{Berthiaume2026Hybrid}. We then extend the prescription to theories with scalar mixing.
Each subsection states the question it raises and points to the section that answers it: Section~\ref{sec:pd-curl} for the path dependence, Section~\ref{sec:variational} for the overlap and lollipop corrections, and Sections~\ref{sec:hartree} and~\ref{sec:hpd-cjt} for HPD with mixing.

\subsection[Path dependence of multi-field partial dressing]{Path dependence of multi-field partial dressing}
\label{sec:mot-pd}

Partial dressing (PD) defines the effective potential by integrating the one-loop tadpole evaluated with propagators dressed by a gap equation, as in Refs.~\cite{Boyd:1993,Bahl2024Improved,Bittar:2025lcr}.
For a single background field, this integral defines the potential up to an additive constant. In the direct multi-field extension, however, the integral generally depends on the path, as we found in Ref.~\cite{Zhao2026ThermalResummation}. Here we briefly review the multi-field PD prescription and identify the origin of this path dependence.

Throughout this work we consider $N$ real scalar fields with a general quartic potential, so that the background may mix all field directions. Let $\boldsymbol\varphi=(\varphi_1,\ldots,\varphi_N)$ be a constant background, $V_0(\boldsymbol\varphi)$ the tree-level potential, and $i,j,k,l,\dots=1,\ldots,N$ indices in the original field basis, summed when repeated, with $\partial_i\equiv\partial/\partial\varphi_i$. The tree-level mass matrix and couplings are
\begin{equation}
    m^2_{ij}=\partial_i\partial_jV_0,\qquad
    c_{ijk}=\partial_im^2_{jk},\qquad
    \lambda_{ijkl}=\partial_i\partial_jm^2_{kl},
    \label{eq:mot-tree-tensors}
\end{equation}
where $c_{ijk}$ and $\lambda_{ijkl}$ are the cubic and quartic vertices of the fluctuations about $\boldsymbol\varphi$; for a quartic potential, $\lambda_{ijkl}$ is background independent, so $c_{ijk}$ depends at most linearly on $\boldsymbol\varphi$. Let the orthogonal matrix $\mathbf u=(u_{ia})$ diagonalize $\mathbf m^2=(m^2_{ij})$, $\mathbf u^T\mathbf m^2\mathbf u=\operatorname{diag}(m_a^2)$, with $a=1,\ldots,N$ labelling the tree-level eigenstates. The off-diagonal entries of $\mathbf m^2$ make $\mathbf u$ background dependent; this rotation is the mixing considered throughout. The one-loop potential at temperature $T$ is~\cite{Coleman:1973jx,Dolan:1973qd}
\begin{equation}
    V=V_0+V_1,\qquad V_1=\frac12\sum_a\mathcal J(m_a^2)=\frac12\,\CJTDeterminant{black}{bare},\qquad
    \mathcal J(m^2)=\int_K\ln(K^2+m^2).
    \label{eq:mot-one-loop}
\end{equation}
We use $\int_K\equiv T\sum_{n}\int d^3k/(2\pi)^3$ for the sum-integral over bosonic Euclidean momenta $K=(2\pi nT,\mathbf k)$. The loop integrals are renormalized in the $\overline{\mathrm{MS}}$ scheme at a fixed scale $\bar\mu$. More details of these loop integrals are given in Appendix~\ref{app:integrals}. In graphs, single and double lines denote tree-level and dressed propagators, and each graph contains its couplings while numerical factors stand outside.

The multi-field PD gap equation is obtained by differentiating the one-loop potential~\eqref{eq:mot-one-loop} twice and then replacing the tree-level spectrum by a dressed one~\cite{Bahl2024Improved}:
\begin{equation}
    \CJTGapPD{\mathbf M^2}=\mathbf m^2+\boldsymbol\Pi[\CJTGapPD{\mathbf M^2}],\qquad
    \Pi_{ij}[\CJTGapPD{\mathbf M^2}]=\left.\partial_i\partial_jV_1\right|_{\mathbf m^2\to\CJTGapPD{\mathbf M^2}}.
    \label{eq:mot-gap}
\end{equation}
The dressed mass matrix $\CJTGapPD{\mathbf M^2}$ has eigenvalues $\CJTGapPD{M_A^2}$ and orthogonal eigenvector matrix $\CJTGapPD{\mathbf U}=(\CJTGapPD{U_{iA}})$, $\CJTGapPD{\mathbf U}^T\CJTGapPD{\mathbf M^2}\CJTGapPD{\mathbf U}=\operatorname{diag}(\CJTGapPD{M_A^2})$, with $A=1,\ldots,N$ labelling the dressed eigenstates.
Blue marks this PD solution. Since the prescriptions below solve different gap equations, colour identifies the gap equation used to obtain each mass, rotation or propagator: orange for Hartree (Section~\ref{sec:mot-hpd}), green for full CJT (Section~\ref{sec:sunset}) and purple for variational CJT (Section~\ref{sec:variational}); uncoloured dressed symbols stand for any of these spectra.

To evaluate the self-energy~\eqref{eq:mot-gap}, we use the
propagator $G_A(K)=(K^2+M_A^2)^{-1}$ and the loop integrals
\begin{equation}
    \begin{aligned}
        \mathcal I^{(1)}(M_A^2)&=\int_KG_A(K),\\
        \mathcal I^{(2)}(M_A^2,M_B^2)&=\int_KG_A(K)G_B(K).
    \end{aligned}
    \label{eq:mot-loop-integrals}
\end{equation}
Rotating the internal indices of the tree-level vertices to the dressed
basis gives $c_{i,AB}=c_{ijk}\CJTGapPD{U_{jA}}\CJTGapPD{U_{kB}}$ and
$\lambda_{ij,AB}=\lambda_{ijkl}\CJTGapPD{U_{kA}}\CJTGapPD{U_{lB}}$. The resulting self-energy,
derived in Section~\ref{sec:pd-cjt}, is
\begin{equation}
    \begin{aligned}
        \Pi_{ij}
        &=\frac12\sum_A\lambda_{ij,AA}\,
        \mathcal I^{(1)}(\CJTGapPD{M_A^2})
        -\frac12\sum_{A,B}c_{i,AB}c_{j,AB}\,
        \mathcal I^{(2)}(\CJTGapPD{M_A^2},\CJTGapPD{M_B^2})
        \\[2pt]
        &=\underbrace{
            \frac12\,\CJTSelfTadpole{CJTColorPD}{dressed}_{ij}
        }_{\Pi^{\mathrm H}_{ij}}
        \;\underbrace{
            -\frac12\,\CJTBubbleZero{CJTColorPD}{dressed}_{ij}
        }_{\Pi^{\mathrm S}_{ij}(0)}.
    \end{aligned}
    \label{eq:mot-pd-self-energy}
\end{equation}
Here $\Pi^{\mathrm H}_{ij}$ is the momentum-independent Hartree self-energy, and $\Pi^{\mathrm S}_{ij}(0)$ is the sunset self-energy at zero external momentum, indicated by $(0)$ on the bubble.
This zero-momentum prescription follows from differentiating with respect to a constant background in Eq.~\eqref{eq:mot-gap}.
In the CJT formulation below, we will see that these self-energy diagrams arise by cutting one propagator in the double-bubble and sunset vacuum diagrams, respectively (Eqs.~\eqref{eq:cjt-hartree-self-energy} and~\eqref{eq:cjt-sunset-self-energy}), and that the PD gap equation~\eqref{eq:mot-gap} is the two-loop CJT gap equation with the sunset self-energy evaluated at zero external momentum (Section~\ref{sec:pd-cjt}).

We now use the gap solution of Eq.~\eqref{eq:mot-gap} to dress the one-loop tadpole. In PD, we first differentiate the potential using the tree-level spectrum and then replace the masses and mixing matrix by their dressed values. Using $\mathcal J'(m_a^2)=\mathcal I^{(1)}(m_a^2)$ in the one-loop potential~\eqref{eq:mot-one-loop} gives
\begin{equation}
    \begin{aligned}
        T_i^{\mathrm{PD}}
        &\equiv\left.\partial_i V\right|_{(m_a^2,\mathbf u)\to(\CJTGapPD{M_A^2},\CJTGapPD{\mathbf U})}\\
        &=\partial_iV_0+
          \left.\frac12\sum_a(\partial_i m_a^2)\,\mathcal I^{(1)}(m_a^2)
          \right|_{(m_a^2,\mathbf u)\to(\CJTGapPD{M_A^2},\CJTGapPD{\mathbf U})}\\
        &=\partial_iV_0+\frac12\sum_Ac_{i,AA}\,\mathcal I^{(1)}(\CJTGapPD{M_A^2})
          =\partial_iV_0+\frac12\,\CJTTadpole{CJTColorPD}{dressed}_i.
    \end{aligned}
    \label{eq:mot-pd-tadpole}
\end{equation}
To perform the replacement, we use the Feynman--Hellmann relation
$\partial_i m_a^2=(\mathbf u^T\partial_i\mathbf m^2\,\mathbf u)_{aa}$.
After dressing, the loop contains the dressed propagator, while the
vertex remains the tree-level cubic vertex rotated into the dressed
mass basis,
$c_{i,AA}=c_{ijk}\CJTGapPD{U_{jA}}\CJTGapPD{U_{kA}}
=(\CJTGapPD{\mathbf U}^T\partial_i\mathbf m^2\CJTGapPD{\mathbf U})_{AA}$.

To understand the role of this tree-level vertex, we compare with full dressing (FD), which inserts the same gap solution into the potential before differentiation,
\begin{align}
    V_{\mathrm{FD}}
    &\equiv\left.V\right|_{(m_a^2,\mathbf u)\to(\CJTGapPD{M_A^2},\CJTGapPD{\mathbf U})}
    =V_0+\frac12\,\CJTDeterminant{CJTColorPD}{dressed},
    \label{eq:mot-fd}\\
    \partial_iV_{\mathrm{FD}}
    &=\partial_iV_0+\frac12\sum_A
    \partial_i\CJTGapPD{M_A^2}\,
    \mathcal I^{(1)}(\CJTGapPD{M_A^2})
    =\partial_iV_0+\frac12\,
    \CJTDressedVertexTadpole{CJTColorPD}{dressed}_i.
    \label{eq:mot-fd-tadpole}
\end{align}
The derivative now acts on the background dependence of the gap solution, producing the dressed vertex
$\partial_i\CJTGapPD{\mathbf M^2}=\partial_i\mathbf m^2+\partial_i\boldsymbol\Pi$,
marked by the filled dot.
As the name \emph{partial dressing} suggests, PD dresses the propagator while retaining the tree-level vertex
$c_{i,AA}=(\CJTGapPD{\mathbf U}^T\partial_i\mathbf m^2\CJTGapPD{\mathbf U})_{AA}$,
expressed in the dressed mass basis.
FD replaces this vertex with
$\partial_i\CJTGapPD{M_A^2}=(\CJTGapPD{\mathbf U}^T\partial_i\CJTGapPD{\mathbf M^2}\CJTGapPD{\mathbf U})_{AA}$.
This additional vertex dressing miscounts the daisy and superdaisy diagrams, counting the two-loop double-bubble contribution to the potential twice~\cite{Boyd:1993,Espinosa1992ScalarTransition,Quiros1993Daisy}; the Hartree potential~\eqref{eq:cjt-hartree-potential} removes exactly this extra copy (Section~\ref{sec:hartree}).
Keeping the vertex at tree level, as in PD, gives the correct combinatorial factors for these diagrams, as shown in Refs.~\cite{Boyd:1993,Curtin:2016}.
Section~\ref{sec:cjt-general} shows that this partially dressed structure follows from stationarity: the tadpole~\eqref{eq:cjt-tadpole} of any stationary CJT potential has dressed propagators and tree-level vertices.

For several background fields, the PD potential is reconstructed by
integrating the dressed tadpole~\eqref{eq:mot-pd-tadpole} along a
path $\gamma$ ending at $\boldsymbol\varphi$, following
Ref.~\cite{Bahl2024Improved}. Up to a field-independent constant,
this gives
\begin{equation}
    \begin{aligned}
        V_{\mathrm{PD}}(\boldsymbol\varphi)
        &= \int_\gamma d\varphi_i\,
           \left.\partial_i V\right|_{\mathbf m^2\to
           \CJTGapPD{\mathbf M^2}} \\[2pt]
        &= V_0 + \int_\gamma d\varphi_i\,\frac12\,
           \CJTTadpole{CJTColorPD}{dressed}_i.
    \end{aligned}
    \label{eq:mot-pd-potential}
\end{equation}
The tree-level term integrates to $V_0$ along any path. The line integral defines a path-independent potential if the dressed tadpole is a gradient.
Since the undressed one-loop tadpole has this property, one might expect dressing the masses and mixing matrix to preserve it.
However, directly differentiating Eq.~\eqref{eq:mot-pd-tadpole} gives
\begin{equation}
    \partial_iT_j^{\mathrm{PD}}-\partial_jT_i^{\mathrm{PD}}
    =\frac12\Big[
        (\partial_j\mathcal I_{kl})(\partial_i\Pi_{kl})
        -(\partial_i\mathcal I_{kl})(\partial_j\Pi_{kl})
    \Big],
    \label{eq:mot-pd-curl}
\end{equation}
where $\mathcal I_{kl}=\sum_A\CJTGapPD{U_{kA}}\CJTGapPD{U_{lA}}\,
    \mathcal I^{(1)}(\CJTGapPD{M_A^2})$.
This curl is generically nonzero for two or more background fields, as found in Ref.~\cite{Zhao2026ThermalResummation}, so the gradient property is lost under the PD replacement.

Consequently, different paths between the same endpoints can give different potential differences.
The vacuum-energy difference that drives the phase transition therefore inherits this ambiguity.
We will show in Section~\ref{sec:pd-curl} that the Hartree self-energy drops out of this curl, so the path dependence originates entirely in the zero-momentum sunset self-energy, as expressed in Eq.~\eqref{eq:interp-pd-sunset-curl}.
This reveals a mismatch between the PD tadpole and its gap equation. Section~\ref{sec:pd-cjt} shows that PD solves the local CJT gap equation, but its tadpole omits the lollipop and the propagator remainder $\Delta_i$ from the gradient~\eqref{eq:interp-local-tadpole-diagrams} of the local CJT potential. In the companion paper, we show that the error induced by this path dependence enters at $O(\beta^2)$~\cite{CompanionII}. Here $\beta=\lambda T/(16\pi M)$, for a typical quartic coupling $\lambda$ and soft mass $M$, controls the resummed expansion~\cite{Berthiaume2026Hybrid}.

PD also has other sources of error at the same order. Although it correctly resums the daisy and superdaisy diagrams, its partial resummation of the sunset suffers from a momentum-overlap error, and it omits the lollipop contribution. Both the momentum-overlap correction and the lollipop are therefore needed to reach $O(\beta^2)$ accuracy, as established in Ref.~\cite{Boyd:1993} and discussed next in Section~\ref{sec:mot-overlap}.

\subsection[Momentum overlap in sunset tadpoles]{Momentum overlap in sunset tadpoles}
\label{sec:mot-overlap}

Dressing the propagators in Eq.~\eqref{eq:mot-pd-tadpole} leaves the background leg attached to a tree-level cubic vertex, so it cannot generate the lollipop, whose background leg attaches to a quartic vertex~\cite{Boyd:1992}. This dressing does generate the sunset tadpole, but miscounts its contribution. To obtain a momentum-independent mass matrix, PD evaluates the sunset self-energy of Eq.~\eqref{eq:mot-pd-self-energy} at a single external momentum, $K=0$, whereas the self-energy insertion in the tadpole is integrated over the loop momentum it carries. We now examine how setting $K=0$ leads to the momentum-overlap error and how to correct it.

\begin{figure}[tbp]
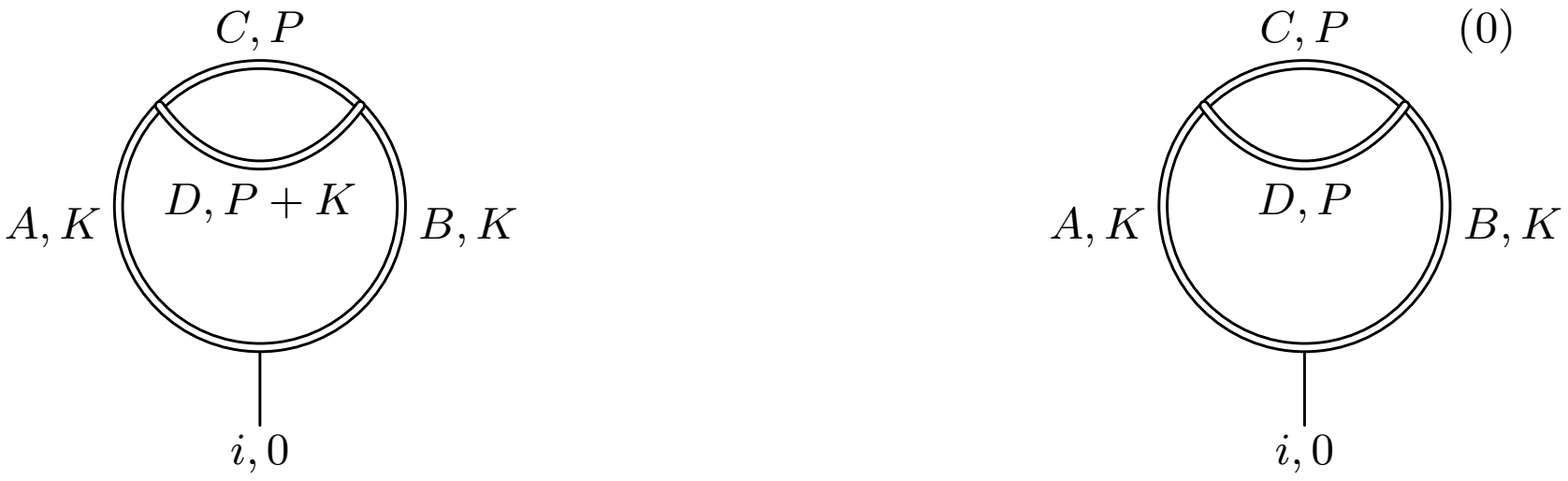

    \centering
    \begin{minipage}[t]{0.42\textwidth}
        \centering
        \CJTOverlapPanel{black}{dressed}{P+K}
        \par\smallskip\small (a) Sunset tadpole: $\mathcal H^{(4)}_{ABCD}$
    \end{minipage}\hspace{0.06\textwidth}
    \begin{minipage}[t]{0.42\textwidth}
        \centering
        \CJTOverlapPanel[$(0)$]{black}{dressed}{P}
        \par\smallskip\small (b) PD, bubble at $K=0$: $\mathcal I^{(2)}_{AB}\,\mathcal I^{(2)}_{CD}$
    \end{minipage}
    \caption{The two contractions~\eqref{eq:mot-overlap-contractions}. The expressions below the diagrams give their loop integrals. Lines are labelled by dressed eigenstate and momentum. In (a) the outer momentum $K$ flows through the bubble; in (b) the bubble is evaluated at zero external momentum and the integrations factorize.}
    \label{fig:mot-overlap}
\end{figure}

With independent loop momenta $K,P$ and $\int_{K,P}\equiv\int_K\int_P$, we define the momentum-dependent bubble integral
\begin{equation}
    \mathcal B_{CD}(K)\equiv\int_PG_C(P)G_D(P+K),
    \qquad
    \mathcal B_{CD}(0)=\mathcal I^{(2)}(M_C^2,M_D^2).
    \label{eq:mot-bubble}
\end{equation}
PD replaces $\mathcal B_{CD}(K)$ by its zero-momentum value $\mathcal B_{CD}(0)$ in the self-energy bubble. Figure~\ref{fig:mot-overlap} compares the resulting sunset tadpole with the full sunset tadpole. As the diagrams show, the vertices and combinatorial factors are the same; the difference lies entirely in the loop integrals. Writing $\mathcal I^{(2)}_{AB}\equiv\mathcal I^{(2)}(M_A^2,M_B^2)$, these integrals are
\begin{equation}
    \begin{aligned}
        \text{Sunset tadpole:}\quad
        &\mathcal H^{(4)}_{ABCD}
        \equiv\mathcal H^{(4)}(M_A^2,M_B^2,M_C^2,M_D^2)
        \\
        &\phantom{\mathcal H^{(4)}_{ABCD}}
        =\int_KG_A(K)\,G_B(K)\,\mathcal B_{CD}(K),
        \\[2pt]
        \text{PD:}\quad
        &\mathcal I^{(2)}_{AB}\,\mathcal I^{(2)}_{CD}
        =\int_KG_A(K)\,G_B(K)\,\mathcal B_{CD}(0).
    \end{aligned}
    \label{eq:mot-overlap-contractions}
\end{equation}
In the full sunset tadpole, the bubble $\mathcal B_{CD}(K)$ carries the outer momentum $K$, so the two loop integrations are coupled. Evaluating the bubble at zero external momentum removes this dependence and factorizes the integrations into $\mathcal I^{(2)}_{AB}\,\mathcal I^{(2)}_{CD}$, as in PD.

PD generates the sunset tadpole by inserting the sunset self-energy from its gap equation into the one-loop tadpole. The momentum-overlap error can therefore be corrected by multiplying the sunset self-energy by an appropriate factor. In the dressed basis, matching the two contractions~\eqref{eq:mot-overlap-contractions} fixes this factor for each channel,
\begin{equation}
    \boxed{
        \zeta_{ABCD}
        =\frac{\mathcal H^{(4)}_{ABCD}}
        {\mathcal I^{(2)}_{AB}\,\mathcal I^{(2)}_{CD}}.
    }
    \label{eq:mot-zeta}
\end{equation}
Here $A,B$ label the outer lines carrying $K$ and $C,D$ the two lines of the bubble, as in Figure~\ref{fig:mot-overlap}. Multiplying each sunset channel in the dressed-basis form of Eq.~\eqref{eq:mot-pd-self-energy} by the corresponding $\zeta_{ABCD}$ then corrects the sunset-tadpole contribution. Ref.~\cite{Bahl2024Improved} made the same direct comparison of the sunset tadpole and its PD approximation for two mixing scalars. In our notation their prescription replaces the zero-momentum bubble $\mathcal I^{(2)}_{CD}$ by $\mathcal H^{(4)}_{ABCD}/\mathcal I^{(2)}_{AB}=\zeta_{ABCD}\,\mathcal I^{(2)}_{CD}$ in each channel. In an analysis of PD for two scalars on a background without mixing, Ref.~\cite{Berthiaume2026Hybrid} obtained $\zeta_{AACD}$ as the ratio of the full to the factorized loop integral. Eq.~\eqref{eq:mot-zeta} extends this matching to any number of mixing scalars and gives the overlap factor at arbitrary temperature for every channel $ABCD$. In all these cases, however, the overlap factors are fixed by matching, whereas we show below that variational CJT yields the same factors automatically.

In the high-temperature limit, the overlap factors~\eqref{eq:mot-zeta} reduce to simple functions of the masses. Using the integrals in Appendix~\ref{app:thermal-limits}, we obtain
\begin{equation}
    {
    \boxed{
        \begin{aligned}
            \zeta_{ABCD}
            &\simeq\frac{M_C+M_D}
            {M_B-M_A}
            \ln\frac{M_B+M_C+M_D}
            {M_A+M_C+M_D},
            \qquad M_A\ne M_B,\\
            \zeta_{AACD}
            &\simeq\frac{M_C+M_D}
            {M_A+M_C+M_D},
            \qquad \zeta_{AAAA}\simeq\frac23.
    \end{aligned}}}
    \label{eq:var-high-temperature-zeta}
\end{equation}
The equal-mass limit recovers the factor $2/3$ of Ref.~\cite{Boyd:1993}, the correction that, with the lollipop, brings PD to $O(\beta^2)$ accuracy~\cite{Curtin:2016}. The second line reproduces the unequal-mass factors of Ref.~\cite{Berthiaume2026Hybrid}; for example, $\zeta_{1122}\simeq 2M_2/(M_1+2M_2)$. The first line of Eq.~\eqref{eq:var-high-temperature-zeta} gives the high-temperature overlap factor for unequal masses on the two outer lines ($M_A\ne M_B$), a result absent from the unmixed two-scalar calculation of Ref.~\cite{Berthiaume2026Hybrid}. In the corrected gap equation of Section~\ref{sec:variational-gap}, this factor enters the off-diagonal components that determine the dressed mixing.

The question is then how to incorporate these diagrammatic corrections while ensuring that the resulting multi-field tadpole is integrable. The two problems are linked: Section~\ref{sec:pd-cjt} shows that the overlap correction to the sunset tadpole is the propagator remainder $\Delta_i$ of Eq.~\eqref{eq:interp-local-tadpole-diagrams}, and Section~\ref{sec:pd-curl} that $-\dd\Delta$, with $\Delta\equiv\Delta_i\,\dd\varphi_i$, gives the curl that remains after the lollipop is added. In Section~\ref{sec:variational}, we obtain the corrected gap equation and the tadpole from the same CJT functional, retaining the double-bubble and sunset diagrams. Varying this functional with respect to the momentum-independent mass matrix gives a gap equation, Eq.~\eqref{eq:var-dressed-gap}, in which a propagator-weighted momentum average of the sunset self-energy yields precisely the overlap factors~\eqref{eq:mot-zeta}. At the stationary solution, differentiating the potential with respect to the background fields gives exactly the PD tadpole evaluated with the corrected gap, plus the lollipop, Eq.~\eqref{eq:var-tadpole-diagrams}. The variational CJT potential~\eqref{eq:var-potential} thus provides a primitive for the corrected multi-field tadpole and inherits the $O(\beta^2)$ accuracy of corrected PD established in Ref.~\cite{Boyd:1993}.

\subsection[Hybrid partial dressing and its extension to mixing]{Hybrid partial dressing and its extension to mixing}
\label{sec:mot-hpd}

Hybrid partial dressing (HPD) is a recently proposed prescription, based on an idea from Ref.~\cite{Boyd:1993}, that avoids both difficulties associated with the sunset tadpole and the lollipop~\cite{Berthiaume2026Hybrid}. It includes only the Hartree self-energy in the gap equation and adds the sunset graph to the potential. Dropping $\boldsymbol\Pi^{\mathrm S}$ from Eq.~\eqref{eq:mot-pd-self-energy} gives the Hartree gap equation,
\begin{equation}
    \CJTGapHartree{\mathbf M^2}=\mathbf m^2+\boldsymbol\Pi^{\mathrm H}[\CJTGapHartree{\mathbf M^2}],\qquad
    \Pi^{\mathrm H}_{ij}=\frac12\sum_A\lambda_{ij,AA}\,
        \mathcal I^{(1)}(\CJTGapHartree{M_A^2})
    =\frac12\,\CJTSelfTadpole{CJTColorHartree}{dressed}_{ij},
    \label{eq:mot-hartree-gap}
\end{equation}
which is the stationarity condition of the Hartree approximation to the CJT functional (Section~\ref{sec:hartree}), where only the double-bubble graph is retained~\cite{Boyd:1993,Fejos2008Hartree}. Orange symbols denote the corresponding solution.

To specify the sunset contribution to the HPD potential, we introduce the three-propagator integral~\cite{Laine2017TwoLoop}
\begin{equation}
    \mathcal H^{(3)}_{ABC}\equiv\mathcal H^{(3)}(M_A^2,M_B^2,M_C^2)
    =\int_KG_A(K)\,\mathcal B_{BC}(K).
\end{equation}
With the cubic couplings in the dressed basis defined by $c_{ABC}=c_{ijk}U_{iA}U_{jB}U_{kC}$, the vacuum sunset evaluated with a general dressed spectrum is
\begin{equation}
    \Phi_{\mathrm S}[\mathbf M^2]=-\frac1{12}\sum_{A,B,C}c_{ABC}^2\,\mathcal H^{(3)}(M_A^2,M_B^2,M_C^2)
    =-\frac1{12}\,\CJTSunsetVacuum{black}{dressed}.
    \label{eq:mot-sunset}
\end{equation}
Up to a field-independent constant, the HPD potential is
\begin{equation}
    \begin{aligned}
        V_{\mathrm{HPD}}(\boldsymbol\varphi)
        &= \int_\gamma d\varphi_i\,
           \left.\partial_i V\right|_{\mathbf m^2\to
           \CJTGapHartree{\mathbf M^2}}
           + \Phi_{\mathrm S}[\CJTGapHartree{\mathbf M^2}] \\[2pt]
        &= V_0 + \int_\gamma d\varphi_i\,\frac12\,
           \CJTTadpole{CJTColorHartree}{dressed}_i
           - \frac1{12}\,\CJTSunsetVacuum{CJTColorHartree}{dressed},
    \end{aligned}
    \label{eq:mot-hpd}
\end{equation}
the integral of the PD tadpole~\eqref{eq:mot-pd-tadpole} evaluated with Hartree masses, plus the sunset~\eqref{eq:mot-sunset} evaluated with the Hartree spectrum~\cite{Berthiaume2026Hybrid}.

Compared with PD, HPD moves the sunset from the gap equation into the
potential. The vacuum graph retains its full momentum dependence, and its
background derivative gives both the lollipop and the sunset tadpole (see Eq.~\eqref{eq:interp-sunset-total-derivative}),
\begin{equation}
    \frac{d\Phi_{\mathrm S}}{d\varphi_i}
    =-\frac16\,\CJTLollipop{CJTColorHartree}{dressed}_{\,i}
    +\frac14\,\CJTDressedVertexSunsetTadpole{CJTColorHartree}{dressed}_{\,i}.
    \label{eq:mot-sunset-derivative}
\end{equation}
Differentiating either cubic vertex gives the lollipop, with the background
leg on the quartic vertex $\partial_i c_{jkl}=\lambda_{ijkl}$.
Differentiating any of the three propagators inserts the dressed vertex
$\partial_i\CJTGapHartree{\mathbf M^2}$. At leading order, we may replace the dressed vertex by its tree-level value; the second term therefore reproduces the two-loop sunset tadpole with the correct combinatorics.
The propagators on either side of the insertion carry the same loop momentum $K$ that enters
the bubble $\mathcal B_{CD}(K)$, giving the coupled loop integral~\eqref{eq:mot-overlap-contractions}. HPD thus generates the
lollipop directly and accounts for momentum overlap in the integral itself, without the separate overlap factors~\eqref{eq:mot-zeta} used in PD. Ref.~\cite{Berthiaume2026Hybrid} shows
that the resulting potential is two-loop exact at all temperatures,
reproduces the two-loop potential of dimensional reduction in the
high-temperature regime, and is accurate through $O(\beta^2)$ for one
field and for two fields without mixing.

For two fields without mixing, the construction in Ref.~\cite{Berthiaume2026Hybrid} integrates along one field axis. If HPD is extended to mixing scalars in the same way as multi-field PD, $\gamma$ becomes a path in the full background space and the integrand of Eq.~\eqref{eq:mot-hpd} has the same one-loop form as the PD tadpole, suggesting that its integral might share the path dependence of Section~\ref{sec:mot-pd}. With only the Hartree self-energy in the HPD gap, however, the tadpole has vanishing curl (Section~\ref{sec:pd-curl}), and its primitive is exactly the Hartree potential~\eqref{eq:cjt-hartree-primitive}. Including the sunset vacuum graph, the HPD potential then takes the closed form
\begin{equation}
    \boxed{
        V_{\mathrm{HPD}}
        =V_0+\frac12\,\CJTDeterminant{CJTColorHartree}{dressed}
        -\frac18\,\CJTDoubleBubble{CJTColorHartree}{dressed}
        -\frac1{12}\,\CJTSunsetVacuum{CJTColorHartree}{dressed}
    }
    \label{eq:mot-hpd-closed}
\end{equation}
for any number of mixing scalars. The first three terms are the Hartree potential obtained from integrating the dressed tadpole in Eq.~\eqref{eq:mot-hpd}. Because the Hartree masses and mixing matrix depend implicitly on the background
through the self-consistent gap equation~\eqref{eq:mot-hartree-gap}, it is difficult to see that the tadpole integral is
path independent when the fields mix, let alone obtain its primitive in
closed form from the tadpole alone. Yet by evaluating the Hartree-truncated CJT functional at
its stationary propagator, we obtain precisely this primitive (Section~\ref{sec:hartree}).

HPD is thus exactly the Hartree potential plus the sunset graph evaluated at the same propagator, with the sunset self-energy omitted from the gap equation. We will see in Section~\ref{sec:hpd-cjt} that this is a hybrid approximation to the two-loop CJT effective potential: it is exactly the two-loop CJT functional evaluated at the Hartree propagator, Eq.~\eqref{eq:cjt-hpd-evaluation}. The CJT functional supplies the primitive that makes this extension to mixing scalars well defined. The same functional also resolves the other two issues of this section: Sections~\ref{sec:cjt}--\ref{sec:variational} derive the gap equation, potential, and tadpole from it, showing that PD solves the local approximation to the two-loop CJT gap equations (Section~\ref{sec:pd-cjt}), that the curl~\eqref{eq:mot-pd-curl} comes from terms the PD tadpole omits (Section~\ref{sec:pd-curl}), and that the overlap factors follow from a variational principle (Section~\ref{sec:variational}).

\section[The CJT effective potential]{The CJT effective potential}
\label{sec:cjt}

\begin{figure}[tbp]
\centering
\begin{tikzpicture}[cjt map]
\node[map bar, map gen] (C) at (0,0)
    {\MapV{CJT functional $V_{\mathrm{CJT}}[\boldsymbol\varphi,\mathbf G]$, stationary in $\mathbf G$}~\eqref{eq:cjt-functional}\\
     gap equation~\eqref{eq:cjt-gap}, potential~\eqref{eq:cjt-stationary-potential-by-degree}, tadpole with tree-level vertices~\eqref{eq:cjt-tadpole}};
\node[map box, map hartree, map key, minimum height=1.25cm] (L) at ($(C.south)+(-3.85,-9mm)$)
    {at fixed $\mathbf G$: $\partial_i\Phi_{\mathrm H}=0$~\eqref{eq:cjt-hartree-explicit-derivative}\\
     \MapV{$V_{\mathrm H}(\boldsymbol\varphi)$ is the primitive of the Hartree-dressed tadpole}~\eqref{eq:cjt-hartree-primitive}};
\node[map box, map full, map key, minimum height=1.25cm] (R) at ($(C.south)+(3.85,-9mm)$)
    {at fixed $\mathbf G$: $\partial_i\Phi_{\mathrm S}=\text{lollipop}$~\eqref{eq:cjt-sunset-explicit-derivative}\\
     \MapV{tadpole = dressed one-loop tadpole}\\ \MapV{+ lollipop}~\eqref{eq:cjt-sunset-tadpole}};
\draw[map arrow, draw=CJTColorHartree] (L.north |- C.south) -- node[map label, right] {Hartree CJT\\Section~\ref{sec:hartree}} (L.north);
\draw[map arrow, draw=CJTColorFullSunset] (R.north |- C.south) -- node[map label, right] {two-loop CJT\\Section~\ref{sec:sunset}} (R.north);
\node[map bar, map gen] (B) at ($(L.south -| C.south)+(0,-6mm)$)
    {\MapV{The two-loop gap equation depends on $K$}~\eqref{eq:cjt-sunset-gap} $\Rightarrow$ Sections~\ref{sec:cjt-interpretation} and~\ref{sec:variational}: constant-mass propagators};
\draw[map arrow, draw=CJTColorFullSunset] (R.south) -- (R.south |- B.north);
\end{tikzpicture}
\caption{Logic of Section~\ref{sec:cjt}. A stationary CJT functional gives the gap equation, the potential and a tadpole with tree-level vertices. The left branch retains only the quartic double bubble (Hartree). The right branch adds the sunset and solves the momentum-dependent gap equation. Constant-mass propagators have a momentum-independent mass matrix. In Figures~\ref{fig:map-cjt}, \ref{fig:map-interp} and~\ref{fig:map-var}, parentheses give equation numbers, bold marks conclusions and thick frames mark the main results.}
\label{fig:map-cjt}
\end{figure}
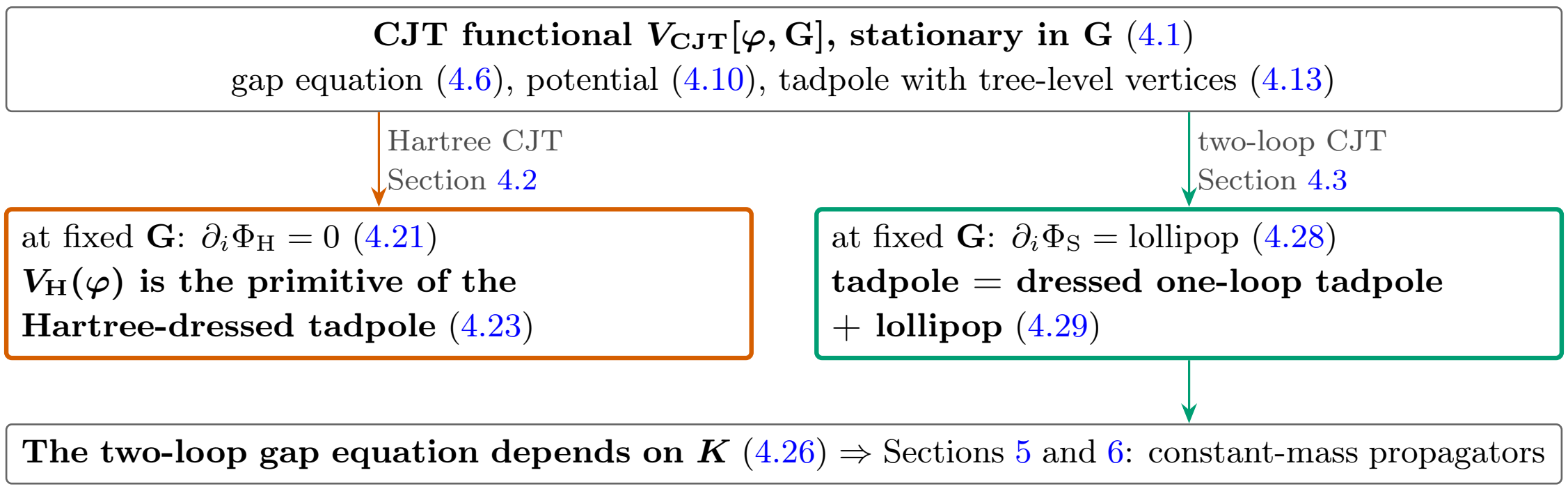

This section derives the gap equation, effective potential and tadpole from a common CJT functional, addressing the consistency questions raised in Section~\ref{sec:motivation}. The functional treats the background field and propagator as independent variables. Within a chosen skeleton truncation, stationarity with respect to the propagator gives the gap equation, and evaluating the functional at its solution gives the effective potential. The background derivative of this stationary potential is an integrable tadpole with tree-level vertices and dressed propagators. We first derive these general relations, then apply them to the Hartree approximation with the quartic double-bubble skeleton and to the complete two-loop CJT truncation. The full momentum dependence of the sunset self-energy is retained at this stage, providing the starting point for the analysis of PD and HPD in Section~\ref{sec:cjt-interpretation}. Figure~\ref{fig:map-cjt} shows the logic of this section.

\subsection[Gap equation and tadpole]{Gap equation and tadpole}
\label{sec:cjt-general}

 The CJT (or 2PI) formalism treats the propagator as a second independent variable and determines its dressed value by stationarity~\cite{Cornwall1974Effective}. Let $\mathbf G(K)$ be an independent symmetric matrix propagator. The CJT functional is
\begin{equation}
    \begin{aligned}
        V_{\mathrm{CJT}}[\boldsymbol\varphi,\mathbf G]
        &=V_0(\boldsymbol\varphi)+\frac12\int_K\tr\ln\mathbf G^{-1}(K)\\
        &\quad+\frac12\int_K\tr\bigl[\mathbf D^{-1}(K;\boldsymbol\varphi)\mathbf G(K)-\mathbf1\bigr]
        +\Phi[\boldsymbol\varphi,\mathbf G],
    \end{aligned}
    \label{eq:cjt-functional}
\end{equation}
where $\mathbf D^{-1}(K;\boldsymbol\varphi)=K^2\mathbf1+\mathbf m^2(\boldsymbol\varphi)$ is the inverse tree-level propagator. Here $\mathbf1$ is the identity in field space and $\tr$ denotes the trace over that space. $V_{\mathrm{CJT}}$ is the two-particle-irreducible (2PI) functional $\Gamma[\boldsymbol\varphi,\mathbf G]$ per unit volume at constant background $\boldsymbol\varphi$. Differentiation with respect to this background gives the vertex functions at zero external momenta, while the propagator $\mathbf G(K)$ retains its full momentum dependence.

The determinant term $\frac12\mathrm{Tr}\ln\mathbf G^{-1}=\frac12\ln\det\mathbf G^{-1}$ is represented by $\frac12\,\CJTDeterminant{black}{dressed}$ in the diagrammatic notation of Section~\ref{sec:mot-pd}. The functional $\Phi$ is the sum of the 2PI vacuum skeletons built from $\mathbf G$ and the tree-level cubic and quartic coupling tensors. Figure~\ref{fig:cjt-two-three-loop-skeletons} displays the complete two- and three-loop sets for these interactions. Being 2PI, these skeletons contain no self-energy insertions: such insertions are already resummed in the dressed propagator $\mathbf G$, and including them in $\Phi$ would count them twice.

\begingroup
\newcommand{\CJTSkeletonGalleryScale}[2]{%
    \begingroup
    \tikzset{every picture/.append style={scale=#1}}
    #2%
    \endgroup
}
\begin{figure}[H]
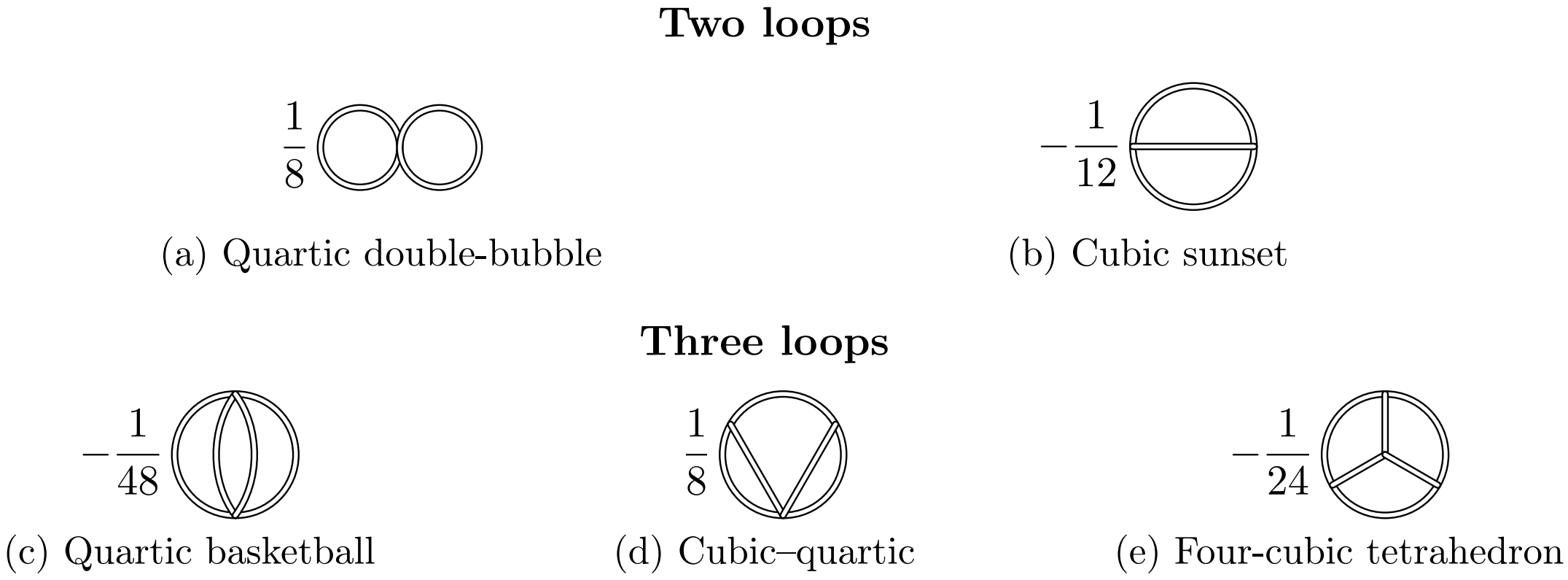

    \centering
    \textbf{Two loops}\par\medskip
    \begin{minipage}[t]{.40\linewidth}
        \centering
        \parbox[c][1.35cm][c]{\linewidth}{\centering
            $\displaystyle \frac18\,\CJTSkeletonGalleryScale{1.8}{\CJTDoubleBubble{black}{dressed}}$}
        \par\smallskip
        {\small (a) Quartic double-bubble}
    \end{minipage}%
    \hspace{.06\linewidth}%
    \begin{minipage}[t]{.40\linewidth}
        \centering
        \parbox[c][1.35cm][c]{\linewidth}{\centering
            $\displaystyle -\frac1{12}\,\CJTSkeletonGalleryScale{2.75}{\CJTSunsetVacuum{black}{dressed}}$}
        \par\smallskip
        {\small (b) Cubic sunset}
    \end{minipage}
    \par\bigskip
    \textbf{Three loops}\par\medskip
    \begin{minipage}[t]{.31\linewidth}
        \centering
        $\displaystyle -\frac1{48}\,\CJTSkeletonGalleryScale{1.833333333}{\CJTBasketball{black}{dressed}}$
        \par\smallskip
        {\small (c) Quartic basketball}
    \end{minipage}%
    \hfill
    \begin{minipage}[t]{.31\linewidth}
        \centering
        $\displaystyle \frac18\,\CJTSkeletonGalleryScale{1.833333333}{\CJTCubicQuartic{black}{dressed}}$
        \par\smallskip
        {\small (d) Cubic--quartic}
    \end{minipage}%
    \hfill
    \begin{minipage}[t]{.31\linewidth}
        \centering
        $\displaystyle -\frac1{24}\,\CJTSkeletonGalleryScale{1.833333333}{\CJTTetrahedron{black}{dressed}}$
        \par\smallskip
        {\small (e) Four-cubic tetrahedron}
    \end{minipage}
    \caption{All two- and three-loop 2PI vacuum skeletons for cubic and quartic interactions. A vacuum graph is 2PI if it remains connected after any two of its lines are cut. Black double lines denote the independent matrix propagator $\mathbf G$; each graph includes its tree-level vertex tensors and field-index contractions. The signed coefficients are the weights in $\Phi$. Hartree CJT retains only the double bubble. The complete two-loop CJT truncation also retains the sunset.}
    \label{fig:cjt-two-three-loop-skeletons}
\end{figure}
\endgroup

\paragraph*{Gap equation.}

The gap equation is obtained by varying Eq.~\eqref{eq:cjt-functional} with respect to $\mathbf G$ at fixed background. To vary the determinant term we use
\begin{equation}
    \delta_{\mathbf G}\tr\ln\mathbf G^{-1}
    =-\tr[\mathbf G^{-1}\delta\mathbf G].
    \label{eq:cjt-logdet-variation}
\end{equation}
In terms of the self-energy defined by $\boldsymbol\Pi\equiv2\,\delta\Phi/\delta\mathbf G$, the variation of the skeleton functional reads
\begin{equation}
    \delta_{\mathbf G}\Phi
    =\frac12\int_K\tr\bigl[\boldsymbol\Pi(K;\boldsymbol\varphi,\mathbf G)\,\delta\mathbf G(K)\bigr].
    \label{eq:cjt-self-energy}
\end{equation}
This functional derivative cuts one propagator line in each 2PI vacuum skeleton, giving the 1PI two-point graphs whose sum is the self-energy $\boldsymbol\Pi$. Combining the variation of the determinant term with Eq.~\eqref{eq:cjt-self-energy} gives the full variation of the CJT functional~\eqref{eq:cjt-functional},
\begin{equation}
    \delta_{\mathbf G}V_{\mathrm{CJT}}
    =\frac12\int_K\tr\bigl[\boldsymbol{\mathcal R}(K;\boldsymbol\varphi,\mathbf G)\delta\mathbf G(K)\bigr].
    \label{eq:cjt-functional-variation}
\end{equation}
Eq.~\eqref{eq:cjt-functional-variation} defines the residual of the stationarity condition,
\begin{equation}
    \boldsymbol{\mathcal R}(K;\boldsymbol\varphi,\mathbf G)
    \equiv\mathbf D^{-1}(K;\boldsymbol\varphi)-\mathbf G^{-1}(K)
    +\boldsymbol\Pi(K;\boldsymbol\varphi,\mathbf G)
    =2\frac{\delta V_{\mathrm{CJT}}}{\delta\mathbf G(K)}.
    \label{eq:cjt-residual}
\end{equation}
Stationarity therefore determines a propagator $\mathbf G_\star(K;\boldsymbol\varphi)$ through
\begin{equation}
    \boldsymbol{\mathcal R}(K;\boldsymbol\varphi,\mathbf G_\star)=0,
    \qquad
    \mathbf G_\star^{-1}(K)
    =\mathbf D^{-1}(K;\boldsymbol\varphi)
    +\boldsymbol\Pi(K;\boldsymbol\varphi,\mathbf G_\star).
    \label{eq:cjt-gap}
\end{equation}
Eq.~\eqref{eq:cjt-gap} is a Dyson equation whose self-energy is fixed by the skeletons retained in $\Phi$.

In practice, we often approximate the gap equation, for example by evaluating the sunset self-energy at zero external momentum. The resulting propagator therefore need not satisfy $\boldsymbol{\mathcal R}=0$. In Section~\ref{sec:cjt-interpretation}, we use this residual to quantify the departure from stationarity and to track its effect on the potential and its background derivative.

\paragraph*{Effective potential.}

Evaluating the CJT functional at the self-consistent propagator gives the effective potential $V_{\mathrm{CJT}}(\boldsymbol\varphi)\equiv V_{\mathrm{CJT}}[\boldsymbol\varphi,\mathbf G_\star(\boldsymbol\varphi)]$. Using Eq.~\eqref{eq:cjt-gap}, the third term of Eq.~\eqref{eq:cjt-functional} simplifies to
\begin{equation}
    \frac12\int_K\tr[\mathbf D^{-1}(K;\boldsymbol\varphi)\mathbf G_\star(K)-\mathbf1]
    =-\frac12\int_K\tr\bigl[\boldsymbol\Pi(K;\boldsymbol\varphi,\mathbf G_\star)\mathbf G_\star(K)\bigr].
    \label{eq:cjt-stationary-trace}
\end{equation}
Substituting this result back into the functional gives
\begin{equation}
    \begin{aligned}
        V_{\mathrm{CJT}}(\boldsymbol\varphi)
        &=V_0+\frac12\int_K\tr\ln\mathbf G_\star^{-1}(K)\\
        &\quad-\frac12\int_K\tr\bigl[\boldsymbol\Pi(K;\boldsymbol\varphi,\mathbf G_\star)\mathbf G_\star(K)\bigr]
        +\Phi[\boldsymbol\varphi,\mathbf G_\star].
    \end{aligned}
    \label{eq:cjt-stationary-potential}
\end{equation}
We can simplify the stationary potential~\eqref{eq:cjt-stationary-potential} further by examining the self-energy term. To do so, we group the retained skeletons by the number $n$ of internal propagator lines and write $\Phi=\sum_n\Phi^{(n)}$. At fixed background, each $\Phi^{(n)}$ is homogeneous of degree $n$ in $\mathbf G$. The double bubble has $n=2$, for example, and the sunset has $n=3$. For any propagator $\mathbf G$, the definition~\eqref{eq:cjt-self-energy} of the self-energy and Euler's theorem then give
\begin{equation}
    \frac12\int_K\tr\bigl[\boldsymbol\Pi(K;\boldsymbol\varphi,\mathbf G)\mathbf G(K)\bigr]
    =\sum_n\int_K\tr\left[\frac{\delta\Phi^{(n)}}{\delta\mathbf G(K)}\mathbf G(K)\right]
    =\sum_nn\Phi^{(n)}[\boldsymbol\varphi,\mathbf G].
    \label{eq:cjt-euler-homogeneity}
\end{equation}
At $\mathbf G=\mathbf G_\star$ the left-hand side is minus the third term of Eq.~\eqref{eq:cjt-stationary-potential}, and combining it with the $\Phi$ term gives
\begin{equation}
    V_{\mathrm{CJT}}(\boldsymbol\varphi)
    =V_0+\frac12\int_K\tr\ln\mathbf G_\star^{-1}(K)
    +\sum_n(1-n)\Phi^{(n)}[\boldsymbol\varphi,\mathbf G_\star].
    \label{eq:cjt-stationary-potential-by-degree}
\end{equation}
The coefficient $1-n$ has a simple diagrammatic interpretation. The term with one self-energy insertion in the dressed determinant counts an $n$-line vacuum skeleton $n$ times, once for each line that can be cut and reclosed to recover the same graph~\cite{LuttingerWard1960}. The term $(1-n)\Phi^{(n)}$ cancels exactly the $n-1$ extra copies, so the stationary CJT potential does not miscount the diagrams it generates. Each skeleton enters once with its correct symmetry factor~\cite{Kajantie2002VacuumGraphs}.

\paragraph*{Tadpole.}
The chain rule simplifies the calculation of the tadpole by expressing
the background derivative of the stationary potential $V_{\mathrm{CJT}}(\boldsymbol\varphi)=V_{\mathrm{CJT}}[\boldsymbol\varphi,\mathbf G_\star(\boldsymbol\varphi)]$ in terms of derivatives of the original functional~\eqref{eq:cjt-functional}, in which the background and propagator are independent arguments:
\begin{equation}
        \partial_iV_{\mathrm{CJT}}(\boldsymbol\varphi)
        =\left.\partial_iV_{\mathrm{CJT}}[\boldsymbol\varphi,\mathbf G]\right|_{\mathbf G_\star}+\int_K\tr\left[
        \left.\frac{\delta V_{\mathrm{CJT}}}{\delta\mathbf G(K)}\right|_{\mathbf G_\star}
        \partial_i\mathbf G_\star(K)\right].
    \label{eq:cjt-chain-rule}
\end{equation}
By the gap equation~\eqref{eq:cjt-gap}, the second term (the propagator remainder) vanishes,
leaving only the fixed-propagator background derivative evaluated at $\mathbf G_\star$. This is the envelope identity.
At fixed propagator, the background derivative of the third term of Eq.~\eqref{eq:cjt-functional} acts only on the mass matrix in $\mathbf D^{-1}$:
\begin{equation}
    \begin{aligned}
        \left.\partial_i\left\{\frac12\int_K\tr[\mathbf D^{-1}(K;\boldsymbol\varphi)\mathbf G(K)-\mathbf1]\right\}\right|_{\mathbf G_\star}
        &=\frac12\int_K\tr\bigl[(\partial_i\mathbf m^2)\mathbf G_\star(K)\bigr]\\
        &=\frac12c_{ijk}\mathcal I_{jk}[\mathbf G_\star].
    \end{aligned}
    \label{eq:cjt-mass-derivative}
\end{equation}
Here $\mathcal I_{jk}[\mathbf G]\equiv\int_KG_{jk}(K)$ and $c_{ijk}=\partial_i m^2_{jk}=\partial_i\partial_j\partial_kV_0$ is the tree-level cubic vertex. The determinant term in Eq.~\eqref{eq:cjt-functional} depends on $\boldsymbol\varphi$ only implicitly through $\mathbf G$ and therefore drops out at fixed $\mathbf G$, so Eqs.~\eqref{eq:cjt-chain-rule} and~\eqref{eq:cjt-mass-derivative} give
\begin{equation}
    \begin{aligned}
        T_i^{\mathrm{CJT}}\equiv\partial_iV_{\mathrm{CJT}}
        &=\partial_iV_0+\frac12c_{ijk}\mathcal I_{jk}[\mathbf G_\star]
        +\left.\partial_i\Phi[\boldsymbol\varphi,\mathbf G]\right|_{\mathbf G_\star}\\
        &=\partial_iV_0+\frac12\,\CJTTadpole{black}{dressed}_i
        +\left.\partial_i\Phi[\boldsymbol\varphi,\mathbf G]\right|_{\mathbf G_\star}.
    \end{aligned}
    \label{eq:cjt-tadpole}
\end{equation}
The first two terms have the same form as the PD tadpole~\eqref{eq:mot-pd-tadpole}, evaluated here with the stationary CJT propagator.
Importantly, this expression contains no derivatives of the stationary propagator $\mathbf G_\star(\boldsymbol\varphi)$, which would introduce the dressed vertex through $\partial_i\mathbf G_\star^{-1}=\partial_i\mathbf m^2+\partial_i\boldsymbol\Pi$, as in the FD tadpole~\eqref{eq:mot-fd-tadpole}. In this sense, the CJT tadpole is also partially dressed: the internal propagators are fully dressed, while the background leg couples through tree-level vertices.  A consistent treatment of dressed vertices would require additional vertex equations within a higher $n$PI formalism~\cite{Berges2004nPI}.

\subsection[Hartree approximation]{Hartree approximation}
\label{sec:hartree}

The simplest truncation is the Hartree approximation. It gives the gap equation used in HPD (Section~\ref{sec:mot-hpd}) and thus provides the starting point for our comparison of CJT and HPD. This approximation retains only the quartic double-bubble graph in the 2PI vacuum skeleton expansion~\cite{Fejos2008Hartree}:
\begin{equation}
    \Phi_{\mathrm H}[\mathbf G]
    =\frac18\lambda_{ijkl}\mathcal I_{ij}[\mathbf G]\mathcal I_{kl}[\mathbf G]
    =\frac18\,\CJTDoubleBubble{black}{dressed}.
    \label{eq:cjt-hartree-skeleton}
\end{equation}
We call this truncation \emph{Hartree CJT} (\emph{Hartree} for short).
We write $V_{\mathrm H}[\boldsymbol\varphi,\mathbf G]$ for the CJT functional~\eqref{eq:cjt-functional} with $\Phi=\Phi_{\mathrm H}$.
Varying this skeleton according to Eq.~\eqref{eq:cjt-self-energy} gives the Hartree self-energy
\begin{equation}
    \Pi^{\mathrm H}_{ij}[\mathbf G]=\frac12\lambda_{ijkl}\mathcal I_{kl}[\mathbf G]
    =\frac12\,\CJTSelfTadpole{black}{dressed}_{ij}.
    \label{eq:cjt-hartree-self-energy}
\end{equation}
This self-energy is independent of the external momentum. The stationary propagator therefore has a momentum-independent mass matrix. With orange denoting the Hartree solution, we have
\begin{equation}
    \begin{gathered}
        \CJTGapHartree{M^2_{ij}}
        =m^2_{ij}+\frac12\lambda_{ijkl}\mathcal I_{kl}[\CJTGapHartree{\mathbf G_{\mathbf M^2}}]
        =m^2_{ij}+\frac12\,\CJTSelfTadpole{CJTColorHartree}{dressed}_{ij},\\
        \CJTGapHartree{\mathbf G_{\mathbf M^2}}(K)
        =\bigl(K^2\mathbf1+\CJTGapHartree{\mathbf M^2}\bigr)^{-1}.
    \end{gathered}
    \label{eq:cjt-hartree-gap}
\end{equation}
Let the orthogonal matrix $\CJTGapHartree{\mathbf U}$ diagonalize the dressed mass matrix, $\CJTGapHartree{\mathbf U}^{T}\CJTGapHartree{\mathbf M^2}\CJTGapHartree{\mathbf U}=\operatorname{diag}(\CJTGapHartree{M_A^2})$. In this dressed basis the tree-level tensors are $m^2_{AB}=\CJTGapHartree{U_{iA}}m^2_{ij}\CJTGapHartree{U_{jB}}$ and $\lambda_{ABCD}=\lambda_{ijkl}\CJTGapHartree{U_{iA}}\CJTGapHartree{U_{jB}}\CJTGapHartree{U_{kC}}\CJTGapHartree{U_{lD}}$. The loop integral matrix then has the spectral form
\begin{equation}
    \mathcal I_{ij}[\CJTGapHartree{\mathbf G_{\mathbf M^2}}]
    =\int_K(\CJTGapHartree{\mathbf G_{\mathbf M^2}})_{ij}(K)
    =\sum_C\CJTGapHartree{U_{iC}}\CJTGapHartree{U_{jC}}
    \mathcal I^{(1)}(\CJTGapHartree{M_C^2}).
    \label{eq:cjt-hartree-spectrum}
\end{equation}
Using Eq.~\eqref{eq:cjt-hartree-spectrum} gives the gap equation in the dressed basis,
\begin{equation}
    \boxed{
        \CJTGapHartree{M_A^2}\delta_{AB}
        =m^2_{AB}+\frac12\sum_C\lambda_{ABCC}
        \mathcal I^{(1)}(\CJTGapHartree{M_C^2}).
    }
    \label{eq:cjt-hartree-dressed-gap}
\end{equation}
Here $\delta_{AB}$ is the Kronecker delta. The diagonal components determine the dressed mass spectrum, while the off-diagonal components ($A\ne B$) account for the dressed mixing, as the tree-level mass matrix $m^2_{AB}$ is generally non-diagonal in this dressed basis.

The double bubble contains two internal propagator lines and is quadratic in $\mathbf G$. Eq.~\eqref{eq:cjt-stationary-potential-by-degree} thus gives
\begin{equation}
    V_{\mathrm H}(\boldsymbol\varphi)
    \equiv V_{\mathrm H}[\boldsymbol\varphi,\CJTGapHartree{\mathbf G_{\mathbf M^2}}]
    =V_0+\frac12\int_K\tr\ln\CJTGapHartree{\mathbf G_{\mathbf M^2}^{-1}}(K)
    -\Phi_{\mathrm H}[\CJTGapHartree{\mathbf G_{\mathbf M^2}}].
\end{equation}
We evaluate the determinant term in the Hartree mass basis and insert the
spectral form~\eqref{eq:cjt-hartree-spectrum} into the Hartree skeleton. By Eq.~\eqref{eq:mot-one-loop}, integrating
the logarithm of each eigenvalue gives $\mathcal J(\CJTGapHartree{M_A^2})$.
Summing over the dressed modes gives
\begin{equation}
    \boxed{
        \begin{aligned}
            V_{\mathrm H}(\boldsymbol\varphi)
            &=V_0+\frac12\sum_A\mathcal J(\CJTGapHartree{M_A^2})
            -\frac18\sum_{A,B}\lambda_{AABB}
            \mathcal I^{(1)}(\CJTGapHartree{M_A^2})
            \mathcal I^{(1)}(\CJTGapHartree{M_B^2})\\
            &=V_0+\frac12\,\CJTDeterminant{CJTColorHartree}{dressed}
            -\frac18\,\CJTDoubleBubble{CJTColorHartree}{dressed}.
        \end{aligned}
    }
    \label{eq:cjt-hartree-potential}
\end{equation}
In terms of the FD potential~\eqref{eq:mot-fd} evaluated with the Hartree spectrum, $V_{\mathrm H}(\boldsymbol\varphi)=V_{\mathrm{FD}}-\Phi_{\mathrm H}$: the dressed one-loop potential alone counts the double bubble twice, which is the miscounting of FD noted in Section~\ref{sec:mot-pd}, and the skeleton term removes the extra copy.
Iterating Eq.~\eqref{eq:cjt-hartree-gap} resums repeated quartic-bubble self-energy insertions, generating the corresponding daisy and superdaisy graphs, as discussed in Ref.~\cite{AmelinoCameliaPi1993Potential}. The independent cubic sunset skeleton, which is not generated by these insertions, will be included in $\Phi$ in Section~\ref{sec:sunset}.

Now we turn to the Hartree tadpole. The double bubble $\Phi_{\mathrm H}$~\eqref{eq:cjt-hartree-skeleton}
has no background dependence at fixed propagator, because its only vertex, the quartic $\lambda_{ijkl}$, is background independent, so
\begin{equation}
    \left.\partial_i\Phi_{\mathrm H}[\mathbf G]\right|_{\mathbf G}=0.
    \label{eq:cjt-hartree-explicit-derivative}
\end{equation}
 Eqs.~\eqref{eq:cjt-tadpole} and~\eqref{eq:cjt-hartree-explicit-derivative} therefore yield
\begin{equation}
    T_i^{\mathrm H}\equiv\partial_iV_{\mathrm H}(\boldsymbol\varphi)
    =\partial_iV_0+\frac12c_{ijk}\mathcal I_{jk}[\CJTGapHartree{\mathbf G_{\mathbf M^2}}]
    =\partial_iV_0+\frac12\,\CJTTadpole{CJTColorHartree}{dressed}_i.
    \label{eq:cjt-hartree-tadpole}
\end{equation}
 This is the PD tadpole~\eqref{eq:mot-pd-tadpole} evaluated with the Hartree spectrum. It is therefore the gradient of the Hartree potential~\eqref{eq:cjt-hartree-potential} and remains integrable when mixing is included. Up to a field-independent constant, its loop part integrates to
\begin{equation}
    \boxed{\int_\gamma d\varphi_i\,\frac12\,\CJTTadpole{CJTColorHartree}{dressed}_i
    =\frac12\,\CJTDeterminant{CJTColorHartree}{dressed}
    -\frac18\,\CJTDoubleBubble{CJTColorHartree}{dressed}.}
    \label{eq:cjt-hartree-primitive}
\end{equation}
This result evaluates the tadpole integral in Eq.~\eqref{eq:mot-hpd}
and thus gives the closed HPD potential~\eqref{eq:mot-hpd-closed} of Section~\ref{sec:mot-hpd}.

\subsection[Full two-loop CJT]{Full two-loop CJT}
\label{sec:sunset}
The complete two-loop CJT truncation retains the quartic double bubble
and the cubic sunset, $\Phi=\Phi_{\mathrm H}+\Phi_{\mathrm S}$~\cite{Cornwall1974Effective,Marko2012TwoLoop}.
In what follows, $V_{\mathrm{CJT}}[\boldsymbol\varphi,\mathbf G]$ denotes the CJT functional at this truncation.
The sunset skeleton is
\begin{equation}
    \Phi_{\mathrm S}[\boldsymbol\varphi,\mathbf G]
    =-\frac1{12}c_{ijk}c_{lmn}\int_{P,Q}G_{il}(P)G_{jm}(Q)G_{kn}(P+Q)
    =-\frac1{12}\,\CJTSunsetVacuum{black}{dressed}.
    \label{eq:cjt-sunset-skeleton}
\end{equation}
Varying the sunset skeleton with respect to the propagator according to Eq.~\eqref{eq:cjt-self-energy} gives the sunset self-energy
\begin{equation}
    \Pi^{\mathrm S}_{ij}(K;\boldsymbol\varphi,\mathbf G)
    =-\frac12c_{ikl}c_{jmn}\int_PG_{km}(P)G_{ln}(P+K)
    =-\frac12\,\CJTBubble{black}{dressed}^{(K)}_{ij},
    \label{eq:cjt-sunset-self-energy}
\end{equation}
which depends on $K$. Consequently, the stationary propagator no longer has the constant-mass form $(K^2\mathbf1+\mathbf M^2)^{-1}$.

Solving the two-loop gap equation with this full momentum dependence defines the prescription we call \emph{full two-loop CJT} (\emph{full CJT} for short). We denote the stationary propagator by green symbols. Using Eqs.~\eqref{eq:cjt-hartree-self-energy} and~\eqref{eq:cjt-sunset-self-energy}, the stationarity condition reads
\begin{equation}
    \boxed{
        \begin{aligned}
            \CJTGapFullSunset{(G^{-1})_{ij}}(K)
            &=K^2\delta_{ij}+m^2_{ij}+\frac12\lambda_{ijkl}
            \mathcal I_{kl}[\CJTGapFullSunset{\mathbf G}]\\
            &\quad-\frac12c_{ikl}c_{jmn}\int_P
            \CJTGapFullSunset{G_{km}}(P)\CJTGapFullSunset{G_{ln}}(P+K)\\
            &=K^2\delta_{ij}+m^2_{ij}
            +\frac12\,\CJTSelfTadpole{CJTColorFullSunset}{dressed}_{ij}
            -\frac12\,\CJTBubble{CJTColorFullSunset}{dressed}^{(K)}_{ij}.
        \end{aligned}
    }
    \label{eq:cjt-sunset-gap}
\end{equation}
Evaluating Eq.~\eqref{eq:cjt-stationary-potential-by-degree} at the
solution of Eq.~\eqref{eq:cjt-sunset-gap}, with $n=2$ for the double bubble
and $n=3$ for the sunset, gives the full CJT potential
\begin{equation}
    \boxed{
        \begin{aligned}
            V_{\mathrm{full}}(\boldsymbol\varphi)
            &\equiv V_{\mathrm{CJT}}[\boldsymbol\varphi,\CJTGapFullSunset{\mathbf G}]\\
            &=V_0+\frac12\int_K\tr\ln\CJTGapFullSunset{\mathbf G^{-1}}(K)
            -\Phi_{\mathrm H}[\CJTGapFullSunset{\mathbf G}]
            -2\Phi_{\mathrm S}[\boldsymbol\varphi,\CJTGapFullSunset{\mathbf G}]\\
            &=V_0+\frac12\,\CJTDeterminant{CJTColorFullSunset}{dressed}
            -\frac18\,\CJTDoubleBubble{CJTColorFullSunset}{dressed}
            +\frac16\,\CJTSunsetVacuum{CJTColorFullSunset}{dressed}.
        \end{aligned}
    }
    \label{eq:cjt-sunset-potential}
\end{equation}

For the tadpole, the background dependence of the sunset skeleton~\eqref{eq:cjt-sunset-skeleton} at fixed propagator lies in the two cubic vertices $c_{ijk}$. Using $\partial_ic_{jkl}=\lambda_{ijkl}$ yields
\begin{equation}
    \left.\partial_i\Phi_{\mathrm S}[\boldsymbol\varphi,\mathbf G]\right|_{\mathbf G}
    =-\frac16\lambda_{ijkl}c_{mnp}\int_{P,Q}
    G_{jm}(P)G_{kn}(Q)G_{lp}(P+Q)
    =-\frac16\,\CJTLollipop{black}{dressed}_i.
    \label{eq:cjt-sunset-explicit-derivative}
\end{equation}
This is the lollipop required for $O(\beta^2)$ accuracy (Section~\ref{sec:mot-overlap}), with the background leg attached to a quartic vertex. PD must add it by hand, because dressing the propagators of the tadpole~\eqref{eq:mot-pd-tadpole} cannot generate it. The fixed-propagator Hartree derivative still vanishes by Eq.~\eqref{eq:cjt-hartree-explicit-derivative}, so the general tadpole~\eqref{eq:cjt-tadpole} becomes:
\begin{equation}
    \begin{aligned}
        T_i^{\mathrm{full}}\equiv\partial_iV_{\mathrm{full}}
        &=\partial_iV_0+\frac12c_{ijk}
        \mathcal I_{jk}[\CJTGapFullSunset{\mathbf G}]
        +\left.\partial_i\Phi_{\mathrm S}[\boldsymbol\varphi,\mathbf G]\right|_{\mathbf G=\CJTGapFullSunset{\mathbf G}}\\
        &=\partial_iV_0+\frac12\,\CJTTadpole{CJTColorFullSunset}{dressed}_i
        -\frac16\,\CJTLollipop{CJTColorFullSunset}{dressed}_i.
    \end{aligned}
    \label{eq:cjt-sunset-tadpole}
\end{equation}
Inserting the sunset self-energy~\eqref{eq:cjt-sunset-self-energy} once in the
dressed one-loop term of Eq.~\eqref{eq:cjt-sunset-tadpole} gives the two-loop
sunset tadpole of Eq.~\eqref{eq:mot-sunset-derivative} with the correct coefficient $+1/4$.
The bubble carries the tadpole loop momentum $K$, preserving the momentum
overlap discussed in Section~\ref{sec:mot-overlap}.

The sunset tadpole~\eqref{eq:mot-overlap-contractions} does not
appear as a third term, because the gap equation~\eqref{eq:cjt-sunset-gap}
has already incorporated the sunset self-energy into the propagator.
From the 2PI perspective, this reflects the fact that the sunset tadpole
is a two-particle-reducible diagram, generated through propagator dressing by the underlying
2PI skeleton~\eqref{eq:cjt-sunset-skeleton} rather than included as an
independent contribution.

The gap equation, potential and tadpole thus follow from the same functional. However, the sunset self-energy couples propagators at different momenta through the bubble integral, making Eq.~\eqref{eq:cjt-sunset-gap} a nonlinear integral equation rather than an equation for a single mass matrix. To simplify its solution,
we next consider approximate propagators with a momentum-independent mass matrix. Since the sunset self-energy depends on $K$, a single mass matrix cannot satisfy the full gap equation~\eqref{eq:cjt-sunset-gap} at all momenta. Each prescription therefore specifies how the sunset term enters its mass equation. PD evaluates the sunset self-energy at $K=0$ (Section~\ref{sec:pd-cjt}), HPD omits it from the gap (Section~\ref{sec:hpd-cjt}), and variational CJT fixes the matrix by varying the functional within this propagator family (Section~\ref{sec:variational}).

\section[CJT interpretation of PD and HPD]{CJT interpretation of PD and HPD}
\label{sec:cjt-interpretation}

The gap equation of full CJT retains the momentum dependence of the sunset self-energy. This section simplifies it in two ways and compares the resulting approximations with PD and HPD (Section~\ref{sec:motivation}), whose gap equations, tadpoles and vacuum terms are chosen separately. Placing these prescriptions within the same CJT framework allows us to identify the origin of the path dependence of PD and to extend HPD to an arbitrary number of mixing scalars. For this comparison, we keep the two-loop CJT functional in its original form~\eqref{eq:cjt-functional}, before any approximate gap equation is used to simplify it: the double bubble and the sunset keep their weights $1/8$ and $-1/12$, and only the propagator at which they are evaluated changes.

We obtain four results. First, the PD gap equation of Section~\ref{sec:mot-pd} is the gap equation of the two-loop CJT functional with the sunset self-energy evaluated at zero external momentum (Section~\ref{sec:pd-cjt}). Second, evaluating the functional at the resulting local propagator gives the local CJT potential, whose background derivative is the PD tadpole plus the lollipop and the propagator remainder $\Delta_i$ from the background dependence of that propagator. At the level of the potential, PD replaces the vacuum sunset of $V_{\mathrm{local}}$ by a path-dependent line integral, Eq.~\eqref{eq:interp-pd-local-integral}. Third, evaluating the same functional at the Hartree propagator, with the sunset omitted from the gap equation but retained in the functional, defines a hybrid approximation to the two-loop CJT effective potential, which we show to be exactly equivalent to HPD for any number of mixing scalars (Section~\ref{sec:hpd-cjt}). Fourth, the Hartree-dressed tadpole is integrable, with the Hartree potential as its primitive, while the curl of the PD tadpole originates entirely from the zero-momentum sunset self-energy in its gap equation. Adding the lollipop to PD still leaves a residual curl $-\dd\Delta$, with $\Delta\equiv\Delta_i\,\dd\varphi_i$ (Section~\ref{sec:pd-curl}).

\begin{figure}[tbp]
\centering
\begin{tikzpicture}[cjt map]
\node[map bar, map gen] (C) at (0,0)
    {\MapV{The same two-loop CJT functional, evaluated at two constant-mass propagators}};
\node[map box, map pd, map key, minimum height=2.1cm] (L) at ($(C.south)+(-3.85,-9mm)$)
    {PD gap = local CJT gap~\eqref{eq:interp-pd-gap-equivalence}\\
     $\partial_iV_{\mathrm{local}}=T_i^{\mathrm{PD}}+\text{lollipop}+\CJTGapPD{\Delta_i}$~\eqref{eq:interp-local-tadpole-diagrams}\\
     $V_{\mathrm{PD}}=V_{\mathrm{local}}-\Phi_{\mathrm S}+{}$line integral~\eqref{eq:interp-pd-local-integral}\\
     \MapV{Zero-momentum sunset $\Rightarrow$ PD curl}};
\node[map box, map hartree, map key, minimum height=2.1cm] (R) at ($(C.south)+(3.85,-9mm)$)
    {Hartree gap; sunset only in the potential\\
     $V_{\mathrm{CJT}}[\boldsymbol\varphi,\CJTGapHartree{\mathbf G_{\mathbf M^2}}]=V_{\mathrm H}(\boldsymbol\varphi)+\Phi_{\mathrm S}=V_{\mathrm{HPD}}$~\eqref{eq:cjt-hpd-evaluation}\\
     \MapV{HPD = hybrid CJT $\Rightarrow$ path independent}};
\draw[map arrow, draw=CJTColorPD] (L.north |- C.south) -- node[map label, right] {PD propagator\\Section~\ref{sec:pd-cjt}} (L.north);
\draw[map arrow, draw=CJTColorHartree] (R.north |- C.south) -- node[map label, right] {Hartree propagator\\Section~\ref{sec:hpd-cjt}} (R.north);
\node[map bar, map var] (B) at ($(L.south -| C.south)+(0,-6mm)$)
    {\MapV{Section~\ref{sec:variational}}: stationarity within the constant-mass family removes $\Delta_i$, the overlap correction~\eqref{eq:interp-variational-projection-preview}};
\draw[map arrow, draw=CJTColorPD] (L.south) -- (L.south |- B.north);
\end{tikzpicture}
\caption{Logic of Section~\ref{sec:cjt-interpretation}. The same two-loop functional is evaluated at the PD propagator, whose gap includes the sunset self-energy at zero external momentum, and at the Hartree propagator. The PD tadpole omits the lollipop and the propagator remainder $\Delta_i$~\eqref{eq:interp-local-tadpole-remainder}. Its potential~\eqref{eq:interp-pd-local-integral} keeps a line integral in place of the vacuum sunset. HPD is exactly hybrid CJT, the two-loop functional evaluated at the Hartree propagator. Section~\ref{sec:pd-curl} derives the two statements on path dependence, Eqs.~\eqref{eq:interp-pd-sunset-curl} and~\eqref{eq:interp-hartree-closure}.}
\label{fig:map-interp}
\end{figure}
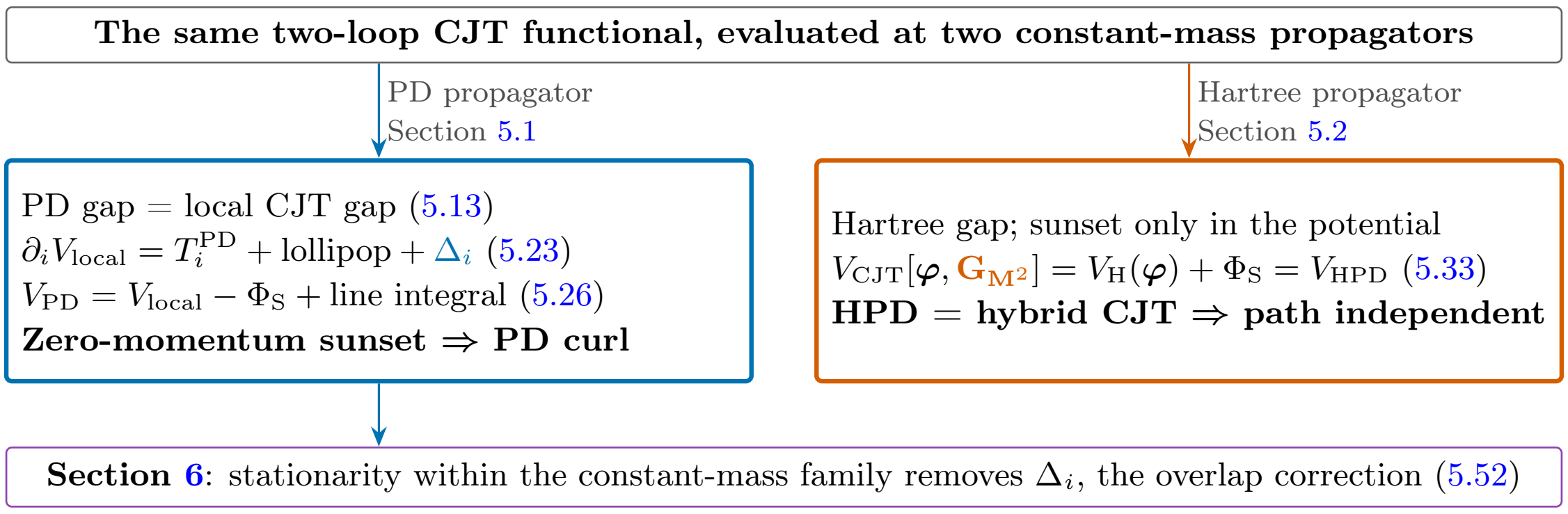

Of particular importance is the dual role of the propagator remainder $\Delta_i$: for the local propagator, it supplies the momentum-overlap correction to the CJT tadpole, while $\dd\Delta$ determines the remaining path dependence of PD after the lollipop is included. The propagator remainder thus connects the two problems raised in Section~\ref{sec:motivation}. This connection motivates us to seek a gap equation for which $\Delta_i$ vanishes in every background direction. We conclude this section by showing how this can be achieved through stationarity within the constant-mass family of propagators, providing the starting point for the variational construction of Section~\ref{sec:variational}. Figure~\ref{fig:map-interp} sets out these derivations side by side.

\subsection{Local CJT and PD}
\label{sec:pd-cjt}

The local approximation to the two-loop CJT gap equation
replaces the sunset self-energy $\boldsymbol\Pi^{\mathrm S}(K)$ by its value at zero external momentum, $\boldsymbol\Pi^{\mathrm S}(0)$. Since the Hartree self-energy is already momentum independent, the same dressed mass matrix enters the propagator at every momentum $K$. We call this approximation \emph{local two-loop CJT} (\emph{local CJT} for short). The resulting gap equation reproduces
the PD masses and mixing, but the agreement is limited to the gap
equation itself. Evaluating the CJT functional, including the full vacuum sunset integral, at the resulting local
propagator gives the local CJT potential, whose tadpole we decompose
into three contributions: the PD tadpole, the lollipop, and the
propagator remainder $\CJTGapPD{\Delta_i}$.
Consequently, supplementing the PD tadpole with the lollipop alone
does not recover the gradient of the local CJT potential.

\paragraph*{The local gap equation.}

With $\boldsymbol\Pi=\boldsymbol\Pi^{\mathrm H}+\boldsymbol\Pi^{\mathrm S}$, the Dyson equation~\eqref{eq:cjt-sunset-gap} takes the local form
\begin{equation}
    \CJTGapPD{\mathbf G_{\mathbf M^2}^{-1}}(K)
    =\mathbf D^{-1}(K;\boldsymbol\varphi)
    +\boldsymbol\Pi(0;\boldsymbol\varphi,\CJTGapPD{\mathbf G_{\mathbf M^2}}).
    \label{eq:interp-local-dyson}
\end{equation}
Since $\mathbf D^{-1}(K)=K^2\mathbf1+\mathbf m^2$, the local self-energy fixes a momentum-independent mass matrix $\CJTGapPD{\mathbf M^2}=\mathbf m^2+\boldsymbol\Pi(0;\boldsymbol\varphi,\CJTGapPD{\mathbf G_{\mathbf M^2}})$. It is therefore equivalent to solving self-consistently for the dressed mass matrix within the constant-mass propagator family, shown in blue:
\begin{equation}
    \CJTGapPD{\mathbf G_{\mathbf M^2}}(K)
    =\bigl(K^2\mathbf1+\CJTGapPD{\mathbf M^2}\bigr)^{-1},
    \qquad
    \CJTGapPD{\mathbf U}^{T}\CJTGapPD{\mathbf M^2}\CJTGapPD{\mathbf U}
    =\operatorname{diag}(\CJTGapPD{M_A^2}).
    \label{eq:interp-local-propagator}
\end{equation}
As in Section~\ref{sec:motivation}, we use $i,j,\ldots$ for the original
fields, $a,b,\ldots$ for the tree-level mass eigenstates,
and $A,B,\ldots$ for the dressed eigenstates. The corresponding spectral decompositions are
\begin{equation}
    \begin{gathered}
        (\CJTGapPD{\mathbf G_{\mathbf M^2}})_{ij}(K)
        =\sum_A\frac{\CJTGapPD{U_{iA}}\CJTGapPD{U_{jA}}}
        {K^2+\CJTGapPD{M_A^2}},\\
        \mathcal I_{ij}[\CJTGapPD{\mathbf G_{\mathbf M^2}}]
        =\int_K(\CJTGapPD{\mathbf G_{\mathbf M^2}})_{ij}(K)
        =\sum_A\CJTGapPD{U_{iA}}\CJTGapPD{U_{jA}}
        \mathcal I^{(1)}(\CJTGapPD{M_A^2}),\\
        \int_P(\CJTGapPD{\mathbf G_{\mathbf M^2}})_{km}(P)
        (\CJTGapPD{\mathbf G_{\mathbf M^2}})_{ln}(P)
        =\sum_{C,D}\CJTGapPD{U_{kC}}\CJTGapPD{U_{mC}}
        \CJTGapPD{U_{lD}}\CJTGapPD{U_{nD}}
        \mathcal I^{(2)}(\CJTGapPD{M_C^2},\CJTGapPD{M_D^2}).
    \end{gathered}
    \label{eq:interp-local-spectrum}
\end{equation}
In this basis the sunset self-energy~\eqref{eq:cjt-sunset-self-energy} reads
\begin{equation}
    \Pi^{\mathrm S}_{ij}(K;\boldsymbol\varphi,\CJTGapPD{\mathbf G_{\mathbf M^2}})
    =-\frac12\sum_{C,D}c_{i,CD}c_{j,CD}\,\mathcal B_{CD}(K),
    \label{eq:interp-sunset-bubble}
\end{equation}
where $\mathcal B_{CD}(K)$ is the bubble of Section~\ref{sec:mot-overlap}, with $\mathcal B_{CD}(0)=\mathcal I^{(2)}(\CJTGapPD{M_C^2},\CJTGapPD{M_D^2})$. Combining this expression with the Hartree self-energy gives the local gap equation,
\begin{equation}
    \begin{aligned}
        \CJTGapPD{M^2_{ij}}
        &=m^2_{ij}+\Pi^{\mathrm H}_{ij}[\CJTGapPD{\mathbf G_{\mathbf M^2}}]
        +\Pi^{\mathrm S}_{ij}(0;\boldsymbol\varphi,\CJTGapPD{\mathbf G_{\mathbf M^2}})\\
        &=m^2_{ij}
        +\frac12\sum_C\lambda_{ij,CC}\mathcal I^{(1)}(\CJTGapPD{M_C^2})\\
        &\quad-\frac12\sum_{C,D}c_{i,CD}c_{j,CD}
        \mathcal I^{(2)}(\CJTGapPD{M_C^2},\CJTGapPD{M_D^2})\\
        &=m^2_{ij}
        +\frac12\,\CJTSelfTadpole{CJTColorPD}{dressed}_{ij}
        -\frac12\,\CJTBubbleZero{CJTColorPD}{dressed}_{ij}.
    \end{aligned}
    \label{eq:interp-local-gap}
\end{equation}
Here $c_{i,CD}$ and $\lambda_{ij,CC}$ are the partially rotated tree vertices of Section~\ref{sec:mot-pd}. Rotating the free indices $i,j$ as well and defining $m^2_{AB}=\CJTGapPD{U_{iA}}m^2_{ij}\CJTGapPD{U_{jB}}$, $c_{ABC}=\CJTGapPD{U_{iA}}c_{i,BC}$, and $\lambda_{ABCD}=\lambda_{ijkl}\CJTGapPD{U_{iA}}\CJTGapPD{U_{jB}}\CJTGapPD{U_{kC}}\CJTGapPD{U_{lD}}$ gives the gap equation in the dressed basis:
\begin{equation}
    \boxed{
        \begin{aligned}
            \CJTGapPD{M_A^2}\delta_{AB}
            &=m^2_{AB}
            +\frac12\sum_C\lambda_{ABCC}\mathcal I^{(1)}(\CJTGapPD{M_C^2})\\
            &\quad-\frac12\sum_{C,D}c_{ACD}c_{BCD}
            \mathcal I^{(2)}(\CJTGapPD{M_C^2},\CJTGapPD{M_D^2}).
        \end{aligned}
    }
    \label{eq:interp-local-dressed-gap}
\end{equation}
The diagonal entries determine the dressed masses, while the off-diagonal entries determine the dressed mixing. Eqs.~\eqref{eq:interp-local-gap} and~\eqref{eq:interp-local-dressed-gap} define the gap equation of local CJT. Only the gap equation is approximated; the vacuum sunset still retains the momentum overlap through $\mathcal B_{BC}(K)$.

\paragraph*{Equivalence with the PD gap.}

We now show that the PD gap equation~\eqref{eq:mot-gap}, whose self-energy is the Hessian of $V_1$ after the replacement $(m_a^2,\mathbf u)\to(\CJTGapPD{M_A^2},\CJTGapPD{\mathbf U})$, coincides with Eq.~\eqref{eq:interp-local-gap}. In terms of the tree-level masses, the Hessian is
\begin{equation}
    \partial_i\partial_jV_1
    =\frac12\sum_a\left[
    (\partial_i\partial_jm_a^2)\mathcal I^{(1)}(m_a^2)
    -(\partial_im_a^2)(\partial_jm_a^2)
    \mathcal I^{(2)}(m_a^2,m_a^2)\right].
    \label{eq:interp-one-loop-chain-hessian}
\end{equation}
To apply the replacement, we first rewrite the mass derivatives in terms of the tree-vertex matrices
\begin{equation}
    \mathbf c_i\equiv\partial_i\mathbf m^2,\qquad
    \boldsymbol\lambda_{ij}\equiv\partial_i\partial_j\mathbf m^2,\qquad
    (\mathbf c_i)_{jk}=c_{ijk},\quad
    (\boldsymbol\lambda_{ij})_{kl}=\lambda_{ijkl}.
    \label{eq:interp-tree-vertex-matrices}
\end{equation}
The Feynman--Hellmann relations, in the form used in Ref.~\cite{Bittar:2025lcr}, give
\begin{gather}
    \partial_i m_a^2
    =(\mathbf u^T\mathbf c_i\mathbf u)_{aa},
    \label{eq:interp-fh-first}\\
    \partial_i\partial_jm_a^2
    =(\mathbf u^T\boldsymbol\lambda_{ij}\mathbf u)_{aa}
    +\sum_{b\ne a}
    \frac{
        (\mathbf u^T\mathbf c_i\mathbf u)_{ab}(\mathbf u^T\mathbf c_j\mathbf u)_{ba}
        +(\mathbf u^T\mathbf c_j\mathbf u)_{ab}(\mathbf u^T\mathbf c_i\mathbf u)_{ba}
    }{m_a^2-m_b^2}.
    \label{eq:interp-fh-second}
\end{gather}
For the two-propagator integral defined in Eq.~\eqref{eq:mot-loop-integrals}, partial fractions give
\begin{equation}
    \frac{\mathcal I^{(1)}(m_a^2)-\mathcal I^{(1)}(m_b^2)}
    {m_a^2-m_b^2}
    =
    -\mathcal I^{(2)}(m_a^2,m_b^2).
    \label{eq:interp-divided-difference}
\end{equation}
Using this identity after substituting the Feynman--Hellmann relations into Eq.~\eqref{eq:interp-one-loop-chain-hessian}, we combine the $a\ne b$ and $a=b$ cubic contributions into a single sum:\footnote{As $m_b^2\to m_a^2$, the difference quotient~\eqref{eq:interp-divided-difference} becomes $d\mathcal I^{(1)}(m_a^2)/dm_a^2=-\mathcal I^{(2)}(m_a^2,m_a^2)$, the relation used in Eq.~\eqref{eq:interp-one-loop-chain-hessian}. The intermediate formula~\eqref{eq:interp-fh-second} assumes distinct eigenvalues. The final Hessian~\eqref{eq:interp-spectral-hessian}, however, also follows by treating $V_1=\frac12\tr\mathcal J(\mathbf m^2)$ as a function of the mass matrix and taking its background derivatives using Fr\'echet derivatives. This formulation remains valid for degenerate eigenvalues.}
\begin{equation}
    \begin{aligned}
        \partial_i\partial_jV_1
        &=\frac12\sum_a(\mathbf u^T\boldsymbol\lambda_{ij}\mathbf u)_{aa}
        \mathcal I^{(1)}(m_a^2)\\
        &\quad-\frac12\sum_{a,b}(\mathbf u^T\mathbf c_i\mathbf u)_{ab}
        (\mathbf u^T\mathbf c_j\mathbf u)_{ba}
        \mathcal I^{(2)}(m_a^2,m_b^2).
    \end{aligned}
    \label{eq:interp-spectral-hessian}
\end{equation}
The replacement $(m_a^2,\mathbf u)\to(\CJTGapPD{M_A^2},\CJTGapPD{\mathbf U})$ now gives
\begin{equation}
    \begin{aligned}
        \left.\partial_i\partial_jV_1\right|_{(m_a^2,\mathbf u)\to
            (\CJTGapPD{M_A^2},\CJTGapPD{\mathbf U})}
        &=\frac12\sum_C\lambda_{ij,CC}
        \mathcal I^{(1)}(\CJTGapPD{M_C^2})\\
        &\quad-\frac12\sum_{C,D}c_{i,CD}c_{j,CD}
        \mathcal I^{(2)}(\CJTGapPD{M_C^2},\CJTGapPD{M_D^2})\\
        &=\Pi^{\mathrm H}_{ij}[\CJTGapPD{\mathbf G_{\mathbf M^2}}]
        +\Pi^{\mathrm S}_{ij}(0;\boldsymbol\varphi,\CJTGapPD{\mathbf G_{\mathbf M^2}}).
    \end{aligned}
    \label{eq:interp-pd-gap-equivalence}
\end{equation}
The two sums are precisely those in Eq.~\eqref{eq:interp-local-gap}, so ordinary PD has the same gap equation as local CJT. Since the PD gap equation is obtained by differentiating with respect
to constant background fields, the resulting self-energy is momentum
independent by construction, with the bubble evaluated at zero external
momentum, $\mathcal B_{CD}(K)\to\mathcal B_{CD}(0)=\mathcal I^{(2)}_{CD}$. The overlap factors $\zeta$, fixed by the variational construction of Section~\ref{sec:variational}, correct this zero-momentum value. Although PD and local CJT share the gap equation, they build different potentials and tadpoles from its solution.

\paragraph*{The local CJT potential.}

Having established the common gap equation, we now evaluate the CJT functional at its local solution. Since this approximate propagator is not stationary under the full two-loop CJT functional, we first recast Eq.~\eqref{eq:cjt-functional} into a form valid for arbitrary propagators. Eliminating $\mathbf D^{-1}$ from the linear trace term using the definition of the residual~\eqref{eq:cjt-residual}, together with the homogeneity relation~\eqref{eq:cjt-euler-homogeneity}, which holds for any propagator, gives
\begin{equation}
    \begin{aligned}
        \frac12\int_K\tr[\mathbf D^{-1}(K)\mathbf G(K)-\mathbf1]
        &=\frac12\int_K\tr[\boldsymbol{\mathcal R}(K)\mathbf G(K)]\\
        &\quad-2\Phi_{\mathrm H}[\mathbf G]-3\Phi_{\mathrm S}[\boldsymbol\varphi,\mathbf G].
    \end{aligned}
    \label{eq:interp-residual-trace}
\end{equation}
Substitution into the original functional~\eqref{eq:cjt-functional} yields
\begin{equation}
    \begin{aligned}
        V_{\mathrm{CJT}}[\boldsymbol\varphi,\mathbf G]
        &=V_0+\frac12\int_K\tr\ln\mathbf G^{-1}(K)
        -\Phi_{\mathrm H}[\mathbf G]-2\Phi_{\mathrm S}[\boldsymbol\varphi,\mathbf G]\\
        &\quad+\frac12\int_K\tr[
        \boldsymbol{\mathcal R}(K;\boldsymbol\varphi,\mathbf G)\mathbf G(K)]\\
        &=V_0+\frac12\,\CJTDeterminant{black}{dressed}
        -\frac18\,\CJTDoubleBubble{black}{dressed}
        +\frac16\,\CJTSunsetVacuum{black}{dressed}
        +\frac12\,\CJTResidualVacuum{black}.
    \end{aligned}
    \label{eq:interp-residual-potential}
\end{equation}
We call Eq.~\eqref{eq:interp-residual-potential} the residual form of the functional. Its first three graphs are those of the full CJT potential~\eqref{eq:cjt-sunset-potential}, now at an arbitrary propagator; the last, a loop with a residual insertion, denotes $\int_K\tr[\boldsymbol{\mathcal R}(K)\mathbf G(K)]$. The residual insertion vanishes for the stationary propagator, which recovers Eq.~\eqref{eq:cjt-sunset-potential}. For the local propagator, substituting the gap equation~\eqref{eq:interp-local-dyson} into the residual definition~\eqref{eq:cjt-residual} gives
\begin{equation}
    \boldsymbol{\mathcal R}(K;\boldsymbol\varphi,\CJTGapPD{\mathbf G_{\mathbf M^2}})
        =\boldsymbol\Pi^{\mathrm S}(K;\boldsymbol\varphi,\CJTGapPD{\mathbf G_{\mathbf M^2}})
        -\boldsymbol\Pi^{\mathrm S}(0;\boldsymbol\varphi,\CJTGapPD{\mathbf G_{\mathbf M^2}}).
    \label{eq:interp-local-residual}
\end{equation}
The Hartree contribution cancels because it is momentum independent. The residual term then becomes
\begin{equation}
    \begin{aligned}
        &\frac12\int_K\tr[
        \boldsymbol{\mathcal R}(K;\boldsymbol\varphi,\CJTGapPD{\mathbf G_{\mathbf M^2}})
        \CJTGapPD{\mathbf G_{\mathbf M^2}}(K)]\\
        &\quad=3\Phi_{\mathrm S}[\boldsymbol\varphi,\CJTGapPD{\mathbf G_{\mathbf M^2}}]
        -\frac12\Pi^{\mathrm S}_{ij}(0;\boldsymbol\varphi,\CJTGapPD{\mathbf G_{\mathbf M^2}})
        \mathcal I_{ij}[\CJTGapPD{\mathbf G_{\mathbf M^2}}]\\
        &\quad=-\frac14\,\CJTSunsetVacuum{CJTColorPD}{dressed}
        +\frac14\,\CJTLocalTraceClosure{CJTColorPD}.
    \end{aligned}
    \label{eq:interp-local-residual-vacuum}
\end{equation}
Both graphs in Eq.~\eqref{eq:interp-local-residual-vacuum} use the same local propagator. In the sunset graph marked $(0)$, the self-energy bubble is evaluated at zero external momentum and therefore factors out of the integral over the closing propagator. Their difference represents the momentum dependence omitted by the local gap. The residual therefore changes the sunset coefficient from $+1/6$ in Eq.~\eqref{eq:interp-residual-potential} to $1/6-1/4=-1/12$ in the local potential~\eqref{eq:interp-local-potential} and generates the $+1/4$ factorized term.

Substituting Eq.~\eqref{eq:interp-local-residual-vacuum} into Eq.~\eqref{eq:interp-residual-potential} gives the local CJT potential. As in the derivation of the Hartree potential~\eqref{eq:cjt-hartree-potential}, we use the spectral decomposition~\eqref{eq:interp-local-spectrum} to evaluate the traces in the dressed basis and obtain
\begin{equation}
    \boxed{
        \begin{aligned}
            V_{\mathrm{local}}(\boldsymbol\varphi)
            &\equiv V_{\mathrm{CJT}}[\boldsymbol\varphi,\CJTGapPD{\mathbf G_{\mathbf M^2}}(\boldsymbol\varphi)]\\
            &=V_0+\frac12\sum_A\mathcal J(\CJTGapPD{M_A^2})
            -\frac18\sum_{A,B}\lambda_{AABB}
            \mathcal I^{(1)}(\CJTGapPD{M_A^2})\mathcal I^{(1)}(\CJTGapPD{M_B^2})\\
            &\quad+\frac14\sum_{A,B,C}c_{ABC}^2
            \mathcal I^{(1)}(\CJTGapPD{M_A^2})
            \mathcal I^{(2)}(\CJTGapPD{M_B^2},\CJTGapPD{M_C^2})\\
            &\quad-\frac1{12}\sum_{A,B,C}c_{ABC}^2
            \mathcal H^{(3)}(\CJTGapPD{M_A^2},\CJTGapPD{M_B^2},\CJTGapPD{M_C^2})\\
            &=V_0+\frac12\,\CJTDeterminant{CJTColorPD}{dressed}
            -\frac18\,\CJTDoubleBubble{CJTColorPD}{dressed}
            +\frac14\,\CJTLocalTraceClosure{CJTColorPD}
            -\frac1{12}\,\CJTSunsetVacuum{CJTColorPD}{dressed}.
        \end{aligned}
    }
    \label{eq:interp-local-potential}
\end{equation}
The two sunset-type graphs differ only in the momentum of the bubble, $\mathcal I^{(1)}_A\mathcal I^{(2)}_{BC}=\int_K\CJTGapPD{G_A}(K)\,\mathcal B_{BC}(0)$ versus $\mathcal H^{(3)}_{ABC}=\int_K\CJTGapPD{G_A}(K)\,\mathcal B_{BC}(K)$. This momentum dependence is what keeps the two terms from combining into the sunset coefficient $1/4-1/12=1/6$ of the full CJT potential~\eqref{eq:cjt-sunset-potential}.

\paragraph*{Comparison with the PD tadpole.}
Eq.~\eqref{eq:cjt-tadpole} gives the tadpole at a stationary propagator, where $\delta V_{\mathrm{CJT}}/\delta\mathbf G=0$ and only the background derivative at fixed propagator contributes. For a nonstationary propagator, its implicit dependence on the background can give an additional contribution to the tadpole through the chain rule~\eqref{eq:cjt-chain-rule}. We call this contribution the \emph{propagator remainder} $\CJTGapPD{\Delta_i}$. For the local CJT propagator, writing the functional derivative in terms of the residual~\eqref{eq:cjt-residual} gives
\begin{equation}
    \begin{aligned}
        \partial_iV_{\mathrm{local}}
        &=\partial_iV_0
        +\frac12 c_{ijk}\mathcal I_{jk}[\CJTGapPD{\mathbf G_{\mathbf M^2}}]
        +\left.\partial_i\Phi_{\mathrm S}[\boldsymbol\varphi,\CJTGapPD{\mathbf G_{\mathbf M^2}}]
        \right|_{\CJTGapPD{\mathbf G_{\mathbf M^2}}}\\
        &\quad+\frac12\int_K\tr[
        \boldsymbol{\mathcal R}(K;\boldsymbol\varphi,\CJTGapPD{\mathbf G_{\mathbf M^2}})
        \,\partial_i\CJTGapPD{\mathbf G_{\mathbf M^2}}(K)].
    \end{aligned}
    \label{eq:interp-local-tadpole}
\end{equation}
The first two terms give the PD tadpole~\eqref{eq:mot-pd-tadpole}.
At fixed propagator, $\partial_i\Phi_{\mathrm H}=0$ by Eq.~\eqref{eq:cjt-hartree-explicit-derivative}, so the third term comes entirely from differentiating the cubic vertices of the sunset.
This gives the lollipop~\eqref{eq:cjt-sunset-explicit-derivative}, which in the dressed basis reads
\begin{equation}
    \left.\partial_i\Phi_{\mathrm S}\right|_{\CJTGapPD{\mathbf G_{\mathbf M^2}}}
    =-\frac16\sum_{A,B,C}\lambda_{i,ABC}c_{ABC}
    \mathcal H^{(3)}(\CJTGapPD{M_A^2},\CJTGapPD{M_B^2},\CJTGapPD{M_C^2})=-\frac16\,\CJTLollipop{CJTColorPD}{dressed}_i,
    \label{eq:interp-local-lollipop}
\end{equation}
with $\lambda_{i,ABC}=\lambda_{ijkl}\CJTGapPD{U_{jA}}\CJTGapPD{U_{kB}}\CJTGapPD{U_{lC}}$.
To evaluate the fourth term of Eq.~\eqref{eq:interp-local-tadpole}, we differentiate the local propagator~\eqref{eq:interp-local-propagator}.
Its inverse has derivative $\partial_i\CJTGapPD{\mathbf G_{\mathbf M^2}^{-1}}(K)=\partial_i\CJTGapPD{\mathbf M^2}$, so
\begin{equation}
    \partial_i\CJTGapPD{\mathbf G_{\mathbf M^2}}(K)
    =-\CJTGapPD{\mathbf G_{\mathbf M^2}}(K)
    (\partial_i\CJTGapPD{\mathbf M^2})
    \CJTGapPD{\mathbf G_{\mathbf M^2}}(K).
    \label{eq:interp-local-propagator-response}
\end{equation}
The local residual~\eqref{eq:interp-local-residual} is the difference between the sunset self-energy at momentum $K$ and its value at zero momentum.
Inserting this difference and Eq.~\eqref{eq:interp-local-propagator-response} into the fourth term gives the propagator remainder
\begin{equation}
    \begin{aligned}
        \CJTGapPD{\Delta_i}
        &\equiv\frac12\int_K\tr\!\left[
        \boldsymbol{\mathcal R}(K)\,\partial_i\CJTGapPD{\mathbf G_{\mathbf M^2}}(K)\right]\\
        &=-\frac12\int_K\tr\!\left[
        \bigl(\boldsymbol\Pi^{\mathrm S}(K)-\boldsymbol\Pi^{\mathrm S}(0)\bigr)
        \CJTGapPD{\mathbf G_{\mathbf M^2}}(K)(\partial_i\CJTGapPD{\mathbf M^2})
        \CJTGapPD{\mathbf G_{\mathbf M^2}}(K)\right].
    \end{aligned}
    \label{eq:interp-local-tadpole-remainder}
\end{equation}
The factor $-1/2$ in the bubble self-energy~\eqref{eq:interp-sunset-bubble} combines with the $-1/2$ in Eq.~\eqref{eq:interp-local-tadpole-remainder} to give coefficients $+1/4$ and $-1/4$ for the $K$ and zero-momentum insertions, respectively. The local gradient thus reads
\begin{equation}
    \partial_iV_{\mathrm{local}}
    =\underbrace{\left(\partial_iV_0+\frac12\,\CJTTadpole{CJTColorPD}{dressed}_i\right)}_{T_i^{\mathrm{PD}}}
    -\underbrace{\frac16\,\CJTLollipop{CJTColorPD}{dressed}_i}_{\text{lollipop}}
    +\underbrace{\frac14\,\CJTDressedVertexSunsetTadpole{CJTColorPD}{dressed}^{(K)}_i
        -\frac14\,\CJTDressedVertexSunsetTadpole{CJTColorPD}{dressed}^{(0)}_i}_{\CJTGapPD{\Delta_i}}.
    \label{eq:interp-local-tadpole-diagrams}
\end{equation}
The two graphs in $\CJTGapPD{\Delta_i}$ follow directly from the two sunset self-energy insertions in Eq.~\eqref{eq:interp-local-tadpole-remainder}. Both contain the same dressed vertex $\partial_i\CJTGapPD{\mathbf M^2}$, but differ in their loop-momentum structure. In the first graph, the bubble carries the outer loop momentum $K$, coupling the two loop integrals, whereas in the second, it is evaluated at zero external momentum, so that the integrals factorize. These are precisely the two momentum contractions compared in Figure~\ref{fig:mot-overlap}.

Although PD and local CJT share the same gap equation, the PD tadpole lacks both the lollipop and the remainder $\CJTGapPD{\Delta_i}$. Adding the lollipop alone leaves a residual curl $-\dd\CJTGapPD{\Delta}$, as discussed in Section~\ref{sec:pd-curl}. The propagator remainder $\CJTGapPD{\Delta_i}$ thus accounts for the momentum-overlap correction to the local CJT tadpole associated with the local gap. At leading order, where the dressed vertex reduces to the tree vertex, it turns the factorized sunset tadpole of PD into the coupled one. The propagator remainder therefore establishes a direct connection between the momentum-overlap and path-dependence problems raised in Section~\ref{sec:motivation}. This connection motivates our variational construction, in which we seek a gap equation that eliminates $\CJTGapPD{\Delta_i}$ and thereby addresses both problems simultaneously.

\paragraph*{The PD potential.}

To compare the potentials themselves, we first derive the diagrammatic identity~\eqref{eq:mot-sunset-derivative} for an arbitrary constant-mass propagator $\mathbf G_{\mathbf M^2}$ with a background-dependent mass matrix. Using the self-energy definition~\eqref{eq:cjt-self-energy} and the propagator derivative~\eqref{eq:interp-local-propagator-response}, we obtain
\begin{equation}
    \begin{aligned}
        \frac{\dd}{\dd\varphi_i}\Phi_{\mathrm S}[\boldsymbol\varphi,\mathbf G_{\mathbf M^2}]
        &=\left.\partial_i\Phi_{\mathrm S}\right|_{\mathbf G_{\mathbf M^2}}
          +\frac12\int_K\tr\!\left[\boldsymbol\Pi^{\mathrm S}(K)\,
              \partial_i\mathbf G_{\mathbf M^2}(K)\right]\\
        &=\left.\partial_i\Phi_{\mathrm S}\right|_{\mathbf G_{\mathbf M^2}}
          -\frac12\int_K\tr\!\left[\boldsymbol\Pi^{\mathrm S}(K)\,
              \mathbf G_{\mathbf M^2}(K)(\partial_i\mathbf M^2)
              \mathbf G_{\mathbf M^2}(K)\right].
    \end{aligned}
    \label{eq:interp-sunset-chain}
\end{equation}
The two terms arise from differentiating the cubic vertices and the propagator lines of the vacuum sunset, yielding the lollipop~\eqref{eq:interp-local-lollipop} with coefficient $-1/6$ and the sunset tadpole with coefficient $+1/4$, respectively. The diagrammatic form of Eq.~\eqref{eq:interp-sunset-chain} is
\begin{equation}
    \frac{\dd}{\dd\varphi_i}\Phi_{\mathrm S}[\boldsymbol\varphi,\mathbf G_{\mathbf M^2}]
    =-\frac16\,\CJTLollipop{black}{dressed}_i
     +\frac14\,\CJTDressedVertexSunsetTadpole{black}{dressed}^{(K)}_i .
    \label{eq:interp-sunset-total-derivative}
\end{equation}

We now notice that, when evaluated at the PD propagator, the two terms on the right-hand side are precisely the lollipop and the $(K)$ contribution to $\CJTGapPD{\Delta_i}$ in Eq.~\eqref{eq:interp-local-tadpole-diagrams}. We can therefore combine these contributions to the local CJT gradient into the total derivative of the vacuum sunset. Rearranging Eq.~\eqref{eq:interp-local-tadpole-diagrams} and integrating along the PD path $\gamma$ defined in Eq.~\eqref{eq:mot-pd-potential}, we obtain the PD potential up to a field-independent constant:
\begin{equation}
    \begin{aligned}
        V_{\mathrm{PD}}(\boldsymbol\varphi;\gamma)
        &=V_{\mathrm{local}}(\boldsymbol\varphi)
          -\Phi_{\mathrm S}[\boldsymbol\varphi,\CJTGapPD{\mathbf G_{\mathbf M^2}}]
          +\frac14\int_\gamma \dd\varphi_i\,
            \CJTDressedVertexSunsetTadpole{CJTColorPD}{dressed}^{(0)}_i\\
        &=V_0+\frac12\,\CJTDeterminant{CJTColorPD}{dressed}
          -\frac18\,\CJTDoubleBubble{CJTColorPD}{dressed}
          +\frac14\,\CJTLocalTraceClosure{CJTColorPD}
          +\frac14\int_\gamma \dd\varphi_i\,
            \CJTDressedVertexSunsetTadpole{CJTColorPD}{dressed}^{(0)}_i .
    \end{aligned}
    \label{eq:interp-pd-local-integral}
\end{equation}
In the second line we use the diagrammatic expression for $V_{\mathrm{local}}$ from Eq.~\eqref{eq:interp-local-potential}.
Using
$V_{\mathrm{local}}(\boldsymbol\varphi)
=V_{\mathrm{CJT}}[\boldsymbol\varphi,\CJTGapPD{\mathbf G_{\mathbf M^2}}]
=V_{\mathrm H}[\boldsymbol\varphi,\CJTGapPD{\mathbf G_{\mathbf M^2}}]
+\Phi_{\mathrm S}[\boldsymbol\varphi,\CJTGapPD{\mathbf G_{\mathbf M^2}}]$, we can write Eq.~\eqref{eq:interp-pd-local-integral} as
\begin{equation}
    \boxed{V_{\mathrm{PD}}(\boldsymbol\varphi;\gamma)
    =V_{\mathrm H}[\boldsymbol\varphi,\CJTGapPD{\mathbf G_{\mathbf M^2}}]
    +\frac14\int_\gamma \dd\varphi_i\,
        \CJTDressedVertexSunsetTadpole{CJTColorPD}{dressed}^{(0)}_i .}
    \label{eq:interp-pd-hartree-integral}
\end{equation}
Here $V_{\mathrm H}[\boldsymbol\varphi,\CJTGapPD{\mathbf G_{\mathbf M^2}}]$ is the Hartree functional evaluated at the PD propagator, not the Hartree potential~\eqref{eq:cjt-hartree-potential}. For this functional the PD gap leaves the residual $-\boldsymbol\Pi^{\mathrm S}(0)$, and inserting it into the residual loop of Eq.~\eqref{eq:interp-residual-potential} gives the $+1/4$ factorized term in Eq.~\eqref{eq:interp-pd-local-integral}.
Thus, at the potential level, PD replaces the vacuum sunset in the local
CJT potential by a line integral involving the zero-momentum sunset
self-energy. The path dependence is entirely contained in this replacement.

If we supplement the PD tadpole with the lollipop while retaining the
local gap equation, we can use Eq.~\eqref{eq:interp-sunset-total-derivative}
to integrate the lollipop along the same path $\gamma$. Up to a
field-independent constant, this gives
\begin{equation}
    \boxed{\begin{aligned}
        V_{\mathrm{PD+lollipop}}(\boldsymbol\varphi;\gamma)
        &\equiv V_{\mathrm{PD}}(\boldsymbol\varphi;\gamma)
          -\frac16\int_\gamma\dd\varphi_i\,
            \CJTLollipop{CJTColorPD}{dressed}_i\\[2pt]
        &=V_{\mathrm{local}}(\boldsymbol\varphi)
          -\frac14\int_\gamma\dd\varphi_i\,
          \left(
            \CJTDressedVertexSunsetTadpole{CJTColorPD}{dressed}^{(K)}_i
            -\CJTDressedVertexSunsetTadpole{CJTColorPD}{dressed}^{(0)}_i
          \right).
    \end{aligned}}
    \label{eq:interp-pd-lollipop-integral}
\end{equation}
Adding the lollipop thus restores the vacuum sunset in the potential,
leaving a line integral of the difference between the factorized and
coupled sunset tadpoles. This integral is precisely minus the integral
of the propagator remainder $\CJTGapPD{\Delta_i}$ in
Eq.~\eqref{eq:interp-local-tadpole-diagrams}. The same remainder therefore
accounts for both the deviation from the local CJT potential and the
remaining path dependence. In Section~\ref{sec:variational}, we will show
that an appropriate modification of the gap equation eliminates this
remainder, making the PD tadpole supplemented with the lollipop integrable.

\subsection[HPD as a hybrid approximation]{HPD as a hybrid approximation}
\label{sec:hpd-cjt}

This subsection establishes that the HPD prescription of Ref.~\cite{Berthiaume2026Hybrid}
is equivalent to one of the hybrid constructions within the CJT framework, in which the original two-loop CJT functional is evaluated at the Hartree propagator~\cite{Marko2013Hybrid}. We consider two hybrid approximations, each keeping the sunset in only one of the gap and the vacuum functional: the first uses the full momentum-dependent gap but omits the vacuum sunset, whereas the second
keeps both vacuum skeletons while using the Hartree gap.
We identify the latter with HPD by comparing its effective
potential with the HPD tadpole-integral prescription.
Table~\ref{tab:interp-hybrid} summarizes both prescriptions alongside full CJT and local CJT.

\begin{table}[htbp]
    \centering
    \small
    \setlength{\tabcolsep}{4pt}
    \begin{tabular}{@{}>{\raggedright\arraybackslash}p{.28\linewidth}
            >{\raggedright\arraybackslash}p{.34\linewidth}
            >{\raggedright\arraybackslash}p{.32\linewidth}@{}}
        \toprule
        Construction & Gap self-energy & Vacuum skeletons\\
        \midrule
        Full CJT &
        $\frac12\,\CJTSelfTadpole{CJTColorFullSunset}{dressed}
        -\frac12\,\CJTBubble{CJTColorFullSunset}{dressed}^{(K)}$ &
        $\frac18\,\CJTDoubleBubble{CJTColorFullSunset}{dressed}
        -\frac1{12}\,\CJTSunsetVacuum{CJTColorFullSunset}{dressed}$\\[5pt]
        Local CJT &
        $\frac12\,\CJTSelfTadpole{CJTColorPD}{dressed}
        -\frac12\,\CJTBubbleZero{CJTColorPD}{dressed}$ &
        $\frac18\,\CJTDoubleBubble{CJTColorPD}{dressed}
        -\frac1{12}\,\CJTSunsetVacuum{CJTColorPD}{dressed}$\\[5pt]
        Hybrid omitting the vacuum sunset &
        $\frac12\,\CJTSelfTadpole{CJTColorFullSunset}{dressed}
        -\frac12\,\CJTBubble{CJTColorFullSunset}{dressed}^{(K)}$ &
        $\frac18\,\CJTDoubleBubble{CJTColorFullSunset}{dressed}$\\[5pt]
        Hybrid with a Hartree gap &
        $\frac12\,\CJTSelfTadpole{CJTColorHartree}{dressed}$ &
        $\frac18\,\CJTDoubleBubble{CJTColorHartree}{dressed}
        -\frac1{12}\,\CJTSunsetVacuum{CJTColorHartree}{dressed}$\\
        \bottomrule
    \end{tabular}
    \caption{Gap and vacuum choices shown diagrammatically, with the propagator prescription indicated by colour. Full CJT, local CJT and the hybrid with a Hartree gap retain both two-loop vacuum skeletons. The third row uses the full CJT gap and retains only the double bubble in the vacuum functional. The vacuum column gives the skeleton weights in the original functional; their coefficients in the effective potential follow after using the corresponding gap equation.}
    \label{tab:interp-hybrid}
\end{table}

\paragraph*{Hybrid omitting the vacuum sunset.}

For the first construction, we solve the full gap equation~\eqref{eq:cjt-sunset-gap} and omit the sunset from the vacuum functional. Subtracting $\Phi_{\mathrm S}$ from the full CJT potential~\eqref{eq:cjt-sunset-potential} at the same propagator gives
\begin{equation}
        \begin{aligned}
            V_{\mathrm H}[\boldsymbol\varphi,\CJTGapFullSunset{\mathbf G}]
            &=V_0+\frac12\int_K\tr\ln\CJTGapFullSunset{\mathbf G^{-1}}(K)
            -\Phi_{\mathrm H}[\CJTGapFullSunset{\mathbf G}]
            -3\Phi_{\mathrm S}[\boldsymbol\varphi,\CJTGapFullSunset{\mathbf G}]\\
            &=V_0+\frac12\,\CJTDeterminant{CJTColorFullSunset}{dressed}
            -\frac18\,\CJTDoubleBubble{CJTColorFullSunset}{dressed}
            +\frac14\,\CJTSunsetVacuum{CJTColorFullSunset}{dressed}.
        \end{aligned}
    \label{eq:interp-vacuum-omitted-hybrid}
\end{equation}
To see what this choice omits, treat the sunset as a perturbation about the Hartree solution, which it shifts at first order. For the Hartree functional, $\Phi=\Phi_{\mathrm H}$, the first-order variation~\eqref{eq:cjt-functional-variation} vanishes at the Hartree propagator, whose gap equation~\eqref{eq:cjt-hartree-gap} sets the residual to zero; for the two-loop CJT functional the residual there is $\boldsymbol\Pi^{\mathrm S}$, itself first order in the sunset, so Eq.~\eqref{eq:cjt-functional-variation} is the product of two first-order quantities.
In both cases the propagator shift changes the functional only at second
order, whereas the vacuum sunset contributes at first order. The first
construction thus keeps a second-order effect and drops a first-order one.
The second hybrid makes the opposite choice and is therefore exact to first order
in the sunset. In the companion paper, we expand the
effective potential about the Hartree solution through second order in the
sunset and derive the leading correction missed by each hybrid prescription~\cite{CompanionII}.

\paragraph*{Hybrid with a Hartree gap.}

We therefore turn to the original two-loop CJT functional evaluated at the orange Hartree propagator. We use the residual form~\eqref{eq:interp-residual-potential}, which remains valid for an arbitrary propagator. The Hartree gap~\eqref{eq:cjt-hartree-gap} can be written as
\begin{equation}
    \mathbf D^{-1}(K;\boldsymbol\varphi)
    -\CJTGapHartree{\mathbf G_{\mathbf M^2}^{-1}}(K)
    +\boldsymbol\Pi^{\mathrm H}[\CJTGapHartree{\mathbf G_{\mathbf M^2}}]
    =\mathbf0.
    \label{eq:interp-hartree-functional-gap}
\end{equation}
The residual~\eqref{eq:cjt-residual} of the two-loop CJT functional is $\boldsymbol{\mathcal R}=\mathbf D^{-1}-\mathbf G^{-1}+\boldsymbol\Pi^{\mathrm H}+\boldsymbol\Pi^{\mathrm S}$, so this gap equation reduces it to the sunset self-energy. Together with the $n=3$ homogeneity relation~\eqref{eq:cjt-euler-homogeneity}, this gives
\begin{equation}
    \begin{gathered}
        \boldsymbol{\mathcal R}(K;\boldsymbol\varphi,\CJTGapHartree{\mathbf G_{\mathbf M^2}})
        =\boldsymbol\Pi^{\mathrm S}(K;\boldsymbol\varphi,\CJTGapHartree{\mathbf G_{\mathbf M^2}}),\\
        \frac12\int_K\tr[
        \boldsymbol\Pi^{\mathrm S}(K;\boldsymbol\varphi,\CJTGapHartree{\mathbf G_{\mathbf M^2}})
        \CJTGapHartree{\mathbf G_{\mathbf M^2}}(K)]
        =3\Phi_{\mathrm S}[\boldsymbol\varphi,\CJTGapHartree{\mathbf G_{\mathbf M^2}}].
    \end{gathered}
    \label{eq:interp-hartree-sunset-residual}
\end{equation}
In Eq.~\eqref{eq:interp-residual-potential}, the residual term $\frac12\int_K\tr[\boldsymbol{\mathcal R}\CJTGapHartree{\mathbf G_{\mathbf M^2}}]$ therefore equals $3\Phi_{\mathrm S}$ and turns the $-2\Phi_{\mathrm S}$ term into $+\Phi_{\mathrm S}$. The potential in this hybrid approximation is therefore the Hartree potential plus the vacuum sunset evaluated at the same propagator:
\begin{equation}
    \boxed{\begin{aligned}
        V_{\mathrm{hyb}}(\boldsymbol\varphi)
        &\equiv V_{\mathrm{CJT}}[\boldsymbol\varphi,\CJTGapHartree{\mathbf G_{\mathbf M^2}}]\\
        &=V_{\mathrm H}(\boldsymbol\varphi)-\frac1{12}\sum_{A,B,C}c_{ABC}^2
        \mathcal H^{(3)}(\CJTGapHartree{M_A^2},\CJTGapHartree{M_B^2},\CJTGapHartree{M_C^2})\\
        &=V_0+\frac12\,\CJTDeterminant{CJTColorHartree}{dressed}
        -\frac18\,\CJTDoubleBubble{CJTColorHartree}{dressed}
        -\frac1{12}\,\CJTSunsetVacuum{CJTColorHartree}{dressed}.
    \end{aligned}}
    \label{eq:interp-hpd-components}
\end{equation}
All rotated tensors in this equation are defined using the Hartree rotation matrix shown in orange. Comparing this result with the HPD potential~\eqref{eq:mot-hpd-closed} and the Hartree potential~\eqref{eq:cjt-hartree-potential},
we immediately find
\begin{equation}
    V_{\mathrm{hyb}}(\boldsymbol\varphi)=V_{\mathrm H}(\boldsymbol\varphi)
        +\Phi_{\mathrm S}[\boldsymbol\varphi,\CJTGapHartree{\mathbf G_{\mathbf M^2}}]=V_{\mathrm{HPD}}(\boldsymbol\varphi).
    \label{eq:cjt-hpd-evaluation}
\end{equation}
For any number of mixing scalars, HPD thus coincides exactly with
what we call \emph{hybrid two-loop CJT} (\emph{hybrid CJT} for short), in which the two-loop functional
is evaluated at the Hartree propagator rather than at its stationary
point. Once the matrix Hartree gap is solved, Eq.~\eqref{eq:cjt-hpd-evaluation} therefore gives the HPD potential directly at each background point, without integrating the tadpole along a path in field space and solving the gap equation at each intermediate point. Section~\ref{sec:pd-curl} provides an independent proof of the Hartree tadpole identity through integrability.

The sunset coefficients in hybrid and full CJT differ because the linear trace
in Eq.~\eqref{eq:cjt-functional} closes each self-energy in the gap equation
into a vacuum graph. At the Hartree propagator, the trace gives only
$-2\Phi_{\mathrm H}$, so the vacuum sunset $\Phi_{\mathrm S}$ retains
its skeleton weight $-1/12$. At the stationary propagator of full CJT,
the same trace gives $-2\Phi_{\mathrm H}-3\Phi_{\mathrm S}$. Adding the vacuum sunset $\Phi_{\mathrm S}$ leaves a net sunset term $-2\Phi_{\mathrm S}$,
with coefficient $+1/6$ in Eq.~\eqref{eq:cjt-sunset-potential}.

Differentiating the hybrid potential~\eqref{eq:cjt-hpd-evaluation} gives the Hartree tadpole~\eqref{eq:cjt-hartree-tadpole} plus the total derivative of the vacuum sunset. Evaluating the sunset identity~\eqref{eq:interp-sunset-total-derivative} at the Hartree propagator as in Eq.~\eqref{eq:mot-sunset-derivative}, we obtain
\begin{equation}
    T_i^{\mathrm{HPD}}\equiv\partial_iV_{\mathrm{HPD}}
    =\underbrace{\partial_iV_0
        +\frac12\,\CJTTadpole{CJTColorHartree}{dressed}_i}_{T_i^{\mathrm H}}
    -\underbrace{\frac16\,\CJTLollipop{CJTColorHartree}{dressed}_i}_{\text{lollipop}}
    +\underbrace{\frac14\,\CJTDressedVertexSunsetTadpole{CJTColorHartree}{dressed}^{(K)}_i}_{\CJTGapHartree{\Delta_i}} .
    \label{eq:interp-hpd-tadpole}
\end{equation}
The last term comes from differentiating the propagator lines of the vacuum sunset and is therefore the HPD propagator remainder.
Using Eq.~\eqref{eq:interp-hartree-sunset-residual} to replace $\boldsymbol{\mathcal R}(K)$ by $\boldsymbol\Pi^{\mathrm S}(K)$ in the definition in the first line of Eq.~\eqref{eq:interp-local-tadpole-remainder}, we obtain
\begin{equation}
    \CJTGapHartree{\Delta_i}
    =\frac12\int_K\tr\!\left[\boldsymbol\Pi^{\mathrm S}(K)
      \,\partial_i\CJTGapHartree{\mathbf G_{\mathbf M^2}}(K)\right]
    =\frac14\,\CJTDressedVertexSunsetTadpole{CJTColorHartree}{dressed}^{(K)}_i .
    \label{eq:interp-hpd-propagator-term}
\end{equation}
At leading order, the filled vertex
reduces to the tree-level cubic coupling,
so this graph reproduces the two-loop sunset tadpole with its symmetry
factor $1/4$. Unlike $\CJTGapPD{\Delta_i}$ in Eq.~\eqref{eq:interp-local-tadpole-diagrams}, it has no zero-momentum subtraction, because the Hartree gap contains no sunset self-energy. The bubble in this term carries the loop momentum $K$ and
the overlap is retained. In PD, by contrast, the sunset enters through the gap at zero
momentum. Inserting this bubble into the one-loop tadpole factorizes the
loop integrals and miscounts the sunset contribution
(Section~\ref{sec:mot-overlap}). Section~\ref{sec:variational} replaces
the zero-momentum bubble by its propagator-weighted momentum average within
variational CJT, which corrects this miscounting.

\subsection[Tadpole integrability]{Tadpole integrability}
\label{sec:pd-curl}

We now study the integrability of the PD and HPD tadpoles. Section~\ref{sec:mot-pd} traced the path dependence of PD to the curl~\eqref{eq:mot-pd-curl}, and Section~\ref{sec:mot-hpd} stated that the curl of the HPD tadpole vanishes. Both statements follow from the first identity~\eqref{eq:interp-general-curl} derived below. The curl of a dressed one-loop tadpole is determined by the exterior product of the differentials of the loop integral matrix and the self-energy that dresses the propagator. For the Hartree self-energy this product vanishes by the symmetry of the quartic tensor, which makes the HPD integral path independent. For PD the background derivative of the zero-momentum sunset self-energy is the sole obstruction to integrability. The second identity gives the curl of the lollipop.

\paragraph*{Differential formulas for the tadpoles.}
We use differential forms on the background-field space, with $\dd$
acting only on $\boldsymbol\varphi$, and begin with a general local gap
equation whose momentum-independent self-energy is unspecified,
\begin{equation}
    \mathbf M^2=\mathbf m^2+\boldsymbol\Pi.
    \label{eq:interp-general-local-gap}
\end{equation}
For a general local gap, the one-loop term of the PD tadpole~\eqref{eq:mot-pd-tadpole} can be written as
\begin{equation}
    \left.\partial_iV_1\right|_{(m_a^2,\mathbf u)\to(M_A^2,\mathbf U)}
    =\frac12\sum_A c_{i,AA}\,\mathcal I^{(1)}(M_A^2)
    =\frac12c_{ijk}\mathcal I_{jk}[\mathbf G_{\mathbf M^2}].
    \label{eq:interp-dressed-tadpole-components}
\end{equation}
The last equality inserts the rotated vertex $c_{i,AA}=c_{ijk}U_{jA}U_{kA}$ and uses the spectral form~\eqref{eq:interp-local-spectrum} of $\boldsymbol{\mathcal I}[\mathbf G_{\mathbf M^2}]=\int_K\mathbf G_{\mathbf M^2}(K)$.

We write the dressed one-loop tadpole and the lollipop~\eqref{eq:cjt-sunset-explicit-derivative} as the one-forms
\begin{equation}
    \begin{aligned}
        \tau[\mathbf G_{\mathbf M^2}]
        &\equiv\frac12\,c_{ijk}\,\mathcal I_{ij}[\mathbf G_{\mathbf M^2}]\,\dd\varphi_k
        =\frac12\,\CJTTadpole{black}{dressed}_k\,\dd\varphi_k,\\
        \ell[\mathbf G_{\mathbf M^2}]
        &\equiv\left.\partial_i\Phi_{\mathrm S}
            [\boldsymbol\varphi,\mathbf G_{\mathbf M^2}]\right|_{\mathbf G_{\mathbf M^2}}\,\dd\varphi_i
        =-\frac16\,\CJTLollipop{black}{dressed}_i\,\dd\varphi_i.
    \end{aligned}
    \label{eq:interp-dressed-one-form}
\end{equation}
The derivative defining $\ell$ acts on the cubic vertices at fixed propagator. Evaluated at the PD and Hartree propagators with their corresponding self-energies, the full tadpole one-form yields the tadpoles~\eqref{eq:mot-pd-tadpole} and~\eqref{eq:cjt-hartree-tadpole},
\begin{equation}
    \dd V_0+\tau[\CJTGapPD{\mathbf G_{\mathbf M^2}}]=T_i^{\mathrm{PD}}\,\dd\varphi_i,
    \qquad
    \dd V_0+\tau[\CJTGapHartree{\mathbf G_{\mathbf M^2}}]=T_i^{\mathrm H}\,\dd\varphi_i.
    \label{eq:interp-pd-hartree-one-forms}
\end{equation}

We now compute the exterior derivatives of $\tau$ and $\ell$, whose components give the corresponding curls. Combining the tree-level vertex relation~\eqref{eq:interp-tree-vertex-matrices}
with the local gap equation~\eqref{eq:interp-general-local-gap}, we have
\begin{equation}
    c_{ijk}\,\dd\varphi_k=\dd m^2_{ij}=\dd M^2_{ij}-\dd\Pi_{ij}.
    \label{eq:interp-mass-differential}
\end{equation}
Taking the exterior derivative of $\tau$ defined in
Eq.~\eqref{eq:interp-dressed-one-form} and using this relation, we obtain
\begin{equation}
    \begin{aligned}
        \dd\tau
        &=\frac12\tr\!\bigl[\dd\boldsymbol{\mathcal I}[\mathbf G_{\mathbf M^2}]\wedge\dd\mathbf m^2\bigr]\\
        &=\frac12\tr\!\bigl[\dd\boldsymbol{\mathcal I}[\mathbf G_{\mathbf M^2}]\wedge\dd\mathbf M^2\bigr]
         -\frac12\tr\!\bigl[\dd\boldsymbol{\mathcal I}[\mathbf G_{\mathbf M^2}]\wedge\dd\boldsymbol\Pi\bigr].
    \end{aligned}
    \label{eq:interp-tadpole-exterior-derivative}
\end{equation}
For matrix-valued forms we use
$\tr(A\wedge B)=\sum_{i,j}A_{ij}\wedge B_{ji}$.
The first term vanishes by virtue of the local form of the propagator.
Indeed, Eq.~\eqref{eq:interp-local-propagator} gives
$\dd\mathbf G_{\mathbf M^2}^{-1}(K)=\dd\mathbf M^2$,
which, together with the determinant identity
$\dd\ln\det A=\tr(A^{-1}\dd A)$, yields
\begin{equation}
    \begin{aligned}
        \tr\!\bigl[\boldsymbol{\mathcal I}[\mathbf G_{\mathbf M^2}]\,\dd\mathbf M^2\bigr]
        &=\int_K\tr\!\left[\mathbf G_{\mathbf M^2}(K)\,\dd\mathbf G_{\mathbf M^2}^{-1}(K)\right]\\
        &=\dd\!\int_K\ln\det\mathbf G_{\mathbf M^2}^{-1}(K).
    \end{aligned}
    \label{eq:interp-logdet-differential}
\end{equation}
The one-form on the left-hand side is therefore exact, implying
$\tr\!\bigl[\dd\boldsymbol{\mathcal I}[\mathbf G_{\mathbf M^2}]\wedge\dd\mathbf M^2\bigr]=0$.
The curl of $\tau$ is thus entirely determined by the self-energy term
in Eq.~\eqref{eq:interp-tadpole-exterior-derivative}.

For the lollipop, we consider the total background differential of the
vacuum sunset $\dd\Phi_{\mathrm S}$, which depends on the background both directly through
the cubic vertices and implicitly through the dressed propagator.
The differentiation at fixed propagator gives the lollipop
one-form $\ell$, while the implicit contribution is determined by
the functional derivative of the vacuum sunset with respect to the
propagator, which equals half the sunset self-energy by
Eq.~\eqref{eq:cjt-self-energy}. Thus
\begin{equation}
    \dd\Phi_{\mathrm S}[\boldsymbol\varphi,\mathbf G_{\mathbf M^2(\boldsymbol\varphi)}]
    =\ell[\mathbf G_{\mathbf M^2}]
    +\frac12\int_K\tr\!\bigl[\boldsymbol\Pi^{\mathrm S}(K)\,\dd\mathbf G_{\mathbf M^2}(K)\bigr].
    \label{eq:interp-sunset-total-differential}
\end{equation}
Taking one further exterior derivative and using $\dd^2=0$ gives
\begin{equation}
    0=\dd\ell[\mathbf G_{\mathbf M^2}]
      +\frac12\int_K\tr\!\bigl[\dd\boldsymbol\Pi^{\mathrm S}(K)\wedge\dd\mathbf G_{\mathbf M^2}(K)\bigr].
    \label{eq:interp-sunset-second-differential}
\end{equation}
We thus arrive at the general expressions for the exterior derivatives
of the two tadpole one-forms,
\begin{equation}
    \boxed{
        \begin{aligned}
            \dd\tau[\mathbf G_{\mathbf M^2}]
            &=-\frac12\tr\!\bigl[\dd\boldsymbol{\mathcal I}[\mathbf G_{\mathbf M^2}]\wedge\dd\boldsymbol\Pi\bigr],\\
            \dd\ell[\mathbf G_{\mathbf M^2}]
            &=+\frac12\int_K\tr\!\bigl[\dd\mathbf G_{\mathbf M^2}(K)\wedge\dd\boldsymbol\Pi^{\mathrm S}(K)\bigr].
        \end{aligned}
    }
    \label{eq:interp-general-curl}
\end{equation}
In the first identity, $\boldsymbol\Pi$ denotes the momentum-independent
self-energy entering the chosen local gap equation, whose background
dependence determines the integrability of the dressed one-loop
tadpole. For the PD gap, the components of this identity reproduce
Eq.~\eqref{eq:mot-pd-curl}.
The second identity governs the integrability of the lollipop and
involves instead the full momentum-dependent sunset self-energy
$\boldsymbol\Pi^{\mathrm S}(K)$ defined in
Eq.~\eqref{eq:cjt-sunset-self-energy}, irrespective of whether the
sunset is included in the gap equation.
In both identities, the self-energies are evaluated with the same
local propagator, and all differentials are taken with respect to
the background fields in the original field basis.

\paragraph*{Hartree and PD tadpoles.}
Taking the differential of the Hartree self-energy~\eqref{eq:cjt-hartree-self-energy}
and substituting it into Eq.~\eqref{eq:interp-general-curl}, we obtain
\begin{equation}
    \begin{gathered}
        \dd\Pi^{\mathrm H}_{ij}
        =\frac12\tr\!\bigl[\boldsymbol\lambda_{ij}\,
            \dd\boldsymbol{\mathcal I}[\CJTGapHartree{\mathbf G_{\mathbf M^2}}]\bigr],\\
        \dd\tau[\CJTGapHartree{\mathbf G_{\mathbf M^2}}]
        =-\frac12\tr\!\bigl[
            \dd\boldsymbol{\mathcal I}[\CJTGapHartree{\mathbf G_{\mathbf M^2}}]\wedge\dd\boldsymbol\Pi^{\mathrm H}\bigr]
        =0.
    \end{gathered}
    \label{eq:interp-hartree-closure}
\end{equation}

The exchange symmetry $\lambda_{ijkl}=\lambda_{klij}$ makes the
contraction with the antisymmetric exterior product vanish, so the
Hartree tadpole is curl-free. Its primitive can also be obtained directly.
Using Eqs.~\eqref{eq:interp-mass-differential}
and~\eqref{eq:interp-logdet-differential}, together with the Hartree
self-energy differential above, we find
\begin{equation}
    \begin{aligned}
        \tau[\CJTGapHartree{\mathbf G_{\mathbf M^2}}]
        &=\frac12\tr\!\left[\boldsymbol{\mathcal I}[\CJTGapHartree{\mathbf G_{\mathbf M^2}}]
        \bigl(\dd\CJTGapHartree{\mathbf M^2}-\dd\boldsymbol\Pi^{\mathrm H}\bigr)\right]\\
        &=\dd\left(
            \frac12\int_K\ln\det\CJTGapHartree{\mathbf G_{\mathbf M^2}^{-1}}(K)
            -\frac14\tr\!\bigl[\boldsymbol\Pi^{\mathrm H}
            \,\boldsymbol{\mathcal I}[\CJTGapHartree{\mathbf G_{\mathbf M^2}}]\bigr]
        \right)\\
        &=\dd\bigl(V_{\mathrm H}(\boldsymbol\varphi)-V_0(\boldsymbol\varphi)\bigr).
    \end{aligned}
    \label{eq:interp-hartree-differential}
\end{equation}
Here the same exchange symmetry ensures that the self-energy term
is the exact differential of the Hartree skeleton.
The primitive is thus precisely the loop part of the Hartree
potential~\eqref{eq:cjt-hartree-potential}.
 This gives a second proof, independent of the envelope identity used in Section~\ref{sec:hartree}, that the tadpole integral in the HPD
prescription~\eqref{eq:mot-hpd} is path independent for any number of
mixing scalars. Up to a field-independent constant, we obtain
\begin{equation}
    \begin{aligned}
        V_{\mathrm{HPD}}(\boldsymbol\varphi)
        &=V_0(\boldsymbol\varphi)+
          \int_\gamma\tau[\CJTGapHartree{\mathbf G_{\mathbf M^2}}]
          +\Phi_{\mathrm S}[\boldsymbol\varphi,\CJTGapHartree{\mathbf G_{\mathbf M^2}}]\\
        &=V_{\mathrm H}(\boldsymbol\varphi)
          +\Phi_{\mathrm S}[\boldsymbol\varphi,\CJTGapHartree{\mathbf G_{\mathbf M^2}}].
    \end{aligned}
    \label{eq:interp-hpd-reformulation}
\end{equation}
This is the hybrid CJT potential~\eqref{eq:cjt-hpd-evaluation}, so we can
compute $V_{\mathrm{HPD}}$ at any background point by solving the Hartree
gap equation and evaluating one vacuum sunset there.

For the PD gap equation, $\boldsymbol\Pi=\boldsymbol\Pi^{\mathrm H}+\boldsymbol\Pi^{\mathrm S}(0)$,
with both self-energies and the tadpole evaluated at
$\CJTGapPD{\mathbf G_{\mathbf M^2}}$.
The Hartree contribution cancels by the same symmetry, leaving
\begin{equation}
    \dd\tau[\CJTGapPD{\mathbf G_{\mathbf M^2}}]
    =-\frac12\tr\!\bigl[\dd\boldsymbol{\mathcal I}[\CJTGapPD{\mathbf G_{\mathbf M^2}}]
        \wedge\dd\boldsymbol\Pi^{\mathrm S}(0)\bigr].
    \label{eq:interp-pd-sunset-curl}
\end{equation}
The background derivative of the sunset self-energy is therefore the only
contribution to the curl of the PD one-loop tadpole. The path dependence of multi-field PD found in Section~\ref{sec:mot-pd} thus arises from a mismatch between
its gap equation and its tadpole. Dropping the sunset self-energy
$\boldsymbol\Pi^{\mathrm S}(0)$ from the gap recovers the Hartree tadpole, whose integral is path independent.

If we retain the PD gap equation, does adding the lollipop to the
tadpole suffice to restore path independence?
We evaluate the lollipop curl in~\eqref{eq:interp-general-curl}
at the PD propagator $\CJTGapPD{\mathbf G_{\mathbf M^2}}$.
Adding it to~\eqref{eq:interp-pd-sunset-curl} and using
$\dd\boldsymbol{\mathcal I}[\CJTGapPD{\mathbf G_{\mathbf M^2}}]=\int_K\dd\CJTGapPD{\mathbf G_{\mathbf M^2}}(K)$ gives
\begin{equation}
    \begin{aligned}
        \dd\bigl(\tau[\CJTGapPD{\mathbf G_{\mathbf M^2}}]+\ell[\CJTGapPD{\mathbf G_{\mathbf M^2}}]\bigr)
        &=\frac12\int_K\tr\!\left[\dd\CJTGapPD{\mathbf G_{\mathbf M^2}}(K)\wedge
        \dd\!\bigl(\boldsymbol\Pi^{\mathrm S}(K)-\boldsymbol\Pi^{\mathrm S}(0)\bigr)\right]\\
        &=-\dd\CJTGapPD{\Delta}.
    \end{aligned}
    \label{eq:interp-lollipop-curl-remainder}
\end{equation}
The second line follows by writing Eq.~\eqref{eq:interp-local-tadpole-diagrams} as $\dd(V_{\mathrm{local}}-V_0)=\tau+\ell+\CJTGapPD{\Delta}$ and taking an exterior derivative.
The two curls fail to cancel because the sunset bubble in the lollipop curl carries the outer loop momentum $K$, while the PD gap evaluates it at zero external momentum.
The resulting self-energy difference is precisely the one that enters the propagator remainder~\eqref{eq:interp-local-tadpole-remainder}.
For several background fields, $\dd\CJTGapPD{\Delta}$ is generically nonzero, so
the tadpole integral remains path dependent even with the lollipop
included. We defer a quantitative assessment of this path dependence to the companion
paper~\cite{CompanionII}.

Eqs.~\eqref{eq:interp-local-tadpole-diagrams}
and~\eqref{eq:interp-lollipop-curl-remainder} identify two related
roles of the propagator remainder $\CJTGapPD{\Delta_i}$. For the local propagator,
it supplies the momentum-overlap correction to the CJT tadpole, while $-\dd\CJTGapPD{\Delta}$ gives the
remaining curl of the PD tadpole after the lollipop is included.
The remaining path dependence is therefore controlled by the same momentum-overlap contribution that PD omits.

\paragraph*{Stationarity and integrability.}

This raises a natural question: can we choose a gap equation such that
the propagator remainder $\Delta$ vanishes? The dressed one-loop tadpole plus the lollipop would
then be the exact differential of the loop part of the potential.
For a general propagator $\mathbf G_{\mathbf M^2}$ in the constant-mass family, the chain
rule~\eqref{eq:cjt-chain-rule} gives the propagator remainder in the
same form as~\eqref{eq:interp-local-tadpole-remainder},
\begin{equation}
    \Delta
    =\frac12\int_K\tr\!\bigl[\boldsymbol{\mathcal R}(K)\,\dd\mathbf G_{\mathbf M^2}(K)\bigr].
    \label{eq:interp-remainder-one-form}
\end{equation}
Comparing this expression with Eq.~\eqref{eq:cjt-functional-variation},
we see that the right-hand side is precisely the contribution to the
variation of $V_{\mathrm{CJT}}$ arising from the change in the propagator
induced by a variation of the background fields. This observation
suggests that we can eliminate $\Delta$ by imposing an appropriate
stationarity condition within the constant-mass family of propagators.

Within this family, the background dependence of the propagator enters
entirely through the mass matrix, so that any background-induced
variation of the propagator is determined by
$\dd\mathbf M^2=(\partial_i\mathbf M^2)\,\dd\varphi_i$.
If, at each fixed background, we determine $\mathbf M^2$ by requiring
$V_{\mathrm{CJT}}$ to be stationary under arbitrary symmetric mass
variations $\delta\mathbf M^2$, the propagator remainder will vanish
in every background direction. This provides a variational prescription
for determining the mass matrix. The corresponding gap equation is
obtained by substituting
$\delta\mathbf G_{\mathbf M^2}
=-\mathbf G_{\mathbf M^2}\,\delta\mathbf M^2\,\mathbf G_{\mathbf M^2}$
into Eq.~\eqref{eq:cjt-functional-variation},
\begin{equation}
    \delta_{\mathbf M^2}V_{\mathrm{CJT}}=0
    \quad\Longleftrightarrow\quad
    \int_K\mathbf G_{\mathbf M^2}(K)\,
    \boldsymbol{\mathcal R}(K)\,\mathbf G_{\mathbf M^2}(K)=\mathbf0.
    \label{eq:interp-variational-projection-preview}
\end{equation}
In the next section, we develop the gap equation based on this
variational condition and show how the resulting scheme refines PD
and addresses the momentum-overlap problem.

\section[Variational two-loop CJT]{Variational two-loop CJT}
\label{sec:variational}

Ordinary PD has two limitations. First, evaluating the sunset self-energy at zero external momentum in the gap equation, as in local CJT, factorizes the coupled loop integrals entering the sunset tadpole (Section~\ref{sec:mot-overlap}). Second, adding the lollipop to the multi-field PD tadpole still leaves a nonzero curl, as it omits the propagator remainder $\CJTGapPD{\Delta_i}$ in the local CJT gradient (Section~\ref{sec:pd-curl}). To address both problems, we adopt a variational approximation within the complete two-loop CJT truncation.

The local prescription first derives the momentum-dependent gap equation and then evaluates the self-energy at zero momentum. The variational approximation instead restricts the propagator to a constant-mass form before varying the functional with respect to the mass matrix, following the Rayleigh--Ritz approach~\cite{AmelinoCamelia1996RayleighRitz}. We call this approximation \emph{variational two-loop CJT}, or \emph{variational CJT} for short. The resulting stationarity condition determines a propagator-weighted momentum average of the sunset self-energy, which automatically yields the exact overlap factors $\zeta_{ABCD}$ of~\eqref{eq:mot-zeta} (Section~\ref{sec:variational-gap}). The same condition eliminates the propagator remainder from the gradient of the variational potential, leaving exactly the PD tadpole evaluated with the corrected gap, plus the lollipop (Section~\ref{sec:variational-potential}). Section~\ref{sec:variational-integrability} shows that, when the gap uses the averaged sunset self-energy, the curls of the dressed one-loop tadpole and the lollipop cancel exactly.

\begin{figure}[tbp]
\centering
\begin{tikzpicture}[cjt map]
\node[map bar, map var] (C) at (0,0)
    {\MapV{One stationarity condition within the constant-mass family}~\eqref{eq:var-mass-variation}};
\node[map box, map var, minimum height=1.25cm] (L) at ($(C.south)+(-3.85,-9mm)$)
    {propagator-weighted average of $\boldsymbol\Pi^{\mathrm S}(K)$~\eqref{eq:var-averaged-components}\\
     \MapV{overlap factors $\zeta_{ABCD}$ in the gap}~\eqref{eq:var-dressed-gap}};
\node[map box, map var, minimum height=1.25cm] (R) at ($(C.south)+(3.85,-9mm)$)
    {no propagator remainder, $\CJTGapVar{\Delta_i}=0$~\eqref{eq:var-remainder-projection}\\
     \MapV{gradient = PD tadpole + lollipop}~\eqref{eq:var-tadpole-diagrams}};
\draw[map arrow, draw=CJTColorVar] (L.north |- C.south) -- node[map label, right] {gap equation\\Section~\ref{sec:variational-gap}} (L.north);
\draw[map arrow, draw=CJTColorVar] (R.north |- C.south) -- node[map label, right] {tadpole\\Section~\ref{sec:variational-potential}} (R.north);
\node[map bar, map var, map key] (B) at ($(L.south -| C.south)+(0,-6mm)$)
    {\MapV{PD + overlap factors + lollipop = variational CJT}\\
     integrable for any number of mixing scalars, with primitive $V_{\mathrm{var}}$~\eqref{eq:var-potential}; $O(\beta^2)$ accuracy};
\draw[map arrow, draw=CJTColorVar] (L.south) -- (L.south |- B.north);
\draw[map arrow, draw=CJTColorVar] (R.south) -- (R.south |- B.north);
\end{tikzpicture}
\caption{Logic of Section~\ref{sec:variational}. One stationarity condition fixes the overlap factors and removes the propagator remainder. Section~\ref{sec:variational-integrability} shows the resulting cancellation of the curls directly.}
\label{fig:map-var}
\end{figure}
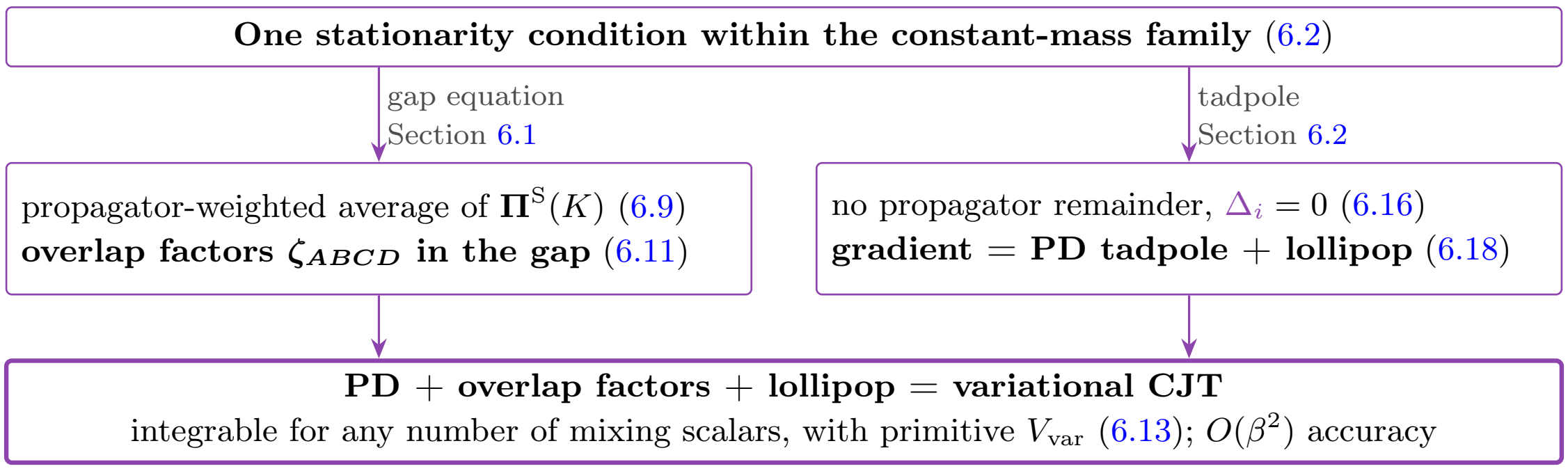

Variational CJT is thus equivalent to PD completed with both corrections. This establishes the integrability of the corrected PD tadpole for any number of mixing scalars, with the variational CJT potential as its primitive. Variational CJT consequently inherits the $O(\beta^2)$ accuracy established for corrected PD. Moreover, the effective potential can be evaluated directly at each background point without tadpole integration in field space. Figure~\ref{fig:map-var} shows how one stationarity condition fixes the overlap factors and removes the propagator remainder.

\subsection[Gap equation and momentum overlap]{Gap equation and momentum overlap}
\label{sec:variational-gap}

In variational CJT, the sunset contribution to the mass matrix is a momentum average of the sunset self-energy. We first derive this average, then the dressed-basis mass equation and the overlap factors $\zeta_{ABCD}$.

We retain the skeletons $\Phi_{\mathrm H}+\Phi_{\mathrm S}$ and restrict the CJT functional to the constant-mass propagator ansatz introduced in Eq.~\eqref{eq:interp-local-propagator},
\begin{equation}
    \CJTGapVar{\mathbf G_{\mathbf M^2}}(K)
    =\bigl(K^2\mathbf1+\CJTGapVar{\mathbf M^2}\bigr)^{-1}.
    \label{eq:var-propagator}
\end{equation}
We then vary the resulting functional with respect to the independent entries of the symmetric mass matrix $\CJTGapVar{\mathbf M^2}$, which serve as the variational parameters of the ansatz.
Purple denotes the variational prescription. At fixed background, varying the mass matrix in Eq.~\eqref{eq:var-propagator} gives $\delta\CJTGapVar{\mathbf G_{\mathbf M^2}}(K)=-\CJTGapVar{\mathbf G_{\mathbf M^2}}(K)\,\delta\CJTGapVar{\mathbf M^2}\,\CJTGapVar{\mathbf G_{\mathbf M^2}}(K)$. Inserting this identity into Eq.~\eqref{eq:cjt-functional-variation} and using cyclicity of the trace, we obtain

\begin{equation}
    \begin{aligned}
        \delta_{\CJTGapVar{\mathbf M^2}}V_{\mathrm{CJT}}
        &=\frac12\int_K\tr\!\left[
        \boldsymbol{\mathcal R}(K)\,\delta\CJTGapVar{\mathbf G_{\mathbf M^2}}(K)\right]\\
        &=-\frac12\tr\!\left[
        \left(\int_K\CJTGapVar{\mathbf G_{\mathbf M^2}}(K)
        \boldsymbol{\mathcal R}(K)
        \CJTGapVar{\mathbf G_{\mathbf M^2}}(K)\right)
        \delta\CJTGapVar{\mathbf M^2}\right].
    \end{aligned}
    \label{eq:var-mass-variation}
\end{equation}
Here $\boldsymbol{\mathcal R}(K)$ is the residual~\eqref{eq:cjt-residual} of the full momentum-dependent gap equation, evaluated at the propagator~\eqref{eq:var-propagator}. Since the symmetric mass variation is arbitrary, stationarity requires the matrix integral in parentheses to vanish, as in Eq.~\eqref{eq:interp-variational-projection-preview}. To see how this condition fixes the sunset term, we define a momentum-independent self-energy by
\begin{equation}
    \overline{\boldsymbol\Pi}^{\mathrm S}
    \equiv\CJTGapVar{\mathbf M^2}-\mathbf m^2
    -\boldsymbol\Pi^{\mathrm H}[\CJTGapVar{\mathbf G_{\mathbf M^2}}].
    \label{eq:var-averaged-self-energy}
\end{equation}
Once $\overline{\boldsymbol\Pi}^{\mathrm S}$ is expressed through the propagator, Eq.~\eqref{eq:var-averaged-self-energy} becomes the gap equation of variational CJT.
For the propagator~\eqref{eq:var-propagator}, the $K^2$ terms of $\mathbf D^{-1}$ and $\CJTGapVar{\mathbf G_{\mathbf M^2}^{-1}}$ cancel in the residual~\eqref{eq:cjt-residual}. Using Eq.~\eqref{eq:var-averaged-self-energy} to collect the remaining momentum-independent terms gives
\begin{equation}
    \begin{aligned}
        \boldsymbol{\mathcal R}
        (K;\boldsymbol\varphi,\CJTGapVar{\mathbf G_{\mathbf M^2}})
        &= \mathbf m^2(\boldsymbol\varphi)-\CJTGapVar{\mathbf M^2}
        + \boldsymbol\Pi^{\mathrm H}[\CJTGapVar{\mathbf G_{\mathbf M^2}}]
        + \boldsymbol\Pi^{\mathrm S}
          (K;\boldsymbol\varphi,\CJTGapVar{\mathbf G_{\mathbf M^2}}) \\
        &= \boldsymbol\Pi^{\mathrm S}
           (K;\boldsymbol\varphi,\CJTGapVar{\mathbf G_{\mathbf M^2}})
        - \overline{\boldsymbol\Pi}^{\mathrm S}.
    \end{aligned}
    \label{eq:var-residual}
\end{equation}

How should a momentum-independent self-energy represent the momentum-dependent sunset contribution when inserted into a tadpole? A single insertion enters the tadpole through a loop integral, so the constant should reproduce that integral with the propagators on either side held fixed. Indeed, substituting the residual~\eqref{eq:var-residual} into the stationarity condition~\eqref{eq:interp-variational-projection-preview} gives
\begin{equation}
    \boxed{
        \int_K\CJTGapVar{\mathbf G_{\mathbf M^2}}(K)
        \overline{\boldsymbol\Pi}^{\mathrm S}
        \CJTGapVar{\mathbf G_{\mathbf M^2}}(K)
        =
        \int_K\CJTGapVar{\mathbf G_{\mathbf M^2}}(K)
        \boldsymbol\Pi^{\mathrm S}(K)
        \CJTGapVar{\mathbf G_{\mathbf M^2}}(K).}
    \label{eq:var-average-identity}
\end{equation}
Eq.~\eqref{eq:var-average-identity} is the matching condition of the variational gap: it fixes the constant matrix $\overline{\boldsymbol\Pi}^{\mathrm S}$ that replaces $\boldsymbol\Pi^{\mathrm S}(K)$. The full CJT gap would require the two to agree at every $K$, which no constant matrix can satisfy, and the local CJT gap imposes agreement only at $K=0$. Instead, the variational CJT gap requires only that they give the same integral when inserted between two propagators, which is exactly how a self-energy enters a one-loop tadpole.

To identify the loop integral in the sunset tadpole, we evaluate both sides of Eq.~\eqref{eq:var-average-identity} in the variational dressed basis of Eq.~\eqref{eq:interp-local-spectrum}, in which the propagator is diagonal. For fixed $A,B$, the constant sunset insertion
on the left-hand side of Eq.~\eqref{eq:var-average-identity} can therefore
be taken outside the momentum integral,
\begin{equation}
    \int_K \CJTGapVar{G_A}(K)\,\overline\Pi^{\mathrm S}_{AB}\,
           \CJTGapVar{G_B}(K)
    = \overline\Pi^{\mathrm S}_{AB}
      \int_K \CJTGapVar{G_A}(K)\,\CJTGapVar{G_B}(K)
    = \overline\Pi^{\mathrm S}_{AB}\,\mathcal I^{(2)}_{AB}.
\end{equation}
On the right-hand side, the sunset bubble depends on the momentum $K$
carried by the two outer propagators. Substituting the sunset
self-energy~\eqref{eq:interp-sunset-bubble}, with the vertices rotated into
the same dressed basis, gives
\begin{equation}
    \begin{aligned}
        \overline\Pi^{\mathrm S}_{AB}\,\mathcal I^{(2)}_{AB}
        &= \int_K \CJTGapVar{G_A}(K)\,\Pi^{\mathrm S}_{AB}(K)\,
                  \CJTGapVar{G_B}(K) \\
        &= -\frac12\sum_{C,D} c_{ACD}c_{BCD}
           \int_K \CJTGapVar{G_A}(K)\,\CJTGapVar{G_B}(K)\,
                  \mathcal B_{CD}(K) \\
        &= -\frac12\sum_{C,D} c_{ACD}c_{BCD}\,
           \mathcal H^{(4)}_{ABCD}.
    \end{aligned}
    \label{eq:var-overlap-integral}
\end{equation}
Thus, for each pair $A,B$, a single constant insertion reproduces the
sunset contribution with the full momentum overlap
$\mathcal H^{(4)}_{ABCD}$~\eqref{eq:mot-overlap-contractions}.
Attaching the same tree-level cubic vertex $c_{i,AB}$ to both sides
and summing over $A,B$ gives the corresponding diagrammatic identity
\begin{equation}
    -\frac12\,\CJTVariationalAverageTadpole_{\,i}
    =\frac14\,\CJTSunsetTadpole{CJTColorVar}{dressed}_{\,i}.
    \label{eq:var-average-insertion}
\end{equation}
The circular insertion denotes $\overline{\boldsymbol\Pi}^{\mathrm S}$. Evaluating the bubble at zero momentum gives the factorized integral in Figure~\ref{fig:mot-overlap}(b), while the variational average reproduces the full loop integral in panel~(a). Eq.~\eqref{eq:var-average-insertion} compares a single insertion of $\overline{\boldsymbol\Pi}^{\mathrm S}$ with a single insertion of $\boldsymbol\Pi^{\mathrm S}(K)$, using the same variational propagators on both sides. In full CJT, the momentum-dependent sunset self-energy also dresses the internal lines, whereas the variational mass matrix contains only its propagator-weighted average $\overline{\boldsymbol\Pi}^{\mathrm S}$~\eqref{eq:var-averaged-self-energy}. The leading correction to any one of these lines is therefore a single insertion of $\boldsymbol\Pi^{\mathrm S}(K)-\overline{\boldsymbol\Pi}^{\mathrm S}$, in addition to the insertion already in the diagram, so full and variational CJT first differ for this diagram at second order in the sunset self-energy.

Dividing both sides of Eq.~\eqref{eq:var-overlap-integral} by $\mathcal I^{(2)}_{AB}$ gives the components of the self-energy~\eqref{eq:var-averaged-self-energy},
\begin{equation}
    \begin{aligned}
        \overline\Pi^{\mathrm S}_{AB}
        &=\frac{\int_K\CJTGapVar{G_A}(K)\,\Pi^{\mathrm S}_{AB}(K)\,\CJTGapVar{G_B}(K)}
              {\int_K\CJTGapVar{G_A}(K)\,\CJTGapVar{G_B}(K)}\\
        &=-\frac12\sum_{C,D}c_{ACD}c_{BCD}
        \frac{\mathcal H^{(4)}_{ABCD}}{\mathcal I^{(2)}_{AB}}.
    \end{aligned}
    \label{eq:var-averaged-components}
\end{equation}
The first line of Eq.~\eqref{eq:var-averaged-components} shows that the variational prescription replaces the momentum-dependent sunset self-energy by a propagator-weighted average over the loop momentum $K$. The factor $G_A(K)G_B(K)$ is fixed by the variational condition and corresponds precisely to the product of the two propagators adjacent to the self-energy insertion in the sunset tadpole.

Comparing Eq.~\eqref{eq:var-averaged-components} with the sunset contribution to the local gap equation~\eqref{eq:interp-local-dressed-gap}, we see that for a given dressed spectrum and mixing matrix the two expressions differ only in their loop integrals. The zero-momentum bubble $\mathcal I^{(2)}_{CD}$ in local CJT is replaced by $\mathcal H^{(4)}_{ABCD}/\mathcal I^{(2)}_{AB}$ in variational CJT. The ratio of the variational to the local loop factor in each channel is
\begin{equation}
    \frac{\mathcal H^{(4)}_{ABCD}}
         {\mathcal I^{(2)}_{AB}\,\mathcal I^{(2)}_{CD}}
    =\zeta_{ABCD},
    \label{eq:var-loop-factor-ratio}
\end{equation}
which is precisely the overlap factor~\eqref{eq:mot-zeta}. The variational gap thus automatically incorporates the momentum-overlap correction required by ordinary PD. Substituting the averaged sunset self-energy~\eqref{eq:var-averaged-components} and the Hartree self-energy~\eqref{eq:cjt-hartree-self-energy} into Eq.~\eqref{eq:var-averaged-self-energy} gives the gap equation of variational CJT,
\begin{equation}
    \boxed{
        \CJTGapVar{M_A^2}\delta_{AB}
        =m^2_{AB}+\frac12\sum_C\lambda_{ABCC}\mathcal I^{(1)}_C
        -\frac12\sum_{C,D}c_{ACD}c_{BCD}
        \zeta_{ABCD}\mathcal I^{(2)}_{CD}.
    }
    \label{eq:var-dressed-gap}
\end{equation}
The unequal external mass channel of the overlap factor enters only the off-diagonal entries of Eq.~\eqref{eq:var-dressed-gap}, which determine the dressed mixing. These overlap factors account for scalar mixing, which was not considered in the two-scalar example of Ref.~\cite{Berthiaume2026Hybrid}.
The overlap correction obtained by matching diagrams in Section~\ref{sec:mot-overlap} follows automatically from stationarity of the functional that also determines the potential and tadpole, and Section~\ref{sec:variational-potential} shows that the same condition makes the tadpole integrable.

\subsection{Equivalence of variational CJT and corrected PD}
\label{sec:variational-potential}

We now evaluate the CJT functional at the variational solution of the gap equation with the momentum-averaged sunset self-energy and show that the loop correction to its gradient is the dressed one-loop tadpole plus the lollipop, with no propagator remainder. The potential has the diagrammatic form of local CJT, with the factorized sunset vacuum graph multiplied by $\zeta_{AABC}$. As we show below, the variational CJT tadpole coincides exactly with that of PD completed with the overlap factors $\zeta$ and the lollipop. The corrected PD tadpole is therefore integrable for any number of mixing scalars, with $V_{\mathrm{var}}$ as its primitive. Once the variational gap is solved at a given background point, this potential can be evaluated directly, without integrating the tadpole along a path in field space.

Evaluating the CJT functional~\eqref{eq:cjt-functional} at the propagator~\eqref{eq:var-propagator} that solves Eq.~\eqref{eq:var-dressed-gap} gives
\begin{equation}
    \begin{aligned}
        V_{\mathrm{var}}(\boldsymbol\varphi)
        &\equiv V_{\mathrm{CJT}}
        [\boldsymbol\varphi,\CJTGapVar{\mathbf G_{\mathbf M^2}}(\boldsymbol\varphi)]\\
        &=V_0+\frac12\int_K\tr\ln(K^2\mathbf1+\CJTGapVar{\mathbf M^2})\\
        &\quad+\frac12\tr\!\left[
        (\mathbf m^2-\CJTGapVar{\mathbf M^2})
        \boldsymbol{\mathcal I}[\CJTGapVar{\mathbf G_{\mathbf M^2}}]\right]\\
        &\quad+\Phi_{\mathrm H}[\CJTGapVar{\mathbf G_{\mathbf M^2}}]
        +\Phi_{\mathrm S}[\boldsymbol\varphi,\CJTGapVar{\mathbf G_{\mathbf M^2}}].
    \end{aligned}
    \label{eq:var-evaluated-potential}
\end{equation}
Here $\boldsymbol{\mathcal I}[\CJTGapVar{\mathbf G_{\mathbf M^2}}]=\int_K\CJTGapVar{\mathbf G_{\mathbf M^2}}(K)$ is the loop integral matrix introduced in Section~\ref{sec:pd-curl}.
Using the variational gap equation~\eqref{eq:var-averaged-self-energy}
to eliminate $\mathbf m^2-\mathbf M^2$ from the trace
in Eq.~\eqref{eq:var-evaluated-potential} and substituting
$\Phi_{\mathrm H}$ and $\Phi_{\mathrm S}$
from Eqs.~\eqref{eq:cjt-hartree-skeleton} and~\eqref{eq:cjt-sunset-skeleton},
we obtain
\begin{equation}
    \boxed{
        \begin{aligned}
            V_{\mathrm{var}}
            &=V_0+\frac12\sum_A\mathcal J(\CJTGapVar{M_A^2})\\
            &\quad-\frac18\sum_{A,B}\lambda_{AABB}
            \mathcal I^{(1)}(\CJTGapVar{M_A^2})
            \mathcal I^{(1)}(\CJTGapVar{M_B^2})\\
            &\quad-\frac1{12}\sum_{A,B,C}c_{ABC}^2
            \mathcal H^{(3)}(\CJTGapVar{M_A^2},\CJTGapVar{M_B^2},\CJTGapVar{M_C^2})\\
            &\quad+\frac14\sum_{A,B,C}c_{ABC}^2\zeta_{AABC}
            \mathcal I^{(1)}(\CJTGapVar{M_A^2})
            \mathcal I^{(2)}(\CJTGapVar{M_B^2},\CJTGapVar{M_C^2}).
        \end{aligned}
    }
    \label{eq:var-potential}
\end{equation}
Compared with the local CJT potential~\eqref{eq:interp-local-potential}, the last term carries $\zeta_{AABC}$, while the vacuum sunset keeps its skeleton weight $-1/12$. The corresponding schematic diagrams are
\begin{equation}
    \CJTVariationalPotentialDiagrams
    \label{eq:var-potential-diagrams}
\end{equation}
Here $\zeta$ denotes the overlap factors $\zeta_{AABC}$, and the mark $(0)$ labels the zero-momentum bubble, as in Eq.~\eqref{eq:interp-local-potential}. The last graph arises from the linear trace term of the CJT functional and subtracts the contribution linear in the averaged sunset self-energy already generated by the dressed one-loop determinant. Unlike in full CJT, this graph cannot be combined with the vacuum sunset into a single diagram. This is because the variational average~\eqref{eq:var-averaged-components} is determined by preserving the integral in which the self-energy is inserted between two propagators, whereas the vacuum graph is obtained by closing the self-energy with a single propagator.

Following the derivation of the local CJT tadpole in Section~\ref{sec:pd-cjt}, we apply the chain rule~\eqref{eq:cjt-chain-rule} to the variational potential:
\begin{equation}
    \partial_iV_{\mathrm{var}}
    =\left.\partial_iV_{\mathrm{CJT}}
    [\boldsymbol\varphi,\CJTGapVar{\mathbf G_{\mathbf M^2}}]\right|_{\CJTGapVar{\mathbf G_{\mathbf M^2}}}
    +\CJTGapVar{\Delta_i}.
    \label{eq:var-envelope-tadpole}
\end{equation}
The propagator remainder $\CJTGapVar{\Delta_i}$ is evaluated as in Eq.~\eqref{eq:interp-local-tadpole-remainder}. Using the propagator derivative~\eqref{eq:interp-local-propagator-response}, we obtain
\begin{equation}
    \begin{aligned}
        \CJTGapVar{\Delta_i}
        &=\frac12\int_K\tr\!\left[
        \boldsymbol{\mathcal R}(K)\,
        \partial_i\CJTGapVar{\mathbf G_{\mathbf M^2}}(K)
        \right]\\
        &=-\frac12\tr\!\left[
        \left(\int_K
        \CJTGapVar{\mathbf G_{\mathbf M^2}}(K)
        \boldsymbol{\mathcal R}(K)
        \CJTGapVar{\mathbf G_{\mathbf M^2}}(K)
        \right)
        \partial_i\CJTGapVar{\mathbf M^2}
        \right]
        =0,
    \end{aligned}
    \label{eq:var-remainder-projection}
\end{equation}
where the last equality follows from the variational stationarity condition~\eqref{eq:interp-variational-projection-preview}. The same condition that fixes the overlap factors in the gap also removes the propagator remainder. Thus, although the variational propagator is only stationary within the constant-mass family, the tadpole takes the same form as Eq.~\eqref{eq:cjt-sunset-tadpole}. Using the dressed-basis expressions for the one-loop tadpole~\eqref{eq:interp-dressed-tadpole-components} and the lollipop~\eqref{eq:interp-local-lollipop}, evaluated with the variational spectrum and mixing matrix, we obtain
\begin{equation}
    \partial_iV_{\mathrm{var}}
    =\partial_iV_0+\frac12\sum_Ac_{i,AA}\mathcal I^{(1)}_A
    -\frac16\sum_{A,B,C}\lambda_{i,ABC}c_{ABC}\mathcal H^{(3)}_{ABC}.
    \label{eq:var-tadpole}
\end{equation}
Diagrammatically, this reads
\begin{equation}
    \partial_iV_{\mathrm{var}}
    =\partial_iV_0+\frac12\,\CJTTadpole{CJTColorVar}{dressed}_{\,i}
    -\frac16\,\CJTLollipop{CJTColorVar}{dressed}_{\,i}.
    \label{eq:var-tadpole-diagrams}
\end{equation}
Integrating Eq.~\eqref{eq:var-tadpole-diagrams} and using
Eq.~\eqref{eq:var-potential-diagrams}, we obtain the corrected PD
potential, up to a field-independent constant,
\begin{equation}
    \boxed{\begin{aligned}
        V_{\mathrm{corrected~PD}}(\boldsymbol\varphi)
        &\equiv V_0+\int_\gamma\dd\varphi_i
        \left(
            \frac12\,\CJTTadpole{CJTColorVar}{dressed}_{\,i}
            -\frac16\,\CJTLollipop{CJTColorVar}{dressed}_{\,i}
        \right)\\[2pt]
        &=V_0+\frac12\,\CJTDeterminant{CJTColorVar}{dressed}
        -\frac18\,\CJTDoubleBubble{CJTColorVar}{dressed}
        -\frac1{12}\,\CJTSunsetVacuum{CJTColorVar}{dressed}
        +\frac14\,\zeta\,\CJTLocalTraceClosure{CJTColorVar}\\[2pt]
        &=V_{\mathrm{var}}(\boldsymbol\varphi).
    \end{aligned}}
    \label{eq:var-primitive}
\end{equation}
Eq.~\eqref{eq:var-primitive}, together with the variational gap
equation~\eqref{eq:var-dressed-gap}, establishes the equivalence
between variational CJT and corrected PD, with both the momentum-overlap
correction and the lollipop included. Both corrections required by ordinary PD arise naturally from the same CJT functional: stationarity with respect to the mass matrix determines the exact overlap factors $\zeta_{ABCD}$ in the gap equation, which enter every propagator on both sides of Eq.~\eqref{eq:var-primitive}, while the fixed-propagator background derivative of the sunset skeleton generates the lollipop in the tadpole.

This equivalence has several important consequences. Since the corrected PD tadpole is exactly the gradient of $V_{\mathrm{var}}$, it is integrable for any number of mixing scalars, with the variational CJT potential as its primitive. This resolves the path dependence of Section~\ref{sec:mot-pd} and answers the question posed in Section~\ref{sec:mot-overlap}: the overlap factors and the lollipop preserve integrability because both follow from the same functional. For the local gap, PD omits the propagator remainder $\CJTGapPD{\Delta_i}$ in Eq.~\eqref{eq:interp-local-tadpole-diagrams}. For the variational gap, $\CJTGapVar{\Delta_i}=0$ even though the sunset self-energy stays in the gap equation. HPD and variational CJT are thus both path independent, and differ only in whether the sunset self-energy enters the gap equation. Moreover, variational CJT inherits the $O(\beta^2)$ accuracy established for PD with both corrections in the high-temperature expansion~\cite{Boyd:1993,Berthiaume2026Hybrid}. The functional formulation also substantially simplifies the computation: once the variational gap equation is solved at a given background point, the effective potential can be evaluated directly from Eq.~\eqref{eq:var-potential}, without integrating the tadpole along a path in field space.

\subsection{Momentum averaging and tadpole integrability}
\label{sec:variational-integrability}

The role of the averaged sunset self-energy in the integrability of
Eq.~\eqref{eq:var-tadpole-diagrams} can also be seen directly from the
lollipop one-form $\ell$. For any given constant-mass propagator $\mathbf G_{\mathbf M^2}$,
the matching condition~\eqref{eq:var-average-identity} defines
$\overline{\boldsymbol\Pi}^{\mathrm S}$ by evaluating both sides with
that propagator. Contracting this identity with $\dd\mathbf M^2$ under
the trace and using
$\dd\mathbf G_{\mathbf M^2}(K)
=-\mathbf G_{\mathbf M^2}(K)\,\dd\mathbf M^2\,\mathbf G_{\mathbf M^2}(K)$
gives
\begin{equation}
    \int_K\tr\!\left[\boldsymbol\Pi^{\mathrm S}(K)\,\dd\mathbf G_{\mathbf M^2}(K)\right]
    =\tr\!\left[\overline{\boldsymbol\Pi}^{\mathrm S}\,
    \dd\boldsymbol{\mathcal I}[\mathbf G_{\mathbf M^2}]\right].
    \label{eq:var-average-propagator-differential}
\end{equation}
Taking one further exterior derivative and using
Eq.~\eqref{eq:interp-general-curl}, we obtain
\begin{equation}
    \begin{aligned}
        \dd\ell[\mathbf G_{\mathbf M^2}]
        &=\frac12\int_K\tr\!\left[\dd\mathbf G_{\mathbf M^2}(K)
        \wedge\dd\boldsymbol\Pi^{\mathrm S}(K)\right]\\
        &=\frac12\tr\!\left[\dd\boldsymbol{\mathcal I}[\mathbf G_{\mathbf M^2}]
        \wedge\dd\overline{\boldsymbol\Pi}^{\mathrm S}\right].
    \end{aligned}
\end{equation}
The exterior derivative of the lollipop one-form is thus determined
by the momentum-averaged sunset self-energy.

Adding the dressed one-loop curl $\dd\tau$ from
Eq.~\eqref{eq:interp-general-curl} and using
$\tr\!\left[\dd\boldsymbol{\mathcal I}[\mathbf G_{\mathbf M^2}]\wedge\dd\boldsymbol\Pi^{\mathrm H}\right]=0$
by the quartic exchange symmetry of Eq.~\eqref{eq:interp-hartree-closure},
we find
\begin{equation}
    \boxed{
    \begin{aligned}
        \dd\bigl(\tau[\mathbf G_{\mathbf M^2}]
                +\ell[\mathbf G_{\mathbf M^2}]\bigr)
        &=\frac12\tr\!\left[\dd\boldsymbol{\mathcal I}[\mathbf G_{\mathbf M^2}]
        \wedge\dd\bigl(
            \overline{\boldsymbol\Pi}^{\mathrm S}+\boldsymbol\Pi^{\mathrm H}-\boldsymbol\Pi
        \bigr)\right]\\
        &=-\dd\Delta.
    \end{aligned}}
    \label{eq:var-averaged-tadpole-curl}
\end{equation}
The last equality follows from the propagator remainder
in Eq.~\eqref{eq:interp-remainder-one-form}. For a general local gap
$\mathbf M^2=\mathbf m^2+\boldsymbol\Pi$, the residual reads
$\boldsymbol{\mathcal R}(K)=\boldsymbol\Pi^{\mathrm H}+\boldsymbol\Pi^{\mathrm S}(K)-\boldsymbol\Pi$,
so Eq.~\eqref{eq:var-average-propagator-differential} gives
\begin{equation}
    \begin{aligned}
        \Delta
        &=\frac12\int_K\tr\!\left[\boldsymbol{\mathcal R}(K)\,\dd\mathbf G_{\mathbf M^2}(K)\right]\\
        &=\frac12\tr\!\left[
            \bigl(\overline{\boldsymbol\Pi}^{\mathrm S}+\boldsymbol\Pi^{\mathrm H}-\boldsymbol\Pi\bigr)
            \,\dd\boldsymbol{\mathcal I}[\mathbf G_{\mathbf M^2}]\right].
    \end{aligned}
\end{equation}
Its exterior derivative contains the two differentials in the reverse order.

For the PD gap, the bracket reduces to
$\overline{\boldsymbol\Pi}^{\mathrm S}-\boldsymbol\Pi^{\mathrm S}(0)$, with both terms
evaluated at $\CJTGapPD{\mathbf G_{\mathbf M^2}}$. This difference gives
the momentum-overlap contribution $\CJTGapPD{\Delta}$,
and hence the remaining curl $-\dd\CJTGapPD{\Delta}$ in
Eq.~\eqref{eq:interp-lollipop-curl-remainder}. For the variational gap,
$\boldsymbol\Pi=\boldsymbol\Pi^{\mathrm H}+\overline{\boldsymbol\Pi}^{\mathrm S}$ at every
background point, so the bracket vanishes and $\CJTGapVar{\Delta}=0$. Thus the same average that preserves the
loop integral in the sunset tadpole in Eq.~\eqref{eq:var-average-identity} also
ensures that the sunset contribution to $\dd\tau$ cancels $\dd\ell$
exactly.

\section[Summary and working expressions]{Summary and working expressions}
\label{sec:summary}

The main results of this work are the relations between the PD-based prescriptions and three approximations to the two-loop CJT functional. Ordinary PD shares the gap equation of local CJT, while corrected PD and HPD are equivalent to variational and hybrid CJT, respectively. These relations identify the origin of path dependence in ordinary PD and provide directly evaluable potentials for both corrected PD and HPD. Below we summarize these results and collect the working expressions for the gap equations, potentials and tadpoles in multi-field scalar theories with mixing.

The three CJT approximations evaluate the same two-loop functional and differ in their treatment of the sunset self-energy in the gap equation: local CJT takes its zero-momentum value, variational CJT its propagator-weighted average, and hybrid CJT omits it. Hybrid CJT thus shares the gap equation of the Hartree approximation but retains the vacuum sunset in the potential. Full CJT, which retains the momentum dependence of the sunset self-energy, serves as the reference. Table~\ref{tab:summary-gaps} summarizes these gap equations in the common form $\mathbf G^{-1}(K)=\mathbf D^{-1}(K;\boldsymbol\varphi)+\boldsymbol\Pi(K)$. All tadpole integrals below are understood up to field-independent constants.

\begin{table}[htbp]
    \centering
    \small
    \setlength{\tabcolsep}{3pt}
    \begin{tabular}{@{}>{\raggedright\arraybackslash}p{.22\linewidth}
            >{\raggedright\arraybackslash}p{.31\linewidth}
            >{\centering\arraybackslash}p{.32\linewidth}
            >{\centering\arraybackslash}p{.105\linewidth}@{}}
        \toprule
        Construction & Gap self-energy & Schematic diagrams & Eq.\\
        \midrule
        PD / Local CJT & $\boldsymbol\Pi^{\mathrm H}+\boldsymbol\Pi^{\mathrm S}(0)$ &
        $\frac12\,\CJTSelfTadpole{CJTColorPD}{dressed}
        -\frac12\,\CJTBubbleZero{CJTColorPD}{dressed}$ &
        \eqref{eq:interp-local-gap}\\[5pt]
        Variational CJT\newline / corrected PD & $\boldsymbol\Pi^{\mathrm H}+\overline{\boldsymbol\Pi}^{\mathrm S}$ &
        $\frac12\,\CJTSelfTadpole{CJTColorVar}{dressed}
        -\frac12\,\zeta\,\CJTBubbleZero{CJTColorVar}{dressed}$ &
        \eqref{eq:var-dressed-gap}\\[5pt]
        Hartree\newline / Hybrid CJT / HPD & $\boldsymbol\Pi^{\mathrm H}$ &
        $\frac12\,\CJTSelfTadpole{CJTColorHartree}{dressed}$ &
        \eqref{eq:cjt-hartree-gap}\\[5pt]
        Full CJT & $\boldsymbol\Pi^{\mathrm H}+\boldsymbol\Pi^{\mathrm S}(K)$ &
        $\frac12\,\CJTSelfTadpole{CJTColorFullSunset}{dressed}
        -\frac12\,\CJTBubble{CJTColorFullSunset}{dressed}^{(K)}$ &
        \eqref{eq:cjt-sunset-gap}\\
        \bottomrule
    \end{tabular}
    \caption{Gap self-energies for the resummation schemes. The diagrams are schematic and suppress field indices and channel sums. Hartree retains only the double-bubble skeleton. The four two-loop CJT schemes also retain the sunset in the potential. Dressed lines use the gap solution in each row, with the same colours as in Table~\ref{tab:summary-potentials-tadpoles}. The labels $(0)$ and $(K)$ give the external momentum of the bubble. In the variational row, $\zeta$ denotes the overlap factor $\zeta_{ABCD}$ for each channel, as in Eq.~\eqref{eq:summary-overlap}.}
    \label{tab:summary-gaps}
\end{table}

\paragraph*{Local CJT and PD.}
Evaluating the sunset self-energy at zero external momentum in the gap equation defines the local CJT prescription. In PD, replacing the tree masses and mixing matrix by their dressed values in the one-loop Hessian gives exactly the same self-energy $\boldsymbol\Pi^{\mathrm H}+\boldsymbol\Pi^{\mathrm S}(0)$, mixing included, as Eq.~\eqref{eq:interp-pd-gap-equivalence} shows. The two prescriptions therefore share the propagator and differ in how they build the tadpole. PD uses this propagator to dress the line of its one-loop tadpole and leaves the background vertex at tree level, whereas the tadpole of local CJT is the gradient of its potential:
\begin{equation}
    \partial_iV_{\mathrm{local}}
    =\underbrace{\partial_iV_0+\frac12\,\CJTTadpole{CJTColorPD}{dressed}_i}_{T_i^{\mathrm{PD}}}
    -\frac16\,\CJTLollipop{CJTColorPD}{dressed}_i
    +\underbrace{\frac14\,\CJTDressedVertexSunsetTadpole{CJTColorPD}{dressed}^{(K)}_i
        -\frac14\,\CJTDressedVertexSunsetTadpole{CJTColorPD}{dressed}^{(0)}_i}_{\CJTGapPD{\Delta_i}}.
    \label{eq:summary-local-gradient}
\end{equation}
Beyond $T_i^{\mathrm{PD}}$, differentiating the cubic vertices of the vacuum sunset gives the lollipop, while differentiating the propagator gives the remainder $\CJTGapPD{\Delta_i}$. This remainder is the difference between the coupled and zero-momentum sunset tadpoles evaluated with the same dressed vertex $\partial_i\CJTGapPD{\mathbf M^2}$~\eqref{eq:interp-local-tadpole-remainder}. Local CJT therefore gives a directly evaluated potential using the PD gap, and its gradient supplies the two terms that the PD tadpole omits.

Taking the exterior derivative in background-field space gives the curl of the PD tadpole and shows how it changes when the lollipop is added at fixed gap. For the one-loop and lollipop one-forms $\tau$ and $\ell$ of Eq.~\eqref{eq:interp-dressed-one-form}, we obtain
\begin{equation}
    \begin{aligned}
        \dd\tau[\CJTGapPD{\mathbf G_{\mathbf M^2}}]
        &=-\frac12\tr\!\left[\dd\boldsymbol{\mathcal I}[\CJTGapPD{\mathbf G_{\mathbf M^2}}]
          \wedge\dd\boldsymbol\Pi^{\mathrm S}(0)\right],\\
        \dd\bigl(\tau[\CJTGapPD{\mathbf G_{\mathbf M^2}}]
            +\ell[\CJTGapPD{\mathbf G_{\mathbf M^2}}]\bigr)
        &=-\dd\CJTGapPD{\Delta},
        \qquad \CJTGapPD{\Delta}=\CJTGapPD{\Delta_i}\,\dd\varphi_i .
    \end{aligned}
    \label{eq:summary-pd-curl}
\end{equation}
The Hartree contribution drops out by the quartic exchange symmetry $\lambda_{ijkl}=\lambda_{klij}$~\eqref{eq:interp-hartree-closure}, leaving the zero-momentum sunset self-energy as the entire source of the PD curl. The second line shows that the same propagator remainder that restores momentum overlap in the local CJT gradient controls the path dependence that remains after the lollipop is added. At the potential level, Eq.~\eqref{eq:interp-pd-local-integral} gives
\begin{equation}
    \begin{aligned}
        V_{\mathrm{PD}}(\boldsymbol\varphi;\gamma)-V_0(\boldsymbol\varphi)
        &=\int_\gamma\dd\varphi_i\,\frac12\,
            \CJTTadpole{CJTColorPD}{dressed}_i\\
        &=V_{\mathrm{local}}(\boldsymbol\varphi)-V_0(\boldsymbol\varphi)
          -\Phi_{\mathrm S}[\boldsymbol\varphi,\CJTGapPD{\mathbf G_{\mathbf M^2}}]
          +\frac14\int_\gamma\dd\varphi_i\,
            \CJTDressedVertexSunsetTadpole{CJTColorPD}{dressed}^{(0)}_i\\
        &=\frac12\,\CJTDeterminant{CJTColorPD}{dressed}
          -\frac18\,\CJTDoubleBubble{CJTColorPD}{dressed}
          +\frac14\,\CJTLocalTraceClosure{CJTColorPD}
          +\frac14\int_\gamma\dd\varphi_i\,
            \CJTDressedVertexSunsetTadpole{CJTColorPD}{dressed}^{(0)}_i .
    \end{aligned}
    \label{eq:summary-pd-integral}
\end{equation}
PD replaces the vacuum sunset of local CJT by the remaining line integral, which carries all the path dependence. The first three vacuum graphs in the last line are $V_{\mathrm H}[\boldsymbol\varphi,\CJTGapPD{\mathbf G_{\mathbf M^2}}]-V_0$, the Hartree functional evaluated at the PD propagator~\eqref{eq:interp-pd-hartree-integral}.

\paragraph*{Variational CJT and corrected PD.}
Varying the functional over propagators with a momentum-independent mass matrix resolves both the momentum-overlap error and the path dependence. The resulting gap equation replaces the zero-momentum sunset self-energy by a propagator-weighted momentum average. The average is weighted by the two propagators adjacent to the self-energy insertion, so it preserves the coupled loop integral in the sunset tadpole~\eqref{eq:var-average-identity} and automatically determines the overlap factors in every mixing channel:
\begin{equation}
    \begin{aligned}
        \overline\Pi^{\mathrm S}_{AB}
        &=
        \frac{\int_K
        \CJTGapVar{G_A}(K)\,\Pi^{\mathrm S}_{AB}(K)\,
        \CJTGapVar{G_B}(K)}
        {\mathcal I^{(2)}_{AB}}\\
        &=-\frac12\sum_{C,D}c_{ACD}c_{BCD}\,
        \zeta_{ABCD}\mathcal I^{(2)}_{CD},
        \qquad
        \zeta_{ABCD}
        =\frac{\mathcal H^{(4)}_{ABCD}}
        {\mathcal I^{(2)}_{AB}\mathcal I^{(2)}_{CD}}.
    \end{aligned}
    \label{eq:summary-overlap}
\end{equation}
All loop functions and rotated vertices use the variational spectrum and mixing matrix. The $\zeta_{ABCD}$ are the exact overlap factors at arbitrary temperature; their high-temperature limit is given in Eq.~\eqref{eq:var-high-temperature-zeta}, with $\zeta_{AAAA}\simeq2/3$ for four equal masses.

The same stationarity condition that fixes these factors removes the propagator remainder, $\CJTGapVar{\Delta_i}=0$~\eqref{eq:var-remainder-projection}, while differentiating the vacuum sunset at fixed propagator gives the lollipop. The variational CJT tadpole is therefore exactly the PD tadpole evaluated with the corrected gap, plus the lollipop. Its integral gives the corrected PD potential and, by Eq.~\eqref{eq:var-primitive}, equals the variational CJT potential:
\begin{equation}
    \begin{aligned}
        V_{\mathrm{corrected\,PD}}(\boldsymbol\varphi)
        &\equiv V_0+\int_\gamma\dd\varphi_i\left(
            \frac12\,\CJTTadpole{CJTColorVar}{dressed}_i
            -\frac16\,\CJTLollipop{CJTColorVar}{dressed}_i
        \right)\\
        &=V_{\mathrm{var}}(\boldsymbol\varphi)\\
        &=V_0+\frac12\,\CJTDeterminant{CJTColorVar}{dressed}
          -\frac18\,\CJTDoubleBubble{CJTColorVar}{dressed}
          -\frac1{12}\,\CJTSunsetVacuum{CJTColorVar}{dressed}
          +\frac14\,\zeta\,\CJTLocalTraceClosure{CJTColorVar}.
    \end{aligned}
    \label{eq:summary-var-integral}
\end{equation}
Here $\zeta$ in the last vacuum graph denotes $\zeta_{AABC}$ inside the channel sum of Eq.~\eqref{eq:var-potential}. PD completed with the exact overlap factors and the lollipop is thus exactly variational CJT, integrable for any number of mixing scalars, with $V_{\mathrm{var}}$ as its primitive. The equivalence of the two potentials implies that variational CJT inherits the $O(\beta^2)$ accuracy that corrected PD attains in the high-temperature expansion~\cite{Boyd:1993,Berthiaume2026Hybrid}.

\paragraph*{Hybrid CJT and HPD.}
HPD was introduced as a tadpole integral with the vacuum sunset added separately~\cite{Berthiaume2026Hybrid}. The Hartree-dressed one-loop tadpole is an exact differential by Eq.~\eqref{eq:interp-hartree-differential}, including scalar mixing. Its integral is the Hartree loop contribution,
\begin{equation}
    \begin{aligned}
        \int_\gamma\dd\varphi_i\,
            \frac12\,\CJTTadpole{CJTColorHartree}{dressed}_i
        &=V_{\mathrm H}(\boldsymbol\varphi)-V_0(\boldsymbol\varphi)\\
        &=\frac12\,\CJTDeterminant{CJTColorHartree}{dressed}
          -\frac18\,\CJTDoubleBubble{CJTColorHartree}{dressed}.
    \end{aligned}
    \label{eq:summary-hartree-integral}
\end{equation}
Adding the full vacuum sunset evaluated at the same Hartree propagator then gives the path-independent HPD potential at each background point:
\begin{equation}
    \begin{aligned}
        V_{\mathrm{HPD}}(\boldsymbol\varphi)
        &=V_{\mathrm H}(\boldsymbol\varphi)
          +\Phi_{\mathrm S}[\boldsymbol\varphi,\CJTGapHartree{\mathbf G_{\mathbf M^2}}]
          =V_{\mathrm{hyb}}(\boldsymbol\varphi)\\
        &=V_{\mathrm{CJT}}[\boldsymbol\varphi,\CJTGapHartree{\mathbf G_{\mathbf M^2}}]\\
        &=V_0+\frac12\,\CJTDeterminant{CJTColorHartree}{dressed}
          -\frac18\,\CJTDoubleBubble{CJTColorHartree}{dressed}
          -\frac1{12}\,\CJTSunsetVacuum{CJTColorHartree}{dressed}.
    \end{aligned}
    \label{eq:summary-hpd}
\end{equation}
This is the extension of HPD to any number of mixing scalars established in Section~\ref{sec:hpd-cjt}: once the matrix Hartree gap is solved, the potential follows from adding one vacuum sunset. The bubble in this graph carries the loop momentum, so HPD retains the overlap directly. The gradient of $V_{\mathrm{HPD}}$~\eqref{eq:interp-hpd-tadpole} contains the Hartree tadpole, the lollipop and the sunset tadpole with dressed vertex $\partial_i\CJTGapHartree{\mathbf M^2}$. The sunset tadpole comes from differentiating the propagator lines of the vacuum sunset and is the HPD propagator remainder $\CJTGapHartree{\Delta_i}$~\eqref{eq:interp-hpd-propagator-term}; the sunset self-energy is omitted from the gap but retained through this derivative.

The three integral relations above explain how the tadpole-based prescriptions in Figure~\ref{fig:resummation-landscape} give their potentials. Only ordinary multi-field PD retains a generally path-dependent integral. Corrected PD integrates to $V_{\mathrm{var}}$, while HPD integrates the Hartree tadpole and adds the vacuum sunset. Table~\ref{tab:summary-potentials-tadpoles} collects the potentials and tadpoles, listing the loop contributions $V-V_0$ and $T_i-\partial_iV_0$ with references to their analytic expressions. Each row uses its own gap solution.

\begin{table}[h]
    \centering
    \small
    \setlength{\tabcolsep}{2.6pt}
    \renewcommand{\arraystretch}{1.12}

    \begin{tabular}{@{}>{\raggedright\arraybackslash}p{.17\linewidth}
            >{\centering\arraybackslash}p{.40\linewidth}
            >{\centering\arraybackslash}p{.39\linewidth}@{}}
        \toprule
        Method & Effective potential $V-V_0$ & Tadpole $T_i-\partial_iV_0$\\
        \midrule
        Hartree &
        $\frac12\,\CJTDeterminant{CJTColorHartree}{dressed}
        -\frac18\,\CJTDoubleBubble{CJTColorHartree}{dressed}$\par\smallskip
        \eqref{eq:cjt-hartree-potential} &
        $\frac12\,\CJTTadpole{CJTColorHartree}{dressed}_i$\par\smallskip
        \eqref{eq:cjt-hartree-tadpole}\\
        \midrule
        PD &
        \makebox[\linewidth]{$\frac12\,\CJTDeterminant{CJTColorPD}{dressed}
        -\frac18\,\CJTDoubleBubble{CJTColorPD}{dressed}
        +\frac14\,\CJTLocalTraceClosure{CJTColorPD}
        +\frac14\int_\gamma \dd\varphi_i\,
            \CJTDressedVertexSunsetTadpole{CJTColorPD}{dressed}^{(0)}_i$}\par\smallskip
        \eqref{eq:interp-pd-local-integral} &
        $\frac12\,\CJTTadpole{CJTColorPD}{dressed}_i$\par\smallskip
        \eqref{eq:mot-pd-tadpole}\\
        \midrule
        Hybrid CJT\newline / HPD &
        $\frac12\,\CJTDeterminant{CJTColorHartree}{dressed}
        -\frac18\,\CJTDoubleBubble{CJTColorHartree}{dressed}
        -\frac1{12}\,\CJTSunsetVacuum{CJTColorHartree}{dressed}$\par\smallskip
        \eqref{eq:interp-hpd-components} &
        $\frac12\,\CJTTadpole{CJTColorHartree}{dressed}_i
        -\frac16\,\CJTLollipop{CJTColorHartree}{dressed}_i
        +\frac14\,\CJTDressedVertexSunsetTadpole{CJTColorHartree}{dressed}^{(K)}_i$\par\smallskip
        \eqref{eq:interp-hpd-tadpole}\\
        \midrule
        Local CJT &
        $\frac12\,\CJTDeterminant{CJTColorPD}{dressed}
        -\frac18\,\CJTDoubleBubble{CJTColorPD}{dressed}
        -\frac1{12}\,\CJTSunsetVacuum{CJTColorPD}{dressed}
        +\frac14\,\CJTLocalTraceClosure{CJTColorPD}$\par\smallskip
        \eqref{eq:interp-local-potential} &
        $\frac12\,\CJTTadpole{CJTColorPD}{dressed}_i
        -\frac16\,\CJTLollipop{CJTColorPD}{dressed}_i
        +\frac14\,\CJTDressedVertexSunsetTadpole{CJTColorPD}{dressed}^{(K)}_i
        -\frac14\,\CJTDressedVertexSunsetTadpole{CJTColorPD}{dressed}^{(0)}_i$\par\smallskip
        \eqref{eq:interp-local-tadpole-diagrams}\\
        \midrule
        Variational CJT\newline / corrected PD &
        $\frac12\,\CJTDeterminant{CJTColorVar}{dressed}
        -\frac18\,\CJTDoubleBubble{CJTColorVar}{dressed}
        -\frac1{12}\,\CJTSunsetVacuum{CJTColorVar}{dressed}
        +\frac14\,\zeta\,\CJTLocalTraceClosure{CJTColorVar}$\par\smallskip
        \eqref{eq:var-potential} &
        $\frac12\,\CJTTadpole{CJTColorVar}{dressed}_i
        -\frac16\,\CJTLollipop{CJTColorVar}{dressed}_i$\par\smallskip
        \eqref{eq:var-tadpole}\\
        \midrule
        Full CJT &
        $\frac12\,\CJTDeterminant{CJTColorFullSunset}{dressed}
        -\frac18\,\CJTDoubleBubble{CJTColorFullSunset}{dressed}
        +\frac16\,\CJTSunsetVacuum{CJTColorFullSunset}{dressed}$\par\smallskip
        \eqref{eq:cjt-sunset-potential} &
        $\frac12\,\CJTTadpole{CJTColorFullSunset}{dressed}_i
        -\frac16\,\CJTLollipop{CJTColorFullSunset}{dressed}_i$\par\smallskip
        \eqref{eq:cjt-sunset-tadpole}\\
        \bottomrule
    \end{tabular}

    \caption{Effective potentials and tadpoles with references to their analytic expressions. Hartree retains the double-bubble skeleton alone. The four two-loop CJT schemes also retain the sunset. Dressed propagators are orange for Hartree and hybrid CJT (HPD), blue for PD and local CJT, purple for variational CJT and corrected PD, and green for full CJT. Graphs include vertex tensors and index sums, with numerical coefficients written outside. The column headers subtract the tree potential $V_0$ and its derivative $\partial_iV_0$. Filled vertices denote $\partial_i\mathbf M^2$, and $(K)$ and $(0)$ specify the external momentum of the bubble. The last two graphs in the local CJT tadpole sum to the propagator remainder $\Delta_i$. The overlap factors $\zeta$ in the variational potential enter as $\zeta_{AABC}$ inside the sum over $A,B,C$, as in Eq.~\eqref{eq:var-potential}. The PD row shows its prescribed tadpole. Its potential depends on the path only through the integral marked $(0)$. The other rows give the corresponding potential gradients.}
    \label{tab:summary-potentials-tadpoles}
\end{table}

Full CJT provides the unrestricted stationary reference within the two-loop truncation, but its momentum-dependent gap equation is difficult to solve directly for mixing scalars. In an expansion of its potential about the Hartree solution, the vacuum sunset itself contributes at first order, while the sunset-induced propagator shift changes the potential only at second order because the Hartree functional is stationary at the expansion point. HPD thus differs from the full CJT potential only at second order in the sunset, whereas the hybrid that omits the vacuum sunset misses this first-order term (Section~\ref{sec:hpd-cjt}).

The companion paper provides the error budget of these prescriptions~\cite{CompanionII}. Each CJT approximation differs from the exact potential for two reasons, which the functional keeps apart: the complete two-loop CJT truncation omits the vacuum skeletons beyond two loops, and the approximation evaluates the retained functional at a propagator other than its stationary point, an error controlled by the residual $\boldsymbol{\mathcal R}$ of the momentum-dependent gap equation~\eqref{eq:cjt-residual}. That paper separates the error of the propagator from that of the omitted skeletons, organizes the resummed vacuum diagrams for high-temperature power counting, and estimates the propagator approximation errors perturbatively. It compares hybrid CJT (HPD), local CJT, variational CJT and full CJT through second order in the sunset expansion about the Hartree solution, and it compares the prescriptions through their phase-transition predictions. Variational CJT comes closest to the full CJT potential, followed by local CJT and then HPD. The three potentials usually differ little, and the shift in the critical temperature depends on how their corrections differ between phases. Ordinary PD deviates more markedly from the CJT predictions, particularly in the supercooled regime. We found a similar trend in Ref.~\cite{Zhao2026ThermalResummation}.

The CJT construction, which applies at any temperature, also simplifies the computation and extends systematically to higher order. Every CJT potential above is evaluated directly at the background point once its gap is solved there, so no tadpole has to be integrated through field space and no gap has to be solved along a path, unlike in tadpole-based methods. Extending a tadpole-based prescription to higher order requires choosing the additional terms in the gap equation and in the tadpole separately. In CJT we can instead proceed to the next order by including the three-loop 2PI vacuum skeletons shown in Figure~\ref{fig:cjt-two-three-loop-skeletons}. Varying the extended functional with respect to the propagator gives the new gap equation, and differentiating the stationary potential with respect to the background fields gives the corresponding tadpole.

The CJT framework turns thermal resummation into a variational problem. A finite set of 2PI vacuum skeletons fixes both the self-consistent dressing of the propagator, which resums infinitely many higher-loop graphs, and the correct symmetry factors of these graphs. In the two-loop CJT functional, the double bubble and the sunset are the only skeletons for the scalar theories considered (Section~\ref{sec:cjt}). The gap equation, the potential and the tadpole all follow from the same functional: its variation with respect to the matrix propagator gives the stationary gap equation, its value at the solution the potential, and its background gradient the tadpole. A single functional thus provides a systematic and internally consistent construction of thermal resummation, with two clearly identifiable sources of error: the truncation of the skeleton expansion and any further approximation to the propagator. Tadpole-based prescriptions, by contrast, specify the gap equation and the contributions to the potential separately. Their mutual consistency and diagrammatic counting must therefore be established case by case, making a systematic analysis of their errors considerably harder. PD constructs the potential by integrating a dressed one-loop tadpole, while HPD omits the sunset self-energy from the gap equation and adds the vacuum sunset to the resulting tadpole integral. By placing these prescriptions within the CJT framework, we can identify which contributions must accompany a given approximation to the gap equation to ensure consistency, and trace the errors of each prescription to its underlying approximations.
\clearpage

\section{Conclusions}
\label{sec:conclusions}

We have shown that the two-loop CJT functional with the double-bubble and sunset skeletons provides a consistent framework for thermal resummation in multi-field scalar theories with mixing. Our main results are:

\begin{itemize}
    \setlength{\itemsep}{3pt}
    \setlength{\parskip}{0pt}

    \item \textbf{A common origin for momentum-overlap error and path dependence in PD.}
    In ordinary PD, the sunset enters the dressed one-loop tadpole only through a self-energy insertion evaluated at zero external momentum, so the two loop integrals factorize.
    For several background fields, the Hartree part of the PD curl cancels, so the curl arises solely from the background dependence of this insertion.
    Local CJT shares the PD gap equation, and its gradient supplies the two terms that PD omits: the lollipop and a propagator remainder $\Delta_i$, which restores the coupled integral and determines the curl that remains once the lollipop is added (Sections~\ref{sec:pd-cjt} and~\ref{sec:pd-curl}).

    \item \textbf{Momentum-overlap factors from the variational gap equation.}
    Varying the two-loop CJT functional with respect to a momentum-independent mass matrix replaces the zero-momentum value of the sunset self-energy by its momentum average weighted by the two propagators adjacent to the insertion.
    This average reproduces the coupled sunset integral and automatically determines the overlap factor $\zeta_{ABCD}$ in every mixing channel at arbitrary temperature (Eq.~\eqref{eq:summary-overlap}), with the leading high-temperature value $2/3$ for equal masses.

    \item \textbf{Equivalence of corrected PD and variational CJT.}
    The stationarity condition that fixes the overlap factors also makes the propagator remainder $\Delta_i$ vanish, so the dressed one-loop tadpole evaluated with the corrected gap and the lollipop sum exactly to the gradient of $V_{\mathrm{var}}-V_0$ (Eq.~\eqref{eq:var-primitive}).
    Corrected PD is thus exactly variational CJT and hence path independent for any number of mixing scalars, and variational CJT inherits its $O(\beta^2)$ accuracy in the high-temperature expansion~\cite{Boyd:1993,Berthiaume2026Hybrid}.

    \item \textbf{A path-independent extension of HPD to mixing scalars.}
    The Hartree-dressed one-loop tadpole integrates to $V_{\mathrm H}-V_0$ even when the mixing matrix varies with the background.
    Adding the vacuum sunset at the same propagator gives $V_{\mathrm{HPD}}=V_{\mathrm{hyb}}$, the two-loop CJT functional evaluated at the Hartree propagator, for any number of mixing scalars (Eq.~\eqref{eq:summary-hpd}).
    In an expansion about the Hartree solution, stationarity of the Hartree functional makes the effect of the sunset-induced propagator shift second order, so HPD differs from the full two-loop CJT potential only at second order in the sunset (Section~\ref{sec:hpd-cjt}).
\end{itemize}

The framework applies at any temperature and replaces field-space tadpole integration with direct evaluation of the CJT effective potential at each background point. The companion paper~\cite{CompanionII} provides the error budget of these prescriptions and compares their phase-transition predictions.

\acknowledgments
We thank Michael Ramsey-Musolf, Xiao-Gang He, Pedro Bittar, Philipp Schicho, Yun Jiang and Jin-Wei Wang for helpful discussions. Zhi-Wei Wang, Ji-Wei Li and Yu-Bo Zhao are
partially supported by the National Natural Science Foundation of China (Grant No. 12475105, Grant No. 12622508).

\clearpage
\appendix
\section[Thermal loop integrals]{Thermal loop integrals}
\label{app:integrals}

In self-consistent scalar 2PI approximations, the counterterms enter
the truncated CJT functional and can be fixed by renormalization conditions
at zero temperature, as shown in
Refs.~\cite{vanHees2002Theory,Blaizot2004Renormalization}. In this paper, we retain $\overline{\mathrm{MS}}$-subtracted loop functions and leave the treatment of the CJT counterterms for future work.

\subsection[One-loop integrals and their decompositions]{One-loop integrals and their decompositions}
\label{app:one-loop-integrals}

The one-loop determinant in the effective potential~\eqref{eq:mot-one-loop} admits two useful decompositions. Summing its vacuum and thermal parts over the tree-level spectrum gives the Coleman--Weinberg and thermal contributions to the potential. Separating its Matsubara modes isolates the zero-mode contribution that enters ring resummation in Appendix~\ref{app:soft-hard}.

We use the bosonic Euclidean sum-integral $\int_K=T\sum_{n\in\mathbb Z}\int d^3\mathbf k/(2\pi)^3$, with $K=(2\pi nT,\mathbf k)$, and suppress the temperature $T$ and subtraction scale $\bar\mu$ in the loop-function arguments. We denote the squared-mass arguments by $M_A^2$, with $A,B,C,D$ labelling mass eigenstates. Throughout this appendix, these uppercase mass arguments may be tree-level or dressed.

To obtain the first decomposition, we perform the Matsubara sum at fixed spatial momentum $\mathbf k$. Writing $E_A=\sqrt{\mathbf k^2+M_A^2}$, we obtain
\begin{equation}
    \begin{aligned}
        \mathcal J(M_A^2)&=\int_K\ln(K^2+M_A^2)\\
        &=\int\frac{d^3\mathbf k}{(2\pi)^3}
        \left[E_A+2T\ln\!\left(1-e^{-E_A/T}\right)\right]\\
        &=\mathcal J_{\mathrm{vac}}(M_A^2)+\mathcal J_T(M_A^2).
    \end{aligned}
    \label{eq:app-determinant}
\end{equation}
At fixed mass, the logarithmic term vanishes as $T\to0$, leaving the zero-temperature integral over $E_A$. In the finite $\overline{\mathrm{MS}}$ convention of Ref.~\cite{Arnold:1992rz}, the vacuum integral is
\begin{equation}
    \mathcal J_{\mathrm{vac}}(M_A^2)=\frac{M_A^4}{32\pi^2}
    \left(\ln\frac{M_A^2}{\bar\mu^2}-\frac32\right).
    \label{eq:app-determinant-parts}
\end{equation}
The thermal contribution is obtained from the Bose distribution~\cite{Dolan:1973qd}. With $k=Tx$, it can be written as an integral over the dimensionless variable $x$:
\begin{equation}
    \mathcal J_T(M_A^2)=\frac{T^4}{\pi^2}\int_0^\infty dx\,x^2
    \ln\left(1-e^{-\sqrt{x^2+M_A^2/T^2}}\right).
    \label{eq:app-thermal-integral}
\end{equation}

For the second decomposition we return to the Matsubara sum in Eq.~\eqref{eq:app-determinant}. Separating the zero mode from the nonzero Matsubara modes gives
\begin{align}
    \mathcal J(M_A^2)&=\mathcal J_{\mathrm{soft}}(M_A^2)+\mathcal J_{\mathrm{hard}}(M_A^2),
    \label{eq:app-soft-hard-general}\\
    \mathcal J_{\mathrm{soft}}(M_A^2)
    &=T\int\frac{d^3\mathbf k}{(2\pi)^3}\ln(\mathbf k^2+M_A^2)=-\frac{TM_A^3}{6\pi},
    \label{eq:app-soft-definition}\\
    \mathcal J_{\mathrm{hard}}(M_A^2)
    &=T\sum_{n\ne0}\int\frac{d^3\mathbf k}{(2\pi)^3}
    \ln\left[(2\pi nT)^2+\mathbf k^2+M_A^2\right].
    \label{eq:app-hard-definition}
\end{align}
The zero-mode integral in Eq.~\eqref{eq:app-soft-definition} is evaluated in dimensional regularization~\cite{Arnold:1992rz,Laine2016Basics}. It accounts for the cubic term in the high-temperature expansion~\eqref{eq:app-j-high-temperature}. The thermal integral~\eqref{eq:app-thermal-integral} also contains contributions from nonzero modes, including the leading term proportional to $T^4$.

The two one-loop integrals used in the main text are
\begin{equation}
    \begin{aligned}
        \mathcal I^{(1)}(M_A^2)
        &=\frac{\partial\mathcal J(M_A^2)}{\partial M_A^2}
        =\int_K\frac1{K^2+M_A^2},\\
        \mathcal I^{(2)}(M_A^2,M_B^2)
        &=\int_K\frac1{(K^2+M_A^2)(K^2+M_B^2)}.
    \end{aligned}
    \label{eq:app-one-loop-kernels}
\end{equation}
For the bubble, the identity
\begin{equation}
    \frac1{K^2+M_A^2}-\frac1{K^2+M_B^2}
    =\frac{M_B^2-M_A^2}{(K^2+M_A^2)(K^2+M_B^2)}
    \label{eq:app-partial-fraction}
\end{equation}
gives the divided difference and its coincident limit~\cite{LaineLosada2000}.
\begin{equation}
    \begin{aligned}
        \mathcal I^{(2)}(M_A^2,M_B^2)
        &=\frac{\mathcal I^{(1)}(M_A^2)-\mathcal I^{(1)}(M_B^2)}{M_B^2-M_A^2},\\
        \mathcal I^{(2)}(M_A^2,M_A^2)
        &=-\frac{\partial\mathcal I^{(1)}(M_A^2)}{\partial M_A^2}.
    \end{aligned}
    \label{eq:app-one-loop-differences}
\end{equation}
These mass derivatives and the partial-fraction identity hold for each Matsubara mode separately. Differentiating the zero-mode determinant~\eqref{eq:app-soft-definition} thus gives $\mathcal I^{(1)}_{\mathrm{soft}}(M_A^2)$. Substituting this integral into the divided difference~\eqref{eq:app-one-loop-differences} gives the soft bubble,
\begin{equation}
    \begin{aligned}
        \mathcal I^{(1)}_{\mathrm{soft}}(M_A^2)
        &=\frac{\partial\mathcal J_{\mathrm{soft}}(M_A^2)}{\partial M_A^2}
        =-\frac{TM_A}{4\pi},\\
        \mathcal I^{(2)}_{\mathrm{soft}}(M_A^2,M_B^2)
        &=\frac{T}{4\pi(M_A+M_B)}.
    \end{aligned}
    \label{eq:app-soft-results}
\end{equation}

\subsection[One-loop potential and thermal resummation]{One-loop potential and thermal resummation}
\label{app:soft-hard}

At fixed background, the Parwani and Arnold--Espinosa prescriptions start from the one-loop potential~\eqref{eq:mot-one-loop}, $V=V_0+V_1$. Both resum the leading thermal self-energy in the scalar zero mode. Their difference lies in the treatment of the nonzero modes.

Firstly, we use the vacuum--thermal decomposition~\eqref{eq:app-determinant} to evaluate $V_1$. The vacuum integral~\eqref{eq:app-determinant-parts} gives the Coleman--Weinberg term~\cite{Coleman:1973jx}. The thermal integral~\eqref{eq:app-thermal-integral} gives $V_T$,
\begin{align}
    V_{\mathrm{CW}}&=\frac12\sum_a\mathcal J_{\mathrm{vac}}(m_a^2)
    =\sum_a\frac{m_a^4}{64\pi^2}
    \left(\ln\frac{m_a^2}{\bar\mu^2}-\frac32\right),
    \label{eq:app-cw-potential}\\
    V_T&=\frac12\sum_a\mathcal J_T(m_a^2),
    \qquad V_1=V_{\mathrm{CW}}+V_T.
    \label{eq:app-thermal-potential}
\end{align}

To see why this potential needs resummation, we return to the Matsubara decomposition~\eqref{eq:app-soft-hard-general} of each determinant in $V_1$. Each single-line loop below denotes the determinant for one tree-level eigenstate with unit prefactor. A dot marks the zero mode and a cross the sum over nonzero modes.
\begin{equation}
    \mathcal J(m_a^2)=\CJTAppDeterminant{bare}{all}
    \CJTAppSign{=}\CJTAppDeterminant{bare}{soft}
    \CJTAppSign{+}\CJTAppDeterminant{bare}{hard}.
    \label{eq:app-soft-hard-split}
\end{equation}
At high temperature the hard modes in the one-loop diagram with a quartic vertex generate a local self-energy of order $\lambda T^2$, where $\lambda$ denotes a typical quartic coupling~\cite{Dolan:1973qd,Parwani:1991gq,Arnold:1992rz,Arnold1992Temperatures}. This correction can be comparable to the zero-mode inverse propagator $\mathbf k^2+m_a^2$ at soft momenta, so successive insertions on a zero-mode line are unsuppressed. For nonzero modes the additional $(2\pi nT)^2$ in the inverse propagator keeps these insertions perturbative at weak coupling. Summing the insertions on a propagator amounts to using the thermally corrected mass matrix
\begin{equation}
    \begin{aligned}
        \bar{\mathbf m}^2&=\mathbf m^2+\boldsymbol\Pi_{\mathrm{HT}}(T),\\
        \boldsymbol\Pi_{\mathrm{HT}}(T)&\CJTAppSign{\sim}\CJTAppHardSelfEnergy\CJTAppSign{\sim}\lambda T^2.
    \end{aligned}
    \label{eq:app-thermal-mass}
\end{equation}
We denote the eigenvalues of $\bar{\mathbf m}^2$ by $\bar m_a^2$ and draw the corresponding propagators as double lines.

The Parwani prescription uses this thermal spectrum throughout the one-loop determinant~\cite{Parwani:1991gq}. Both loops in Eq.~\eqref{eq:app-soft-hard-split} then carry the corrected masses,
\begin{equation}
    \begin{aligned}
        V_{\mathrm{Parwani}}&=V_0+\frac12\sum_a\mathcal J(\bar m_a^2)\\
        &=V_0+\frac12\sum_a\left[
        \CJTAppDeterminant{dressed}{soft}\CJTAppSign{+}\CJTAppDeterminant{dressed}{hard}\right].
    \end{aligned}
    \label{eq:app-parwani}
\end{equation}
In the vacuum--thermal decomposition, the same substitution changes the mass arguments in both $V_{\mathrm{CW}}$ and $V_T$.

The Arnold--Espinosa prescription retains the tree-level spectrum in the hard determinant and uses the corrected spectrum only in the soft determinant~\cite{Arnold:1992rz}. We can therefore start from $V_0+V_{\mathrm{CW}}+V_T$, subtract the tree-level zero mode already included in $V_T$, and add its thermally corrected value. Inserting the zero-mode integral~\eqref{eq:app-soft-definition} gives
\begin{equation}
    \begin{aligned}
        V_{\mathrm{AE}}
        &=V_0+\frac12\sum_a\mathcal J_{\mathrm{hard}}(m_a^2)
        +\frac12\sum_a\mathcal J_{\mathrm{soft}}(\bar m_a^2)\\
        &=V_0+V_{\mathrm{CW}}+V_T
        -\frac{T}{12\pi}
        \left[\sum_a(\bar m_a^2)^{3/2}-\sum_a(m_a^2)^{3/2}\right]\\
        &=V_0+\frac12\left[
        \sum_a\CJTAppDeterminant{dressed}{soft}
        \CJTAppSign{+}\sum_a\CJTAppDeterminant{bare}{hard}\right].
    \end{aligned}
    \label{eq:app-arnold-espinosa}
\end{equation}
The cubic mass difference is the ring correction.

\subsection[Sunset integrals]{Sunset integrals}
\label{app:sunset-integrals}

With $\int_{K,P}=\int_K\int_P$, the sunset integrals entering the potential and tadpole take the following forms~\cite{Arnold:1992rz,LaineLosada2000}.
\begin{align}
    \mathcal H^{(3)}(M_A^2,M_C^2,M_D^2)
    &=\int_{K,P}\frac1{(K^2+M_A^2)(P^2+M_C^2)((P+K)^2+M_D^2)},
    \label{eq:app-sunset-definition}
\end{align}
\begin{equation}
    \begin{aligned}
        \mathcal H^{(4)}(M_A^2,M_B^2,M_C^2,M_D^2)
        &=\int_{K,P}\frac1{(K^2+M_A^2)(K^2+M_B^2)}\\
        &\hspace{8mm}\times\frac1{(P^2+M_C^2)((P+K)^2+M_D^2)}.
    \end{aligned}
    \label{eq:app-four-propagator}
\end{equation}
\begin{figure}[H]
    \centering
    \begin{tikzpicture}[lab/.style={font=\footnotesize,inner sep=2.5pt},
        pics/labelled sunset/.style={code={
            \node[inner sep=0pt,outer sep=0pt] at (0,0)
                {$\CJTFamilyGraphScale{6}{\CJTSunsetVacuum{black}{bare}}$};
            \node[lab,above] at (0,1.2) {$C,P$};
            \node[lab,above] at (0,0) {$D,P+K$};
        }}]
        \begin{scope}[xshift=-2.65cm]
            \pic {labelled sunset};
            \node[lab,below] at (0,-1.2) {$A,K$};
            \node at (0,-1.90) {(a) $\mathcal H^{(3)}$};
        \end{scope}
        \begin{scope}[xshift=2.65cm]
            \pic {labelled sunset};
            \fill (0,-1.2) circle[radius=1.6pt];
            \node[lab,below left] at (225:1.2) {$A,K$};
            \node[lab,below right] at (315:1.2) {$B,K$};
            \node at (0,-1.90) {(b) $\mathcal H^{(4)}$};
        \end{scope}
    \end{tikzpicture}
    \caption{Vacuum diagrams for the sunset integrals~\eqref{eq:app-sunset-definition}
        and~\eqref{eq:app-four-propagator}. Each line is labelled by its mass eigenstate and momentum.
        In (b) a zero-momentum insertion splits the lower line into two propagators, both carrying $K$.}
    \label{fig:app-sunset-integrals}
\end{figure}
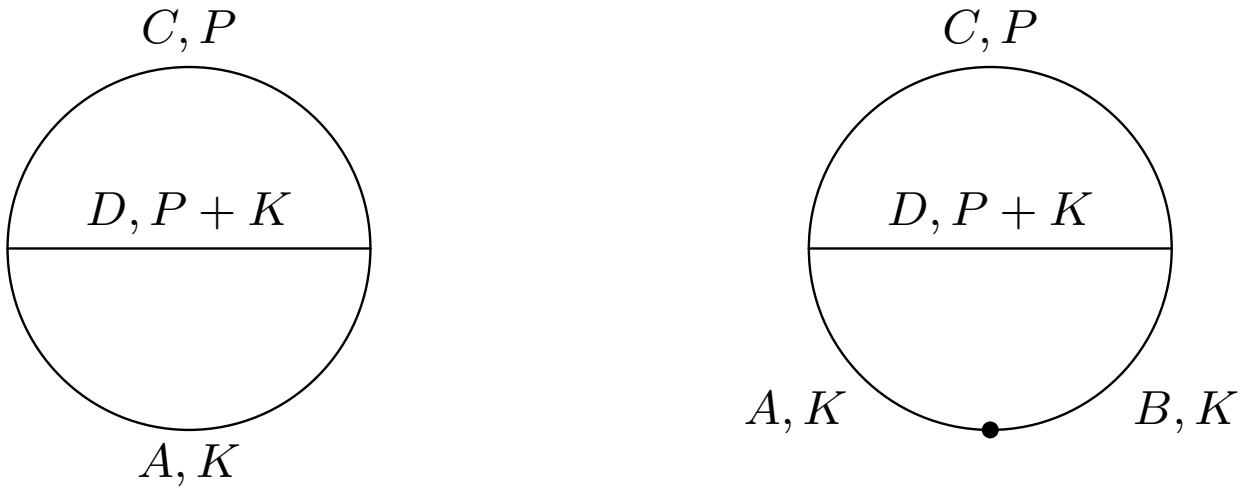
Applying Eq.~\eqref{eq:app-partial-fraction} to the two propagators carrying $K$ in Figure~\ref{fig:app-sunset-integrals}(b) gives
\begin{equation}
    \mathcal H^{(4)}(M_A^2,M_B^2,M_C^2,M_D^2)
    =\frac{\mathcal H^{(3)}(M_A^2,M_C^2,M_D^2)
        -\mathcal H^{(3)}(M_B^2,M_C^2,M_D^2)}{M_B^2-M_A^2}.
    \label{eq:app-sunset-difference}
\end{equation}
Taking $M_B^2\to M_A^2$ at fixed $M_C^2,M_D^2$ then yields
\begin{equation}
    \mathcal H^{(4)}(M_A^2,M_A^2,M_C^2,M_D^2)
    =-\frac{\partial}{\partial M_A^2}\mathcal H^{(3)}(M_A^2,M_C^2,M_D^2).
    \label{eq:app-sunset-coincidence}
\end{equation}
The partial derivative acts only on the first squared-mass argument, including when the other arguments have the same numerical value. These relations provide the integrals entering the averaged self-energy~\eqref{eq:var-averaged-components} and the overlap factors~\eqref{eq:mot-zeta}.

\subsection[High-temperature limits]{High-temperature limits}
\label{app:thermal-limits}

The formulas below give the high-temperature expansions of the loop integrals, followed by the corresponding limits of the overlap factors $\zeta_{ABCD}$~\eqref{eq:mot-zeta}, defined as the ratio of the four-propagator sunset integral to the product of the two zero-momentum bubbles in each channel. Define
\begin{equation}
    L_T=\ln\frac{\bar\mu^2e^{2\gamma_E}}{16\pi^2T^2},
    \label{eq:app-thermal-log}
\end{equation}
where $\gamma_E$ is the Euler--Mascheroni constant. In the normalization of Eq.~\eqref{eq:app-determinant}, we obtain the following high-temperature expansions~\cite{Arnold:1992rz}.
\begin{align}
    \mathcal J(M_A^2)
    &=-\frac{\pi^2T^4}{45}+\frac{M_A^2T^2}{12}
    -\frac{TM_A^3}{6\pi}-\frac{L_TM_A^4}{32\pi^2}
    +O(M_A^6/T^2),
    \label{eq:app-j-high-temperature}\\
    \mathcal I^{(1)}(M_A^2)
    &=\frac{T^2}{12}-\frac{TM_A}{4\pi}
    -\frac{L_TM_A^2}{16\pi^2}+O(M_A^4/T^2),
    \label{eq:app-i1-high-temperature}\\
    \mathcal I^{(2)}(M_A^2,M_B^2)
    &=\frac{T}{4\pi(M_A+M_B)}+\frac{L_T}{16\pi^2}
    +O\!\left(\frac{M_A^2+M_B^2}{T^2}\right).
    \label{eq:app-i2-high-temperature}
\end{align}
The leading finite sunset term depends logarithmically on the sum of the three masses~\cite{Farakos1994DR,Ekstedt:2020}.
\begin{equation}
    \mathcal H^{(3)}(M_A^2,M_B^2,M_C^2)
    \simeq\frac{T^2}{16\pi^2}
    \left[\ln\frac{\bar\mu}{M_A+M_B+M_C}+\frac12\right].
    \label{eq:app-sunset-high-temperature}
\end{equation}
The divided difference~\eqref{eq:app-sunset-difference} gives the high-temperature limit of the four-propagator integral~\cite{Bahl2024Improved}. Together with the leading bubble term in~\eqref{eq:app-i2-high-temperature}, this gives the corresponding limit of the ratio~\eqref{eq:mot-zeta}.
\begin{align}
    \mathcal H^{(4)}(M_A^2,M_B^2,M_C^2,M_D^2)
    &\simeq\frac{T^2}{16\pi^2}
    \frac{\ln[(M_B+M_C+M_D)/(M_A+M_C+M_D)]}{M_B^2-M_A^2},
    \label{eq:app-overlap-integral-limit}\\
    \zeta_{ABCD}
    &\simeq\frac{(M_A+M_B)(M_C+M_D)}{M_B^2-M_A^2}
    \ln\frac{M_B+M_C+M_D}{M_A+M_C+M_D},
    \label{eq:app-zeta-limit}\\
    \zeta_{AACD}&\simeq\frac{M_C+M_D}{M_A+M_C+M_D},
    \qquad \zeta_{AAAA}\simeq\frac23.
    \label{eq:app-zeta-coincidence}
\end{align}
The equal-mass limit reproduces the overlap correction of Ref.~\cite{Boyd:1993}.

\providecommand{\href}[2]{#2}\begingroup\raggedright\endgroup

\end{document}